# Enhanced Spectroscopies in the Ultraviolet Spectral Range: Materials, Mechanisms and Applications

Huaizhou Jin[1±], Yanqiu Zou[2±], Gediminas Niaura[3±], Patrycja Kielb[4], Vincenzo Amendola[5], Karol Kołątaj[6], Guillermo Pedro Acuna[6], Jerome Wenger[7], Prithu Roy[7], Nicolò Maccaferri[8,9,10], Roman Krahne[11], Remo Proietti Zaccaria[11], Shangzhong Jin[12], Martynas Talaikis[3]* and Denis Garoli[11,12,13]*

1. School of Physics and Optical Engineering, Zhejiang University of Technology, Hangzhou 310014, China

2. College of Media Engineering, Communication University of Zhejiang, Hangzhou 310018, China

3. Center for Physical Sciences and Technology (FTMC), Saulėtekio Ave. 3 LT-10257 Vilnius, Lithuania

4. Clausius Institute of Physical and Theoretical Chemistry, University of Bonn, Wegelerstrasse 12, 53115 Bonn, Germany

5. Dipartimento di Scienze Chimiche, Università degli Studi di Padova, Via Marzolo 2, 35132 Padova (Italy)

6. Department of Physics, University of Fribourg, Fribourg, Switzerland

7. Aix Marseille Univ., CNRS, Centrale Med, Institut Fresnel, AMUTech, Marseille, France

8. Ultrafast Nanoscience Group, Department of Physics, Umeå University, 901 87 Umeå, Sweden

9. Umeå Centre for Microbial Research, Umeå University, 901 87 Umeå, Sweden

10. Wallenberg Initiative Materials Science for Sustainability, Department of Physics, Umeå University, 901 87 Umeå, Sweden

11. College of Optical and Electronic Technology, China Jiliang University, Hangzhou 310018, China

12. Istituto Italiano di Tecnologia, Via Morego 30, 16163 Genova (Italy)

13. Dipartimento di scienze e metodi dell’ingegneria, Università degli studi di Modena e Reggio Emilia, 14122 Reggio Emilia (Italy)

Corresponding authors: Dr. M. Talaikis - martynas.talaikis@ftmc.lt; Prof. D. garoli - denis.garoli@unimore.it

[±] equal contribution

## Abstract

Ultraviolet (UV) excitation places molecular resonance, plasmonic enhancement, and photochemical reactivity on a shared energy scale. Resonance with nucleobases and aromatic amino acid residues gives label-free chem-ical selectivity, but the same absorption deposits energy in the analyte. For a given plasmonic platform, the ob-tainable information depends on how many target molecules reach the enhanced field in a defined chemical state and how many photons can be collected from them before illumination changes the analyte or substrate. Here, we review three techniques: UV surface-enhanced Raman and resonance Raman scattering (UV-SERS and UV-SERRS), UV-enhanced intrinsic fluorescence, and UV tip-enhanced Raman scattering (UV-TERS). We focus on what each of them adds to the same measurement made without a nanostructure or with visible light. The materials covered extend from aluminum and rhodium to magnesium, gallium, indium, palladium, platinum and copper, which differ in resonance range, surface chemistry and stability. On DNA-origami-assembled rhodium dimers, single proteins have been measured by both UV-SERS and intrinsic fluorescence. The usual figures of merit (enhancement factor, brightness gain and lowest detected concentration) do not show how much signal can be collected before the analyte degrades. A platform with a higher enhancement factor can therefore yield less total signal. Reported values are also rarely comparable, because loading, detec-tion rules and photon dose differ or go unreported. In our view, progress first requires dose-resolved bench-marks under matched loading with a common blank-based detection rule, and monitoring of the substrate sur-face during acquisition. Such data would show whether enhancement transfers between substrates and ana-lytes, and whether Raman and fluorescence probe the same molecular population. Technical needs include stable substrates and UV-TERS tips with accessible hotspots, and compact continuous-wave UV sources. Ana-lytical use will require assays validated against established methods in real samples.

# 1. Introduction

Nucleobases, aromatic amino acid residues, several drugs and other conjugated organic compounds absorb strongly in the ultraviolet (UV). Excitation near these electronic transitions preferentially enhances the Raman bands of the absorbing chromophore, which in many cases is responsible for the function of the (bio)molecule. Ultraviolet resonance Raman spectroscopy (UVRR) therefore offers selective analysis of such active centers.[1–5] Deep-UV (200−300 nm) excitation has a further advantage. The Raman bands then lie at shorter wavelengths than most condensed-phase fluorescence, so the spectra are largely free of luminescence background.[6] Enhanced UV spectroscopies combine this molecular resonance with plasmonic signal amplification. Excitation of a localized surface plasmon resonance (LSPR) in a metal nanostructure enables the so-called ultraviolet surface-enhanced Raman scattering (UV-SERS).[7–9] When excitation coincides directly with a molecular electronic transition, the resulting measurement is termed ultraviolet surface-enhanced resonance Raman scattering (UV-SERRS).[10,11] The two contributions can give rise to a cooperative effect only if adsorption leaves the molecular transition unchanged, because interaction with the nanostructure can shift or broaden the transition or introduce charge-transfer excitations. The field at the apex of a scanning probe gives UV tip-enhanced Raman scattering (UV-TERS).[12] The same optical confinement can increase the excitation (absorption) and/or radiative emission of intrinsic fluorophores, in particular in aromatic amino acids.[13–15] Proteins emit intrinsically in the UV through fluorescence mainly from tryptophan residues, but the tryptophan quantum yield depends strongly on the local environment, and proteins with few such residues give weak signals.[16,17] Plasmonic nanoapertures have been shown to confine the observation volume sufficiently to measure the intrinsic fluorescence even at the level of an individual protein in solution at micromolar concentrations.[14] The combination of improved collection, lower background and better photostability later enabled fluorescence correlation spectroscopy (FCS) on thermonuclease containing a single tryptophan residue.[14,18,19] Rhodium nanocube dimers later extended intrinsic fluorescence measurements to proteins diffusing through the interparticle gap, and DNA-origami-assembled Rh dimers positioned single proteins for both UV-SERS and fluorescence measurements.[20–22]

In spite of evident advantages related with highly sensitive and reliable probe of chromophore structures and active centers of (bio)molecules, the progress in enhanced spectroscopies in UV spectral region is relatively slow. The main obstacles include (i) limitations in effective plasmonic materials in UV spectral region, (ii) photodegradation of the sample, and (iii) complex and expensive spectroscopic equipment. While gold and silver nanostructures dominate visible and near-infrared plasmonics, interband absorption restricts their use across much of the UV.[23,24] The Tian’s group reported the first UV-SERS spectrum in 2003 using rhodium and ruthenium electrodes as plasmonic nanostructures.[7] Since then advances have been made in developing UV-plasmonic materials. Aluminum and magnesium support UV resonances and require control of their oxide and the surrounding medium.[10,11,24,25] Palladium and platinum provide further examples of UV-SERS at catalytically active interfaces.[26–28] Indium and gallium offer different resonance ranges and surface chemistries.[24,29–32] Rhodium has supported UV enhancement from rough electrodes and designed particle junctions.[7,22,33] Copper and its oxides lack a UV plasmon, and a charge-transfer contribution has been proposed for their enhancement.[34] The enhancement factor of UV-plasmonic material is usually lower comparing with plasmonic materials for the visible spectral range. In addition, some discussed materials are highly chemically reactive and unstable; precise control over oxide layer and corrosion of the material is required. Thus, further development of stable and effective UV-plasmonic material is highly important for advancing enhanced UV spectroscopies. Another important issue is related with photodegradation of sample and/or plasmonic nanostructure upon UV radiation. The absorption that provides resonance selectivity also deposits energy in the analyte, and a hotspot that increases the signal also increases the rate at which the molecule absorbs photons. UV irradiation can bleach fluorophores, alter adsorbates or drive reactions at the surface. This was observed on gallium nanoparticles and on aluminum decorated with rhodium nanoparticles.[31,35] Dose-resolved spectra help distinguish signal enhancement from changes to the analyte during the measurement. The substrates change as well. Exposed Al can corrode under UV illumination in water, and $Cu_2O$ can change phase under light or laser heating.[36–39] Thus, analysis of sample and nanostructure integrity during the experimental research in the field of enhanced UV spectroscopies is important part of the investigation design. Several excellent reviews in the field of enhanced UV spectroscopies have been published. Kumamoto et al. reviewed deep-UV resonance Raman and autofluorescence imaging of biomolecules and the plasmonic materials used for SERRS, fluorescence enhancement and TERS.[40] Giordano and Rao compared UV-SERS substrate compositions, morphologies and reported performance.[41] Subsequent reviews have examined biomolecular UV-SERRS and the effects of signal fluctuations and degradation in single-molecule SERS.[42,43] The question this Review addresses is when surface enhancement in the UV gives information that solution UVRR or visible SERS cannot. Solution UVRR already provides chromophore selectivity without a nanostructure, and visible SERS already provides surface sensitivity on well-established gold and silver substrates, so a UV-enhanced measurement has to be justified against both. Answering this question requires knowing how many target molecules reach the enhanced field in a defined chemical state, and how many photons can be collected from them before the light changes the analyte or the substrate. At the single-molecule limit, this number is the photon budget of one molecule. The usual figures of merit (EF, brightness gain and lowest detected concentration) do not measure the signal collected before degradation, and a ranking of platforms by these figures can differ from a ranking by that signal. In our view, most reported values also do not yet allow this comparison, because analyte loading, detection rules and photon dose differ between studies or are not reported. We apply this criterion to UV-SERS and UV-SERRS, UV-enhanced intrinsic fluorescence and UV-TERS, which share materials and photochemical limits but record different observables. Section 2 sets out the enhancement mechanisms and figures of merit. Sections 3 and 4 treat materials and UV-SERS benchmarks, Sections 5 to 7 intrinsic fluorescence, single-molecule measurements and UV-TERS, and Sections 8 and 9 instrumentation and applications. Section 10 gives the authors' perspective in a comparative table and a set of open questions that will determine whether these techniques move from research laboratories to validated analytical use.

## 2. Mechanisms and Figures of Merit of UV Enhancement

The signal recorded in a UV-enhanced measurement depends on several related factors that act in a sequence. The nanostructure sets the local field. The interface determines which molecules experience that field and how they couple to the surface. The molecular response converts the field into Raman scattering or fluorescence. Finally, collection and photon dose (the radiant exposure at the sample, irradiance × time, $J\ cm^{-2}$) determine what is detected. Figure 1 follows this sequence, from local fields and molecular coupling (A–D) to collection and exposure (E,F). A gain in one factor can be offset by a loss in another, so the links are best considered together.

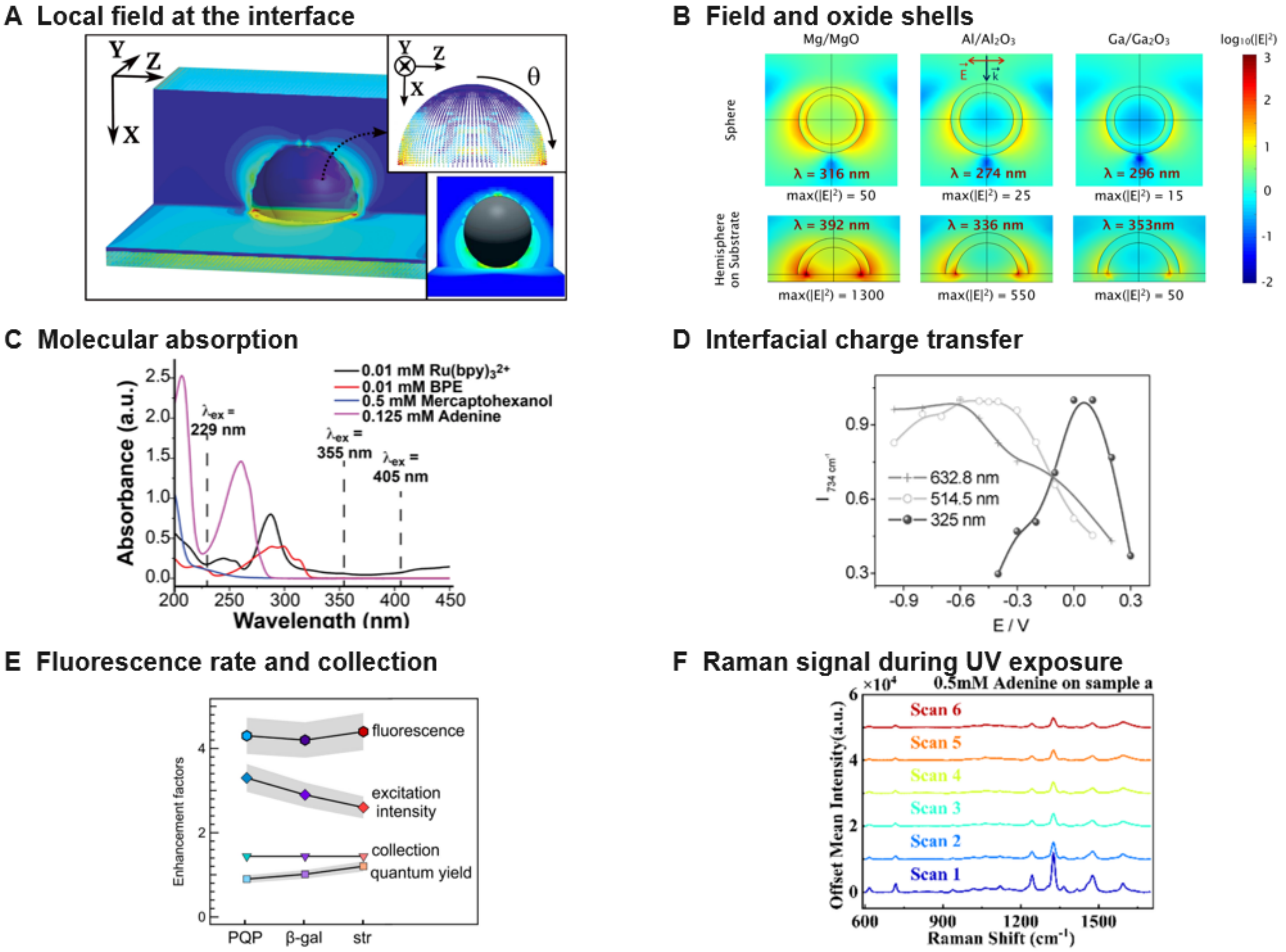

**Figure 1.** Local fields, molecular access and signal readout in UV-enhanced spectroscopy. (A) Calculated electric near field around a Ga hemisphere on sapphire. Reproduced with permission from Sanz et al., Fig. 4.Ref. [44] (B) Calculated fields for Mg, Al and Ga core–shell spheres and substrate-supported hemispheres. Reproduced with permission from Gutiérrez et al., Fig. 4. Ref. [32] (C) UV–visible absorption spectra of four Raman probes. Dashed lines mark excitation wavelengths. Reproduced with permission from Sharma et al., Fig. 1A. Ref.[11] (D) Potential dependence of the 734 $cm^{-1}$ band of adenine on roughened Rh at three excitation wavelengths. Reproduced with permission from Cui et al., Fig. 4A.Ref. [9] (E) Fluorescence, excitation, collection and quantum-yield gains for p-quaterphenyl, β-galactosidase and streptavidin in Al nanoapertures. Reproduced with permission from Barulin et al., Fig. 3c. Ref. [15] (F) Successive adenine UV-SERS spectra at 325 nm on rough Al (sample a). Reproduced with permission from Zou et al., Fig. 2D. Ref.[35]

## 2.1.Local Fields in the UV

The optical response of a plasmonic nanostructure in the UV depends on the complex dielectric function of the metal and on the geometry of the structure. Conduction electrons provide the free-carrier response, while interband transitions modify both the real and imaginary parts of the dielectric function and can shift or damp the resonance. In Au, Ag, and Cu these transitions begin below 4 eV, whereas Al remains close to a free-electron metal across the UV.[23,24] For a small sphere in a weakly absorbing dielectric, the quasistatic dipole resonance lies near the condition where the real part of the metal permittivity equals minus twice the permittivity of the surrounding medium.[45] As particle dimensions increase relative to the wavelength, retardation and radiation damping alter the dipolar response and allow higher-order modes to contribute.[46,47] Because retardation also shifts the dipolar resonance to longer wavelengths as particles grow, deep-UV resonances of a given metal require smaller particles than visible ones, which reduces the volume of strong field per particle.[44,48] The near-field distribution depends on wavelength, particle dimensions and dielectric environment (Figure 1A,B).[29,44,49] Geometry can partly offset these material constraints. Particle size and aspect ratio, hole or void depth, array periodicity, gap width and substrate index all influence resonance energy and field localization. The far-field response of such structures, measured by extinction or reflection spectra, is not a direct proxy for the enhancement a molecule experiences. Spectroscopic gain depends on the field at the molecule, which may occupy only part of a nanostructure. The wavelength of strongest extinction can differ from that of strongest local enhancement.[29,44] The optimal polarization also depends on geometry. As recently demonstrated, in Rh nanocube-dimer nanocavities on an Al mirror, the field enhancement depended on the polarization angle.[50] In UV-TERS, the enhancing field is localized at the apex of a metal-coated tip, or in the gap between the tip and a metal substrate, and the same electromagnetic description applies.[12,51] The coating must support plasmons at the excitation wavelength, and for Al-coated tips its thickness and native oxide set the near-field enhancement.[12,52]

## 2.2. Raman Enhancement

*Separating the mechanisms.* Following Le Ru and Etchegoin,[53–55] the SERS power detected from $N_{Surf}$ adsorbed molecules is

$$P_{SERS} = N_{Surf} \langle SMEF \rangle (d\sigma_{RS}/d\Omega) \Omega_{Det} S_{Inc} \quad (1)$$

where $d\sigma_{RS}/d\Omega$ is the differential Raman cross-section of the free molecule in the same medium, $\Omega_{Det}$ the detection solid angle, $S_{Inc}$ the incident power density and $\langle SMEF \rangle$ the single-molecule enhancement factor averaged over the adsorbed molecules.[53] Electromagnetic (EM) enhancement modifies the field that drives the Raman dipole and the radiation of that dipole, at a fixed Raman polarizability, and it exists whether or not the molecule is present. Chemical enhancement (CE) is any change of the Raman polarizability itself upon adsorption, and it multiplies the EM factor.[53] Molecular resonance is a property of the free-molecule polarizability and is therefore contained in $d\sigma_{RS}/d\Omega$. This quantity itself depends on the excitation wavelength. Without molecular resonance, it rises approximately with the fourth power of frequency, consistent with the 23–28-fold increase between 532 and 244 nm. [56]

*Electromagnetic enhancement.* The single-molecule factor is $SMEF \approx M_{Loc}(\omega_L) M_{Rad}(\omega_R)$, where $M_{Loc}(\omega) = |E_{Loc}(\omega)|^2/|E_{Inc}|^2$ is the local-field intensity enhancement and $M_{Rad}$ the radiation enhancement in the detection direction. By optical reciprocity, $M_{Rad}(\omega_R)$ is related to the local-field enhancement for a plane wave incident from the detection direction, which gives the $|E|^4$ approximation $SMEF \approx M_{Loc}(\omega_L) M_{Loc}(\omega_R)$.[54] In back-scattering, it omits surface selection rules and polarization effects but typically gives the enhancement within a factor of about 2.[53,54] A 1600 $cm^{-1}$ shift spans about 10 nm at 244 nm, against about 113 nm at 785 nm, so for resonances broader than this separation, $M_{Loc}(\omega_L) \approx M_{Loc}(\omega_R)$. The EM factor is long-range, typically extending to at least about 10 nm from the metal surface, and it acts on any molecule within this range regardless of its chemical identity.[53] Because the near field decays over a distance that scales with particle size or local radius of curvature, this range is shorter for the small particles that support deep-UV dipolar resonances.

*Molecular resonance.* Excitation within an electronic absorption band preferentially enhances vibrations coupled to that transition, approximately in proportion to the squared displacement of the excited-state geometry along each mode (Figure 1C).[56,57] Nucleobases and aromatic amino acid residues have allowed $\pi \rightarrow \pi^*$ transitions between about 190 and 300 nm, and the laser line selects which transition is sampled. In UV-SERRS, EM and resonance enhancement multiply only if adsorption leaves the electronic transition unchanged.[11] A shift or broadening of the transition on adsorption is, by the definition above, a chemical effect.

*Chemical enhancement.* CE requires electronic coupling between molecule and surface, so it is short-range and specific to the adsorbate–substrate pair. Three contributions are distinguished: (i) a static change of polarizability in the ground-state surface complex; (ii) a resonance with a new electronic state of the complex, and (iii) photo-driven CT between the Fermi level and the adsorbate HOMO or LUMO.[53] The energy of a metal-to-adsorbate CT transition follows the separation between the Fermi level and an unoccupied adsorbate orbital, so UV photons of 3.8–5.4 eV can reach CT states above the visible range.[9,34,58] For $Cu_2O$ and CuO, UV excitation lies above the band gap, and vibronic coupling allows substrate, CT and molecular transitions to be resonant at once.[59,60]

*Distinguishing EM from CE.* At an electrode, a CT contribution can be identified from the potential at which the SERS intensity is maximal. Because the electrode potential sets the metal Fermi level, this potential shifts with excitation energy, by up to 1 V per eV for a pure CT resonance. Such a shift was observed for adenine on Rh and Pd at pH 2.8.[9] CT resonance can also enhance non-totally symmetric modes through Herzberg–Teller coupling,[59] although EM surface selection rules also change relative intensities between modes of different symmetry.[53]

Enhancement that persists through a spacer of a few nanometers is EM, whereas enhancement confined to the first layer and to particular adsorbates indicates CE.[34] Both CT and the EM surface selection rules depend on how the molecule binds, so adsorption geometry must be established independently, as done for adenine on $Cu_2O$ and Co.[60,61] Much of the evidence attributed to CE can also be explained within the EM model, and electrochemical experiments, in which the potential tunes the CT energy, remain the most direct test.[53]

## 2.3. Fluorescence Enhancement

Fluorescence enhancement follows different rules, because the nanostructure modifies decay rates as well as excitation. Below saturation, the detected count rate per molecule is proportional to the excitation rate, the fluorescence quantum yield and the collection efficiency.[62,63] The brightness enhancement is the product of the gains in these three quantities (Figure 1E).[64,65] With radiative and nonradiative decay rates $k_r$ and $k_{nr}$, the quantum yield is $\Phi = k_r/(k_r + k_{nr})$ and the lifetime is $\tau = 1/(k_r + k_{nr})$. The quantum-yield gain is the radiative-rate gain multiplied by the ratio of the antenna-coupled lifetime to the reference lifetime.[15] A shorter lifetime establishes faster total decay,[66–68] but inferring the radiative-rate contribution requires the brightness together with estimates of excitation and collection.[15] Fluorescence correlation spectroscopy (FCS) gives the brightness per molecule, the fluorescence lifetime shows whether the decay rate has changed, and the photon budget, the number of photons detected before photobleaching, shows whether the gain persists or only accelerates bleaching.[15,21,69–71] In proteins, transient dark states and quenching by nearby peptide bonds reduce the tryptophan signal during observation.[17,72,73] The emitter–surface distance governs the balance between these rates. At very short distances, nonradiative transfer to the metal dominates. At intermediate separations, a resonant antenna can enhance both excitation and radiative emission. At larger separations, both effects decay.[74,75] Optical-antenna calculations for UV fluorescence established a design framework in which field enhancement and decay-rate modification are evaluated together.[13,76,77] Tryptophan in proteins emits at about 310–350 nm, tens of nanometers from excitation at 266–295 nm,[16] so an antenna has to be resonant at both wavelengths or broadband.[13,78,79] Antenna geometry can also direct emission into the collection optics.[64,80–82]

## 2.4. Interfaces and Molecular Access

Because both Raman and fluorescence enhancement depend on distance, the interface is central to the design. For aluminum, the native oxide protects the metal, alters the local refractive index, sets a minimum molecule–metal separation and modifies charge transfer. It can act as a chemically robust spacer that reduces nonradiative contact quenching in fluorescence. Yet it also weakens the field experienced by an adsorbed molecule and can block the direct electronic coupling required for chemical SERS enhancement. Deliberate coatings, such as titania-capped alumina, tetrahedral amorphous carbon, thin silica shells and engineered $Al/Al_2O_3$ nanogaps, improve stability. However, they also shift the resonance and change where and how molecules adsorb.[37,83–85] Their value depends on whether they preserve the optical mode and place the target molecule within the externally accessible part of the field. Surface chemistry poses a parallel trade-off. Direct adsorption can strengthen CT contributions but may denature a protein or accelerate photochemistry, whereas a spacer can preserve the analyte at the cost of short-range enhancement. The fraction of the analyte population that occupies regions with adequate field, suitable surface chemistry and acceptable photostability determines how a substrate performs. It also controls measurement statistics. A rare, extreme hotspot may produce an intense spectrum but poor mapping uniformity, whereas a lower peak field distributed over an accessible area may give better quantitative performance.

## 2.5. Photochemistry and the Photon Budget

Resonance selectivity comes from electronic absorption, and the same absorption drives photochemistry. A hotspot therefore enhances both the Raman signal and the damage. Watson et al. showed this for p-aminothiophenol on Rh nanoparticles. At 325 nm, the Raman signal decayed 10 times faster than that of the same molecule without Rh. At 488 nm, it decayed only 2.6 times faster. The ratio of these two values agreed with the calculated ratio of the UV and visible field enhancements.[86] The metal also opens damage routes of its own. Plasmon decay produces hot carriers and heat, and both can drive reactions of the adsorbed molecule.[87,88] On Ag substrates, for example, hot carriers have been linked to the degradation of a peptide during SERS measurements.[89] Finally, the substrate itself can corrode or change phase.[36–39] These processes limit the total signal that one molecule can give. If the molecule is damaged only by the light it absorbs, the hotspot raises its absorption and its Raman scattering by the same factor. A stronger field then delivers the Raman photons faster, but not more of them before the molecule degrades. The total depends on the molecule and on the enhancement of the Raman-scattered light, and damage through the metal lowers it. Degradation also affects how enhancement factors are measured: if the molecule bleaches during acquisition, the measured enhancement factor is too understimated.[90] A higher enhancement factor therefore does not guarantee more Raman photons per molecule before degradation. Fluorescence follows a similar rule. The number of photons that a fluorophore emits before it bleaches is set by the ratio of its radiative rate to its bleaching rate, and a stronger excitation field does not change this ratio.[91] An antenna that increases the radiative rate can therefore raise the photon budget more than the brightness. DNA-origami Rh dimers showed this for single streptavidin molecules in the UV. The dimer raised the mean photon budget from about 700 to 6,600 photons and shortened the autofluorescence lifetime from 1.4 ns to about 0.2 ns.[21] To our knowledge, no study has yet measured how fast an analyte degrades under UV-SERS or UV-SERRS as a function of a calibrated photon dose and the local field.

## 2.6. Figures of Merit and Photon Dose

Figures of merit in UV-enhanced spectroscopy are defined inconsistently, and Table 1 gives the definitions used in this Review. Enhancement factors (EFs) require estimating how many molecules contribute to the surface and reference spectra.[10,92,93] In UV resonance experiments, unequal absorbance, penetration depth, self-absorption, collection volume, orientation and photodegradation can all bias this estimate. No enhancement factor predicts a limit of detection without information on background, heterogeneity and adsorption. Photon dose must be reported with equal care. Comparisons require the power at the sample, the illuminated area, and the duration and timing of each exposure. For pulsed excitation, pulse duration and repetition rate also matter, because the same average power can produce different peak irradiances. Following spectra over a dose series distinguishes stable enhancement from light-induced changes in the sample (Figure 1F).[31,35,71] Enhancement factors and brightness gains describe only the start of an acquisition (Section 2.5).

**Table 1**. Definitions of the quantities used to compare UV-enhanced measurements.

| Quantity | Definition used in this Review |
| --- | --- |
| Photon dose | Photons, or energy, delivered per unit area, irradiance × exposure time (J $cm^{-2}$), stated together with the excitation wavelength |
| Local enhancement factor | Enhancement per molecule at a specified site, usually from calculated fields and a modeled hotspot volume[92] |
| Mean enhancement factor | Raman signal per adsorbed molecule, averaged over the illuminated area, divided by the signal per molecule of a reference under the same excita-tion conditions, with the reference and any molecular-resonance contribu-tion stated[10,11,55,93] |
| Brightness gain | Fluorescence count rate per molecule relative to a stated reference; the product of excitation, quantum-yield and collection gains[15] |
| Spectral endpoint | Lowest tested concentration at which a band meets the study’s spectral criterion |
| Limit of detection | 3s/b from a calibration, with b the slope and s the standard deviation of a blank[94] |
| Photon budget | Photons detected from one emitter before it bleaches or degrades[21] |
| Signal collected before degradation | Band intensity integrated over a dose series up to a stated loss; the ensemble counterpart of the photon budget[35] |

# 3. Materials and Nanostructures

A material-level comparison can guide the initial selection of metals. Because the response of a small sphere follows from the dielectric function (Section 2), near-field figures of merit can screen metals before a structure is designed. The Faraday number (Fa), a dimensionless figure of merit calculated from the dielectric function, quantifies the ability of a small particle of a given material to enhance the near field.[95] Of the metals compared by Gutiérrez et al., Mg, Al, Ga and Rh combine the highest Fa with dipolar resonances in the UV (Figure 2A).[24] A survey of 19 metals extended the comparison to photothermal heating for particles of different radii (Figure 2B).[88] Choosing a fabricated structure also requires estimating the field at the position the analyte can reach, which depends on geometry, oxide and the surrounding medium.[24,29,44,88] Figure 2C shows how oxidation changes the composition of deposited Al films.

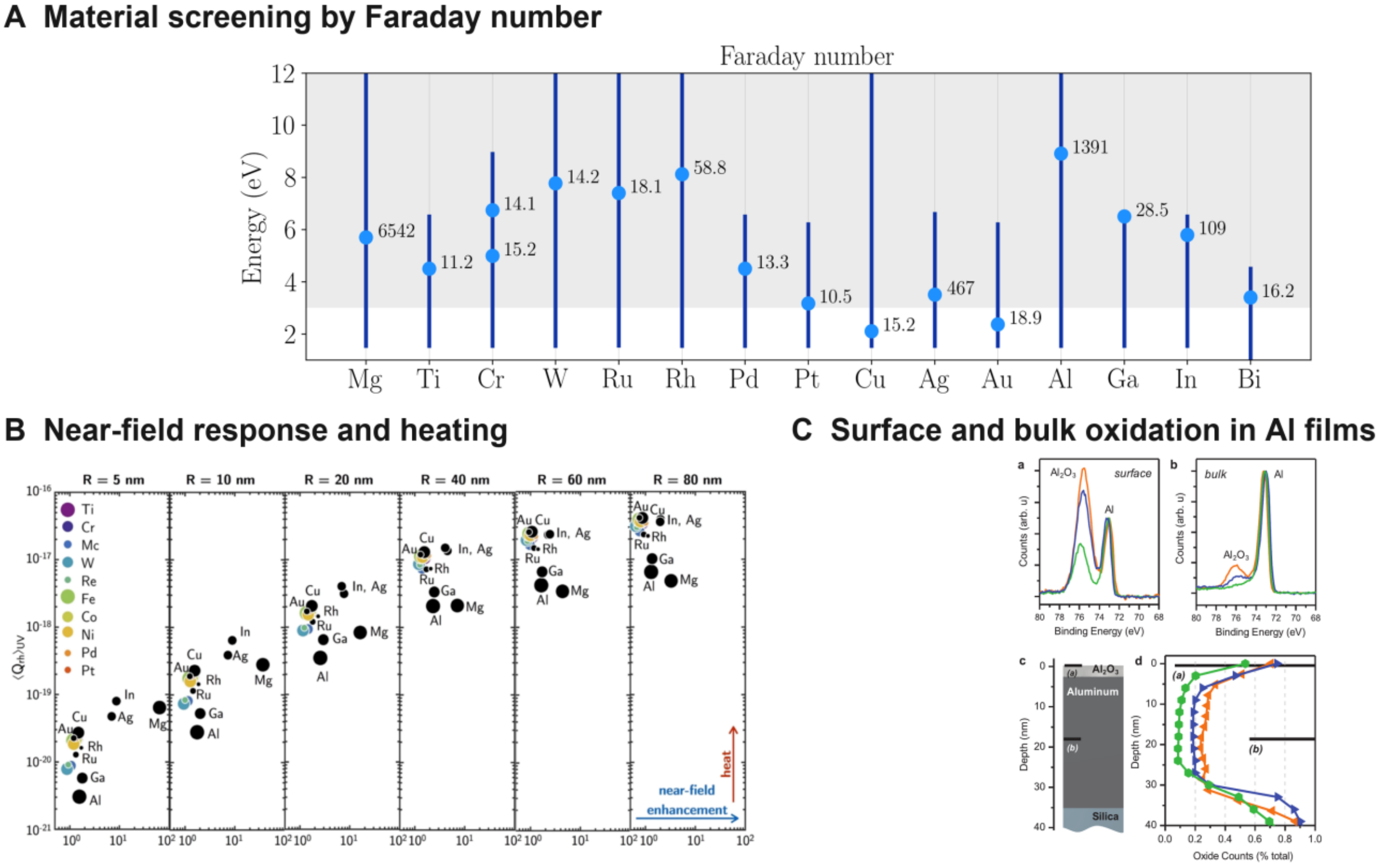

**Figure 2.** Screening of metals for UV plasmonics. (A) Faraday number (Fa) of candidate metals, given next to each dot. Dots mark the Fröhlich energy, at which $Re(\varepsilon) = -2$, lines the energy range analyzed for each metal and the shaded region photon energies above 3 eV. Reproduced with permission from Gutiérrez et al., Fig. 1 (CC BY 4.0).Ref. [24] (B) Calculated heating and near-field response of metal nanoparticles in the UV, grouped by particle radius. Reproduced with permission from Gutiérrez et al., Fig. 6. Ref.[88] (C) Al 2p spectra, film structure and oxide depth profiles for Al films deposited under different conditions. Reproduced with permission from Knight et al., Fig. 4. Ref. [96]

## 3.1.Aluminum Nanostructures

Aluminum nanostructures are the most frequently reported UV-SERS substrates.[41] Apart from an interband absorption near 1.5 eV (≈830 nm), the optical response of Al is close to that of a free-electron metal up to its plasma energy near 15 eV (≈83 nm), so Al nanostructures support resonances from the visible into the deep UV.[48,96,97] Film quality sets the starting point for patterned Al arrays. Early UV-SERS experiments at 244 nm used thin Al films.[98] Al can be deposited and patterned over large areas, so film quality affects how closely an array reproduces its design.[97,99,100] In evaporated films, deposition rate and residual gas pressure influence morphology and optical losses.[101] Oxide incorporated during growth and the native oxide at the outer surface contribute separately to the optical response (Figure 2C).[96,101] Epitaxial Al provides a smooth starting surface for patterning that sets the resonance and the distribution of hotspots.[102,103] Patterning makes geometry an experimental variable. In Al nanohole arrays, the hole diameter and period tune the optical response, with the enhanced field at the exposed hole rims (Figure 3A).[93,104,105] In Al particle arrays, size and period provide similar control. These arrays have supported deep-UV adenine SERRS (Figure 3B) and adenine Raman enhancement at 325 nm.[10,106] Arrays of the same type detected 2,4,6-trinitrotoluene (TNT) by deep-UV SERRS, and Sn-decorated Al nanorod arrays have been used to classify nitroaromatic explosives.[107,108] Measurements in the blue-violet also show how collective coupling can narrow a resonance by suppressing radiative damping.[109] Field confinement at a particular feature has been obtained with light-trapping cavities for UV Raman at 325 nm and with lithographic bowties for deep-UV resonance Raman measurements.[110,111] Replication methods repeat a chosen geometry across the substrate. Template stripping produces Al nanovoids (Figure 3C), and a reusable nanoimprint stamp extends the void geometry over larger areas.[92,112] Depositing Al over nanospheres gives repeated curved junctions by conforming to the underlying template.[11] Sol–gel nanoimprinting has also scaled up Al aperture arrays for single-molecule fluorescence at visible wavelengths.[113] Replicating the feature makes it possible to test how uniform the signal is across the patterned area; on template-stripped nanovoids, the adenine peak height varied by 15% across three substrates (Table 2).[92] For textured and porous films, the relevant area depends on how far the analyte can enter inside the pores. Al-coated black silicon presents textured features at the exposed surface.[114] By contrast, galvanic replacement in an $Al_2Mg_3$ alloy introduces internal surfaces in porous Al (Figure 3D).[115] Selective dissolution of Mg from a Mg-rich Al–Mg alloy gives nanoporous Al–Mg films whose stoichiometry, porosity and oxide content depend on the starting composition and the dealloying procedure. These films enhanced fluorescence at 360 nm and Raman scattering at 257 nm.[116] Pore size can influence both the optical response and how much of that surface the analyte reaches. The surface chemistry at those accessible sites then determines which molecules can bind to them. In Al, the analyte encounters an oxide interface whose properties can change after fabrication. Native alumina can passivate the metal and reduce contact quenching, while changing the dielectric environment and the distance from the adsorbate to the metal.[32,75,117] The oxide thickness influences the local field, and hydroxylation alters the sites available for adsorption. The state of the oxide therefore matters when comparing measurements taken shortly after fabrication with those made after storage or liquid exposure.[118] The protection needed during a measurement can be evaluated on the same geometry used for spectroscopy. Under UV illumination in water, pits can form around exposed Al apertures.[36] Tetrahedral amorphous carbon provides a thin protective layer for Al UV-SERS substrates (Figure 3E).[83] For apertures irradiated in water, the coated and uncoated images in Figure 3F show the structural protection afforded by an alumina–titania coating.[37] In $Al/Al_2O_3$ rods with 2–6 nm of oxide, the dielectric also defines the optical gap, illustrating why coating thickness has to be considered when estimating the field available to the analyte.[84] At the particle level, precursor concentration and surface chemistry can be adjusted in synthesis.[119] Polydopamine or silica coatings can improve the aqueous stability of Al nanocrystals.[120,121] Pairing structural characterization after exposure with a time series would test whether signal loss accompanies a detectable change in the structure.

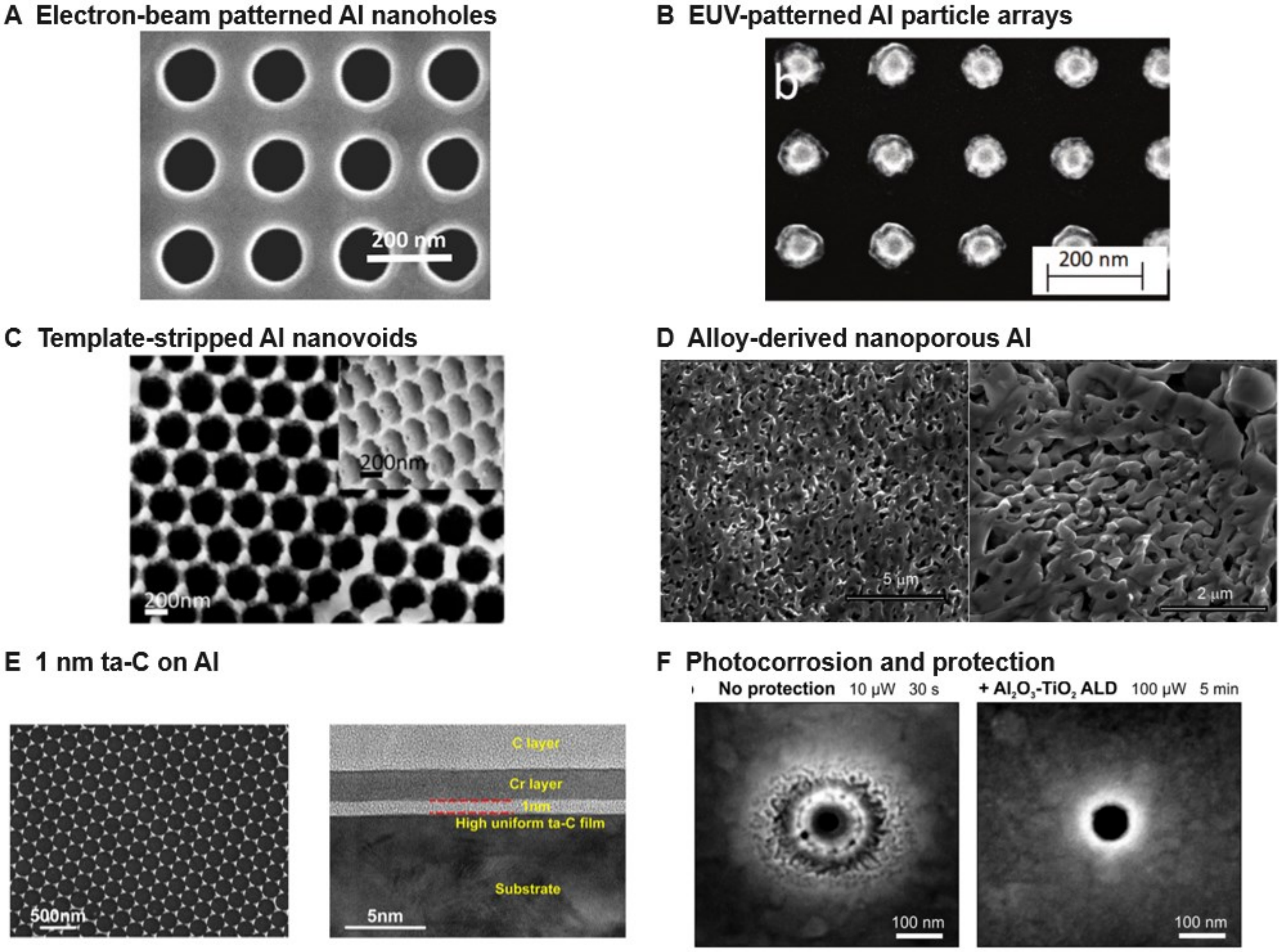

**Figure 3.** Al substrates from fabrication to surface protection. (A) Epitaxial Al nanoholes patterned by electron-beam lithography and reactive-ion etching. Reproduced with permission from Dubey et al., Fig. 1e. Ref. [93] (B) Al nanoparticle arrays fabricated by extreme-UV interference lithography. Reproduced with permission from Jha et al., Fig. 1b. Ref. [10] (C) Template-stripped Al nanovoids. From Sigle et al., Fig. 1B. Ref. [92] (D) Nanoporous Al obtained by galvanic replacement. Micrographs Reproduced with permission from Garoli et al., Fig. 1. Ref. [115] (E, left) SEM of ta-C-coated Al triangular arrays. Reproduced with permission from Wang et al., Fig. 1b. (E, right) HR-TEM cross-section of the 1 nm ta-C film deposited on a Si monitor substrate. Reproduced with permission from Wang et al., Fig. 1c. Ref. [83] (F) Uncoated (left) and $Al_2O_3/TiO_2$-coated (right) apertures exposed to UV under the indicated conditions. Reproduced with permission from Roy et al., Fig. 1b. Ref. [37]

## 3.2. Rhodium, Palladium and Platinum

**Rhodium**. Rhodium has played two roles in UV spectroscopy. Roughened Rh electrodes helped establish UV-SERS at 325 nm. Shape-controlled Rh particles later provided a way to tune the local field through concave surfaces, corners and particle junctions.[7,22,33,50,86,122] Among metals with UV resonances, Rh also has one of the highest Faraday numbers (Figure 2A).[24] Rhodium’s high cohesive and surface energies make morphology control challenging.[123] Laser ablation in liquid has yielded 20–40 nm Rh spheres with UV plasmon resonances.[124] Concave rhodium nanocubes and nanoplates exploit edges, corners, and re-entrant surfaces to localize fields.[33,122] Calculations likewise predict field concentration at the tips of Rh tripod stars.[125] Rhodium nanocavities use a different mode structure and offer polarization-dependent control of reflection and local enhancement.[50] Rh-decorated Al is discussed with its photostability in Section 4.3,[35,126] and Rh nanocube dimers used for single-protein fluorescence and UV-SERS are discussed in Section 6.[20–22]

**Palladium and platinum.** Shape and shell control in Pt and Pd particles has shown that UV-SERS depends on morphology as well as on material.[26] Excitation-dependent spectra of adenine on Rh and Pd also support a CT contribution.[9] Calculations for isolated Pd spheres smaller than 30 nm in water place their dipolar resonance between 200 and 300 nm.[127] Pd sphere-segment voids demonstrate how structuring changes the response. Films templated with 200 nm spheres yielded an EF of about 150 at 325 nm, and the enhancement tracked the UV plasmon absorption of the voids.[27] Much smaller Pd structures can be prepared by reducing a Pd salt within a lipid matrix. The lipid takes an ac-tive part in cluster formation, and the preparation temperature determines the composition and size of the product. Thermal reduction at 100 °C produced Pd clusters averaging 1.9 ± 0.5 nm in the residual lipid. At 325 nm, the EF was 948 ± 175 for the 752 $cm^{-1}$ adenine band, and calibration of the 1325 $cm^{-1}$ band gave a 29 μM LOD. A Pd–N band near 251 $cm^{-1}$ provided evidence of adenine binding, and density functional theory (DFT) calculations assigned it to coordination of the N7H tautomer through N3 and N9. The enhancement was attributed mainly to the electromagnetic mechanism, with DFT predicting a chemical contribution of about one order of magnitude for the key adenine band.[28]

## 3.3. Alternative Metals and Alloys

**Indium.** In the deep UV, the dielectric function of indium meets the condition for a localized plasmon resonance with low absorption loss.[30] Calculations comparing aluminum and indium nanoantennas showed how the choice between them changes the accessible spectral window and the balance between near-field strength and loss.[29] Kumamoto et al. tuned the resonance of In films on fused silica through the deposition thickness. At 266 nm, adenine films on these substrates gave SERRS signals up to 11 times stronger than on bare fused silica, with an estimated average EF of $10^2$ or more.[30] Gutiérrez et al. found a Faraday number for In comparable to that of Ga but excluded In from their UV screening because of its thicker oxide shell, about 5 nm against 1 nm.[24] $In@SiO_2$ core–shell particles replace the native oxide with a controlled shell.[85] As with coated aluminum, the shell acts at the same time as protection, dielectric loading and a distance-setting layer.

**Gallium.** Gallium melts at 29.7 °C, and its optical response depends on its phase. The liquid phase and the γ and δ solid phases respond in a nearly Drude-like way from the infrared to the UV, whereas the α and β phases show interband absorption already in the red.[128,129] As for Al and Mg, an oxide shell changes the UV response of Ga nanostructures.[32] Gallium nanoparticles have enabled Raman enhancement, fluorescence enhancement and photodegradation measurements on the same platform.[31]

**Magnesium.** Magnesium offers a favorable UV plasmonic response.[24] For instance, Mg nanoapertures shorten the fluorescence lifetime of p-terphenyl in solution.[25] Its reactivity, however, places strong demands on encapsulation and handling.[32] For fluorescence, a protective layer may be advantageous because it can establish a controlled emitter–metal spacing. For Raman measurements that rely on direct adsorption or CT, the same layer may remove part of the desired mechanism. Magnesium thus provides a clear example of why the preferred surface treatment depends on the observable.

**Copper and copper oxides.** Metallic copper supports localized resonances in the visible and near-infrared. Optical absorption from occupied 3d states into the sp band begins near 2.1 eV (≈590 nm), and a stronger set of interband transitions appears around 4.0–4.8 eV (≈260–310 nm). Excitation at 325 nm lies below the latter onset, and the 229–257 nm lines reach or exceed that energy range.[130–133] The oxide at the adsorption surface introduces a different set of transitions. In $Cu_2O$, allowed excitonic and interband transitions above the fundamental gap contribute to absorption from the visible into the UV. CuO absorbs across both regions through transitions with mixed interband and charge-transfer character.[134–136] Adenine’s absorption band near 260 nm extends toward 325 nm. At 325 nm the solution bands were 2–16 times as intense as at 532 nm after normalization to a perchlorate standard.[61] At the Cu interface, time-dependent DFT (TD-DFT) calculations on metal and oxide clusters identified candidate UV CT transitions from Cu to adenine (Figure 4A).[58] On Cu nanostructures, changing the excitation from 229 to 325 nm altered the relative adenine band intensities (Figure 4B).[34] The dependence of the band pattern on wavelength and adsorbate supports a chemical contribution alongside molecular pre-resonance. At 325 nm, guanine, riboflavin, 4-mercaptobenzoic acid and thiocyanate also gave spectra on these particles, whereas alkanethiols gave none.[34] Among laser-ablated particles, Au and Ag gave no measurable adenine enhancement at 325 nm, whereas all Cu-containing particles gave similar spectra with EFs of about $10^2$–$10^3$.[137] On laser-structured Cu films and nanoparticles, adenine bands were strongest at 325 nm, with a band pattern different from those at 442 and 532 nm.[58,137] Electrodeposited $Cu_2O$ supported adenine UV-SERRS with no detectable metallic Cu, and CuO gave a similar spectrum with minor band shifts.[60] On laser-patterned Cu, adenine intensity tracked the $Cu_2O$ Raman band across processing conditions. Cluster calculations predicted the strongest static enhancement for the Cu(II) oxide model. The Cu(II)-rich films gave weaker signals and also differed in morphology and exposure of the underlying Si, making the oxide contribution difficult to isolate.[58] More recently, Jin et al. observed stronger adenine bands on nominally metallic nanoporous Cu than on $CuO_x$ films at 325 nm. They resolved a band at a nominal concentration of 10 μM and proposed contributions from adsorption-dependent CT and local fields.[138] Which copper oxidation state gives the enhancement therefore remains unresolved. Because Cu and its oxides do not support a plasmon in the UV, their response is better described by the semiconductor model, in which Raman enhancement arises from coupling among molecular, substrate and molecule-to-substrate charge-transfer transitions. Unlike alumina on Al, which acts mainly as a spacer, copper oxide may thus contribute directly to the enhancement as an active interface.

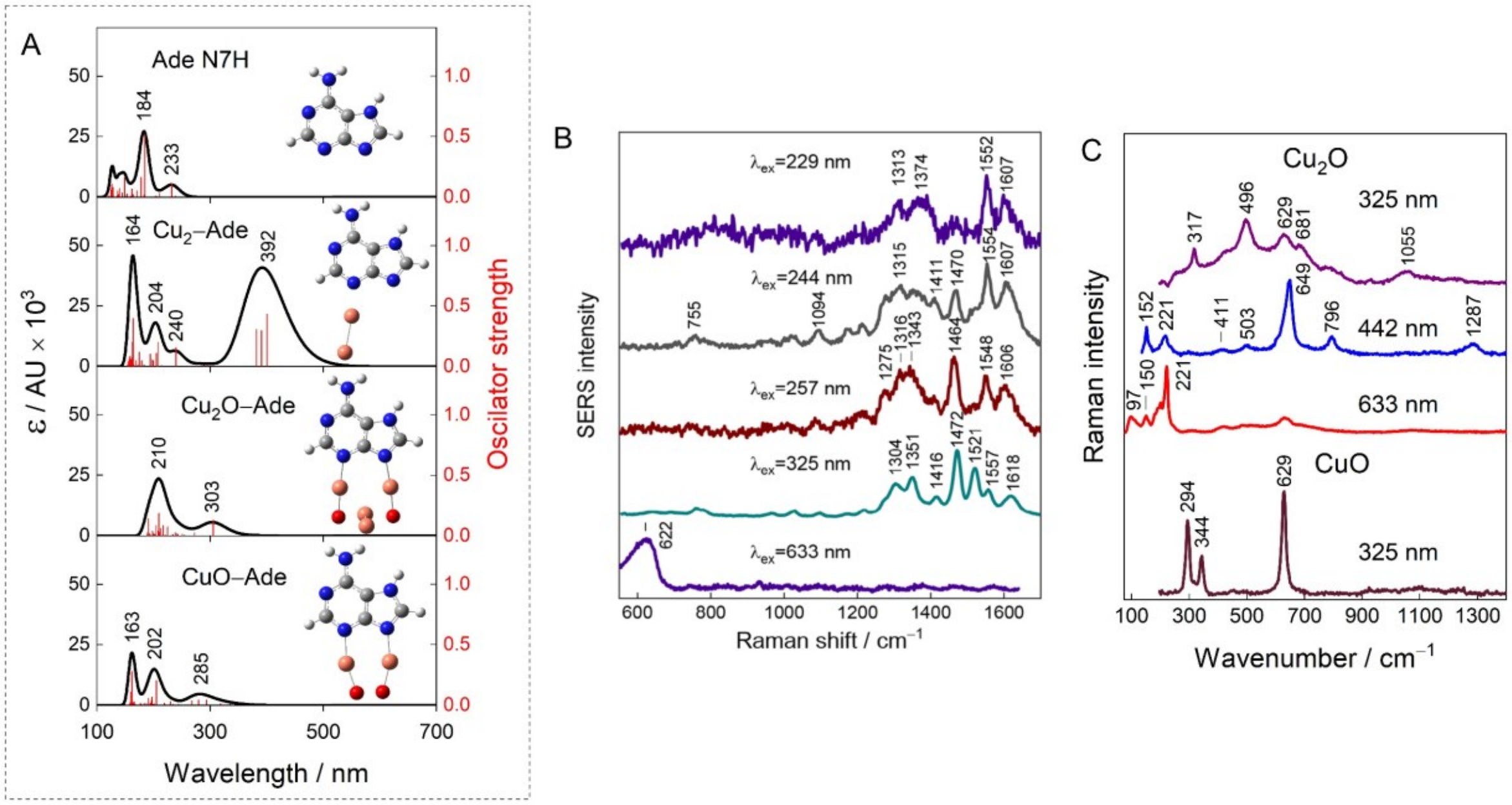

**Figure 4.** Copper interfaces in UV-SERS. (A) TD-DFT absorption spectra and oscillator strengths for the N7H tautomer of adenine and its complexes with $Cu_2$, $Cu_4O_2$ and $Cu_2O_2$ cluster models. The 392 nm band predicted for $Cu_2$–adenine is assigned to Cu-to-adenine CT in the model. Reproduced with permission from Talaikis et al. Ref. [58] (B) SERS spectra of 10 μM adenine on Cu nanostructures under 229, 244, 257, 325 and 633 nm excitation, showing changes in relative band intensities. Reproduced with permission from Yadav et al., Fig. 3C.Ref. [34] (C) Raman spectra of electrodeposited $Cu_2O$ at 325, 442 and 633 nm and of thermally prepared CuO at 325 nm, providing reference bands for phase identification. Reproduced with permission from Talaikis et al. Ref. [60]

**Cobalt.** SERS on cobalt has been studied mainly with visible excitation, on electrochemically roughened electrodes, ultrathin films over silver and self-assembled nanoparticle chains. For pyridine on cobalt, a photon-driven charge-transfer contribution was proposed.[139–142] Because the 3d band of cobalt is partly filled, interband transitions contribute to absorption throughout the visible and UV, and a broad, damped response is expected in place of a narrow plasmon resonance.[61] UV data are limited to early electrode spectra at 325 nm and a single adenine study.[8,61] Electrodeposited cobalt illustrates how potential control can probe surface bonding. At 325 nm, the C≡N stretching band of adsorbed thiocyanate shifted linearly with potential at 76 $cm^{-1}$ $V^{-1}$, close to the value reported on Rh.[8,61] For adenine, isotopic exchange and the relative intensities of ring modes supported binding through N7 and the amino group, with the ring nearly perpendicular to the electrode.[61]

**Alloys.** Alloying can shift the interband structure or combine a free-electron metal with a more oxidation-resistant component. The response of a real alloy particle or film, however, also depends on phase purity, compositional uniformity, surface segregation and oxide composition, so its optical constants and ageing need to be measured directly. Intermetallic $In_2Au$ is a recent example. Crystalline nanoparticles showed deep-UV plasmon resonances down to 280 nm in single-particle electron energy-loss measurements, which provides an optical basis for testing this composition in UV-SERS.[143] Reineck et al. reported strong UV plasmon resonances from nanoparticles of the eutectic gallium–indium liquid-metal alloy (EGaIn) suspended in ethanol.[144]

## 3.4.Semiconductors and Hybrid Platforms

As for copper oxides, semiconductor UV-SERS substrates do not necessarily rely on localized plasmons. Their response is better described by the semiconductor model of SERS.[59,60] $SnSe_2$ nanoflakes and carbon-doped $SnS_2$ nanoflowers have shown UV-excited enhanced Raman scattering.[145,146] For crystal violet on $SnSe_2$, the authors attributed the enhancement to pre-resonance Raman scattering and CT, both enabled by the strong UV absorption of the flakes.[145] The response of such substrates may involve interfacial CT, excitonic or defect-related optical absorption, adsorption-specific resonance, and local field concentration. Carbon doping can modify electronic states and adsorption, but it may also change photocatalytic activity. Mechanistic claims therefore require wavelength-dependent spectra, electronic characterization, dark controls, and tests for photochemical conversion. In silicon, interband transitions give a negative permittivity across the UV, and Si nanostructures show plasmon resonances near 250 nm.[147] Si void metasurfaces based on these resonances enhance biomolecular autofluorescence (Table 4) and the double-resonance Raman scattering of two-dimensional semiconductors.[148] In periodic Si nanobar arrays, coupling between interband polarization and lattice diffraction produces a narrow surface lattice resonance in the deep UV.[149] In dielectric photonic crystal slabs coated with $ZrO_2$, angle-resolved transmission measurements revealed symmetry-protected bound states in the continuum at deep-UV wavelengths.[150]

Hybrid metal–dielectric gratings offer a further alternative by combining a metal response with diffractive or guided-mode effects.[151] Wafer-scale Al–Si gratings support hybrid modes in the UV and visible and were designed to reduce ohmic loss. With adenine at 325 nm, the authors reported enhancement of up to five orders of magnitude relative to an Al film (Figure 5D).[151] The response of such gratings also depends on incidence angle, polarization, fabrication tolerance, and substrate index. A hexagonal boron nitride (hBN) nanosheet film over Ag nanoparticles gave a substrate usable with both visible and 325 nm excitation and stable over long storage, which the authors attributed to combined electromagnetic and chemical enhancement.[152] Among other metals, Mo nanohole arrays were designed as deep-UV plasmonic substrates and gave the lowest adenine concentration in Table 2.[153] The comparison of these platforms with aluminum or rhodium must nevertheless use common measurements: local and far-field spectral response, analyte accessibility, temporal stability, dose dependence, mapping statistics, and surface chemistry. Without those controls, a different material class can appear superior because it has been evaluated by a different standard. Figure 5 compares Rh and other UV platforms that use controlled particle morphology, metal–dielectric gratings, shells or hybrid interfaces.

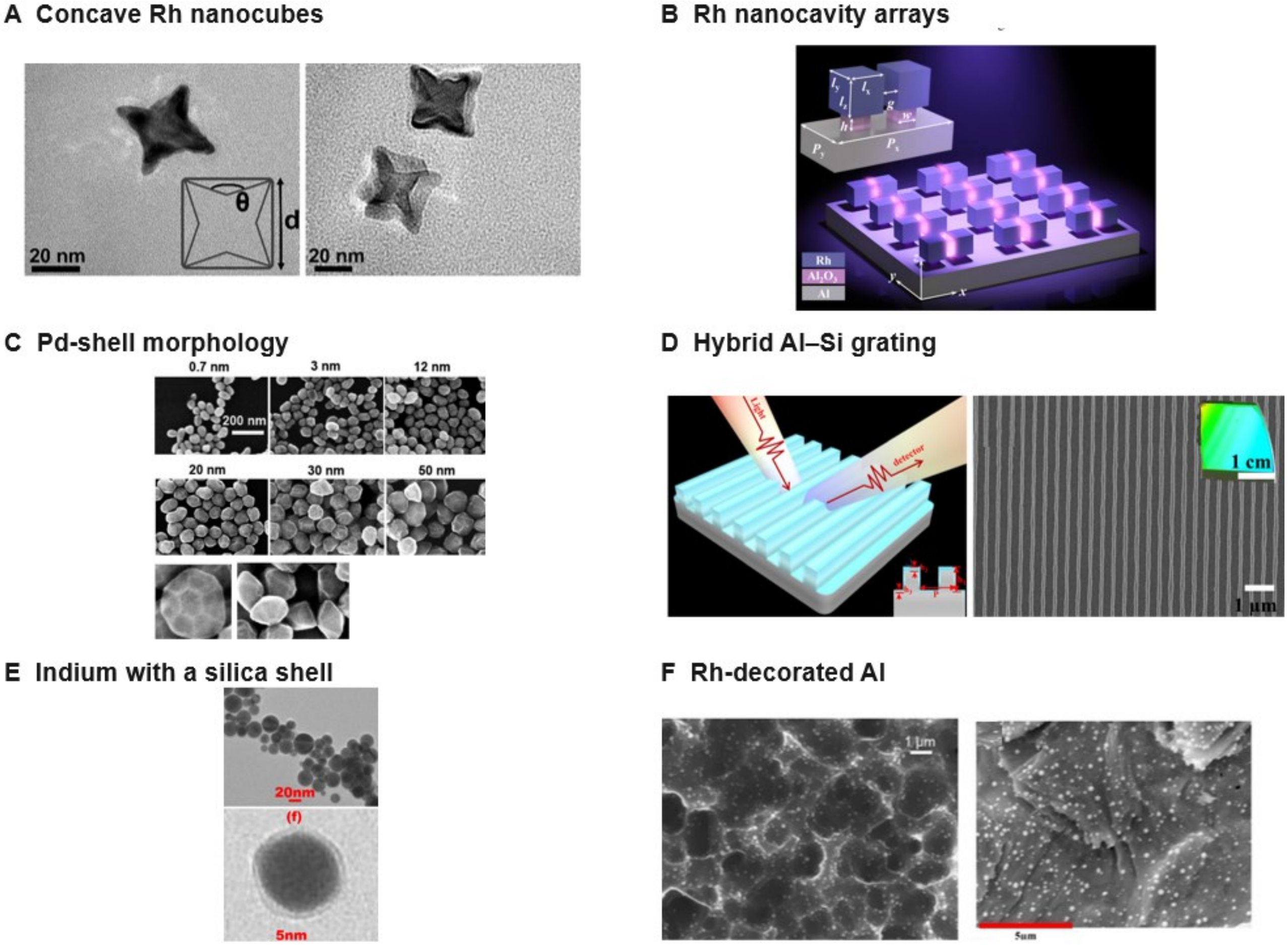

**Figure 5.** Rhodium and alternative UV-enhancement platforms. (A) TEM of concave Rh nanocubes. Reproduced with permission from Kumar and Soni, Fig. 5a,b. Ref. [33] (B) Proposed Rh nanocavity array. Reproduced with permission from Xie et al., Fig. 1. Ref. [50] (C) Au@Pd particles with different Pd-shell thicknesses. Reproduced with permission from Cui et al., Fig. 5.Ref. [26] (D) Optical scheme and SEM of a hybrid Al–Si grating. Reproduced with permission from Zheng et al., Fig. 1b,c.Ref.[151] (E) In nanoparticles with a nominal 2 nm silica shell. Reproduced with permission from Das and Soni, Fig. 1c,f.Ref.[85] (F) Rh-decorated Al Reproduced with permission from Banerjee et al., Fig. 1b (left), and Zou et al., Fig. 1B (right).Ref.[35,126]

# 4. Adsorption, Benchmarks, and Photostability in UV-SERS

## 4.1. Adsorption and Molecular Access

A UV hotspot contributes to the measured signal only when the analyte reaches it in a chemically meaningful state. This condition is easy to overlook because electron microscopy and field simulation usually characterize the substrate before analyte exposure. In practice, adsorption may be limited by oxide chemistry, electrostatic interactions, hydration layers, ligands, steric exclusion, or diffusion into pores and gaps. The population that generates the spectrum can therefore differ from the population implied by the deposited concentration. The orientation of a surface-bound molecule changes how its Raman tensor projects onto the local electric field. Relative intensities can therefore report adsorption geometry when supported by isotope labeling, calculations or another surface-sensitive measurement.[9,60,61] The binding geometries assigned on $Cu_2O$ and Co illustrate how the same adenine probe can give different relative intensities as the interface changes. Relative band intensities have also tracked reorientation of an electrode-bound enzyme in visible SERRS.[154] For UV-SERRS, molecular resonance and adsorption can both select the bands that are enhanced.[11,93] Oxide and protective layers determine both distance and chemistry. Aperture passivation can also suppress nonspecific adsorption or confine tethering to the aperture floor.[155,156] Hydroxylated alumina may favor adsorption of one molecular class while excluding another. A carbon layer or silica shell can reduce direct metal contact and protect a fragile analyte, but it can also suppress charge transfer. In a protein experiment, a spacer may preserve conformation and reduce quenching. In an electrochemical nucleobase experiment, it may remove the interface that generates selectivity. Surface treatment must therefore be chosen against the measurement mechanism rather than applied as a universal solution to oxidation. Accessible hotspot volume should be measured or estimated separately from geometric hotspot volume. For pores and apertures, transport can be tested by concentration-dependent occupancy or fluorescence correlation.[157–159] For dimers, analyte size and surface functionalization can be compared with the gap distribution. For rough films, Raman mapping can reveal whether strong signals arise from a sparse subset of sites. These measurements connect fabrication statistics to the number and state of molecules that actually contribute.

## 4.2. Adenine UV-SERS Benchmarks

Table 2 reports eight selected adenine studies with stated references or detection criteria. The 229–266 nm examples illustrate the distinction between local and mean EFs (Figure 6A,C) and, for Al films over nanospheres, the contribution of molecular resonance to the total enhancement (Figure 6B). At 325 nm, a recognizable 1609 $cm^{-1}$ band on Mo nanoholes at $10^{-10}$ M establishes an endpoint for the dried samples (Figure 6E).[153] On hBN-coated Ag, the spectral endpoint was $10^{-7}$ M (Figure 6F).[152] The Cu/Ag particle study used calibration and blank noise to estimate a 1.8 μM limit of detection at the same excitation wavelength (Figure 6D).[137] On laser-patterned Cu, 10 μM was the lowest tested concentration with a signal-to-noise ratio (S/N) above 3 for the 1472 $cm^{-1}$ band.[58] A direct comparison would use the same loading protocol, concentration series, and detection rule.

**Table 2**. Selected quantitative adenine UV-SERS and UV-SERRS benchmarks.

| Study, platform, $\lambda_{ex}$ | Reported benchmark and criterion | Sample and EF reference | Acquisition |
| --- | --- | --- | --- |
| Sigle 2013.[92]<br>Template-stripped Al nanovoids; 244 nm | Mean EF 60–100; estimated local EF $\approx 10^6$. Ensemble intensity ratio; 15% peak-height variation across three substrates | Wet 1 mM adenine under a quartz coverslip. Rough Al and solution references; local EF from modeled hotspot volume | 1500 W $cm^{-2}$; 5 μm spot (40×/0.5 NA); 10 × 30 s. Molecules replenished by diffusion |
| Sharma 2016.[11]<br>Al FON, 210 nm spheres; 229 nm | $EF_{SERS}$ $1.08 \times 10^3$; total EF $1.55 \times 10^6$. Ensemble EF from 6–12 spectra per substrate | Adsorbed from 1 mM, rinsed, dried. Flat Al mirror gives $EF_{RR}$ ($\approx 1.4 \times 10^3$); solution Raman reference; monolayer assumed (lower limit) | 3 mW; 20 μm spot; 5–60 s; 3 spectra at each of 2–4 spots. Spinning cell |
| Dubey 2021.[93]<br>Epitaxial Al nanoholes; 266 nm (CW) | EF up to $\approx 10^6$. Spectra compared on nanoholes, unpatterned Al and quartz | Sublimated ≈1 nm adenine film; film thickness gives the molecule number | Power, spot and exposure not reported; 77× reflective objective |
| Kumar and Soni 2022.[33]<br>Rh concave nanocubes; 266 nm (CW) | Mean EF $4.5 \times 10^5$ from the 1316 and 1582 $cm^{-1}$ bands; six locations. Concave, rectangular, and triangular nanoparticle shapes compared at one concentration | 20 μL of 1 μM adenine (ethanol) dried on the particle film. Reference: 10 mM adenine dried on Si; molecule numbers from deposited amount per spot area | 0.3–0.4 mW;<br>~1 μm spot, 40×/0.49 NA; 20 s. Stage moved between acquisitions |
| Zhang 2025.[152]<br>hBN-coated Ag nanoparticles; 325 nm | Spectral endpoint $10^{-7}$ M. The 1335 $cm^{-1}$ band identifiable at the lowest concentration; points average nine spectra from three substrates | Substrate soaked 2 h in $10^{-3}$–$10^{-7}$ M adenine and dried | 12 mW; 15× objective, spot not reported; 1 s. Static |

| **Study, platform, $\lambda_{ex}$** | **Reported benchmark and criterion** | **Sample and EF reference** | **Acquisition** |
| --- | --- | --- | --- |
| Talaikis 2026.[58]<br>Laser-patterned Cu film; 325 nm | S/N endpoint ≈10 μM: 1472 $cm^{-1}$ band with S/N > 3; 1 μM indistinguishable from noise | Cu/oxide substrate incubated in adenine solution, rinsed and dried | 2 mW; 40×/0.50 NA, spot not reported; 1 s per spot, 100 spots. Static |
| Talaikis 2026.[137]<br>Laser-ablated Cu/Ag particles; 325 nm | Blank-based LOD 1.8 μM from the 1474 $cm^{-1}$ calibration. EF 566 ± 49 at 100 μM | 15 μL of 3–1000 μM adenine dried on particle deposits. Solution reference with estimated molecule numbers | 2 mW; 40×/0.5 NA, spot not reported; 10 × 30 s. Translated at 15–25 mm/s |
| Liu 2026.[153]<br>Mo nanoholes; 325 nm | Spectral endpoint $10^{-10}$ M. The 1609 $cm^{-1}$ band visible at the lowest concentration (Figure 6E); estimated EF ≈$10^7$ | 10 μL aliquots dried. Normal Raman of adenine dried on Si; EF from the concentration ratio, assuming uniform spreading | Power not reported; 40× Near-UV objective, spot not reported; 80 s. Static |

**Abbreviations**: CW, continuous wave. EF, enhancement factor. FON, film over nanospheres. LOD, calibration-based limit of detection, LOD = 3s/b, where b is the calibration slope and s the standard deviation of the stated noise source. An endpoint is the lowest concentration tested that meets the study’s stated spectral criterion. The reported concentrations refer to the solutions used for preparation and do not specify hotspot occupancy. Das and Soni reported 0.05 fM on $In@SiO_2$ at 325 nm from a regression against log concentration; the value is not included because the resulting 3s/b is on the logarithmic scale and its conversion to a concentration threshold was not specified.[85]

The values in Table 2 span about five orders of magnitude. Enhancement factors range from a mean EF of 60–100 on Al nanovoids to an estimated EF of about $10^7$ on Mo nanoholes, and the lowest reported concentrations range from $10^{-10}$ M to $10^{-5}$ M. In our view, most of this spread reflects differences in definition and protocol in addition to substrate performance. The enhancement factors were calculated against different references (rough Al, flat mirrors, quartz, normal Raman spectra) and with different estimates of the number of contributing molecules. The concentrations refer to wet, adsorbed, sublimated or dried samples and combine spectral endpoints with blank-based limits of detection. The photon dose at which each value was obtained is not part of the comparison. All entries concern one analyte, adenine, whose resonance contribution changes between 229 and 325 nm. Table 2 therefore cannot rank the platforms. A ranking would require, on each substrate, the same loading protocol, a blank-based detection rule, a stated photon dose and at least one analyte without molecular resonance at the excitation wavelength.

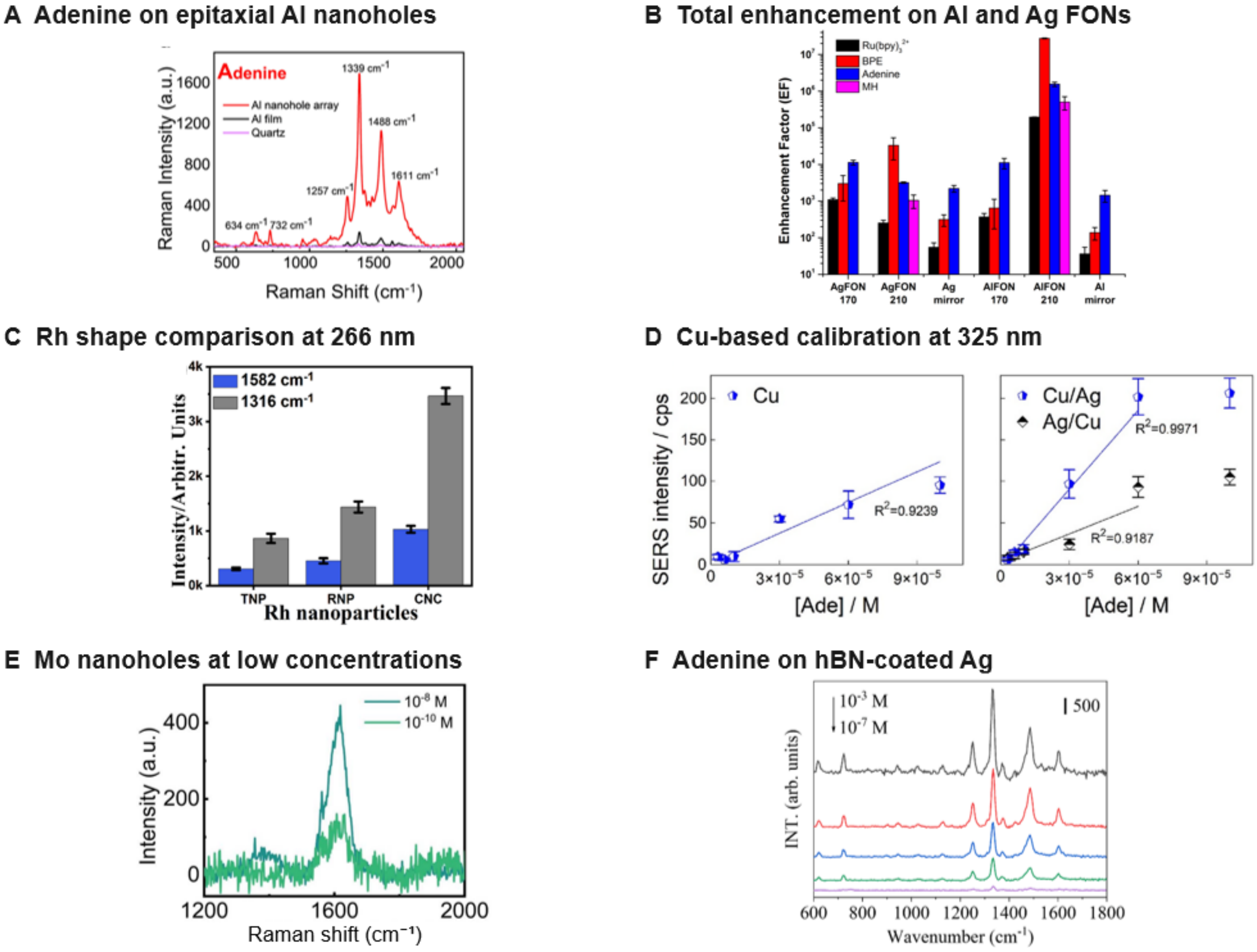

**Figure 6.** Adenine UV-SERS and UV-SERRS benchmarks. (A) Adenine spectra on Al nanoholes, Al film and quartz. Reproduced with permission from Dubey et al., Fig. 2a.Ref. [93] (B) Ensemble-averaged enhancement at 229 nm for four probes on Al and Ag films over nanospheres (FONs) and flat mirrors. The total EF on the FONs includes the molecular-resonance contribution where present. Mirror values reflect molecular resonance. Reproduced with permission from Sharma et al., Fig. 3.Ref.[11] (C) Adenine band intensities across Rh particle shapes. Reproduced with permission from Kumar and Soni, Fig. 8b.Ref.[33] (D) UV-SERS calibration for Cu and Cu-based bimetallic particles. Reproduced with permission from Talaikis et al., Fig. 10B.Ref.[137] (E) Adenine spectra around the 1609 cm$^{-1}$ band at nominal concentrations of $10^{-8}$ and $10^{-10}$ M on Mo nanoholes. Reproduced with permission from Liu et al., Fig. 3c, with the horizontal axis label corrected to Raman shift (cm$^{-1}$).Ref.[153] (F) Adenine concentration series on hBN-coated Ag at 325 nm. Reproduced with permission from Zhang et al., Fig. 5a.Ref.[152]

### 4.3. Photochemical and Structural Stability

In UV spectroscopy, the excitation that produces the signal can also alter the analyte or the substrate during the measurement. Absorption that creates molecular-resonance enhancement also deposits energy in the analyte. Within the part of the hotspot accessible to the analyte, stronger fields can increase the excitation rate. Metals and oxides may catalyze reactions, while dissolved oxygen, water, and surface defects provide additional pathways. The photon dose experienced by a molecule inside a hotspot can therefore differ substantially from the dose estimated from incident power alone. Three types of time dependence should be separated. Photobleaching reduces fluorescence emission without necessarily producing a Raman-visible product. Photodegradation changes molecular structure and can create, remove, or shift Raman bands. Substrate evolution changes resonance, adsorption, or background through oxidation, corrosion, heating, or restructuring.[36,37] Gallium nanoparticle experiments that combine Raman, fluorescence, and photodegradation show that these processes can coexist.[31] Resonant Rh nanocubes likewise enhanced Raman scattering and accelerated p-aminothiophenol decomposition under UV illumination.[122] Dose-dependent UV-SERS studies on aluminum–rhodium platforms similarly demonstrate that spectral evolution can be used to follow biomolecular degradation.[35] The same Al–Rh substrate can be assessed by the first spectrum and by how its bands change during repeated exposure (Table 3). At 325 nm, increasing Rh coverage strengthened selected bands in the first scans of drop-cast adenine. When the same positions were revisited, the fitted decay time of the 1331 $cm^{-1}$ band increased from about 99 s on Rh-free Al to 204 s at 11.49% Rh coverage. Zou et al. tentatively assigned the evolving bands near 1000–1100 $cm^{-1}$ to oxidation products and proposed a role for hot carriers.[35] At 266 nm, the 30 min mean intensity of vapor-deposited adenine decreased with increasing Rh coverage. A separate sequence at lower irradiance showed slower loss of the 1330 $cm^{-1}$ band with increasing coverage. Slower band loss is the common observation across the two studies. The first scans at 325 nm and the 30 min mean at 266 nm describe different stages of exposure, and the two loading methods affect how adenine may reach the Rh–Al junction.[35,126]

**Table 3.** Acquisition and adenine band decay on Rh-decorated Al.

| Study | Sample and excitation | Intensity comparison | Stability measurement |
| --- | --- | --- | --- |
| Banerjee 2024.[126] | ≈2 nm vapor-deposited adenine on porous Al; 266 nm | Six consecutive 300 s spectra at ≈3.8 W $cm^{-2}$. The 30 min mean signal decreased with increasing Rh coverage | Separate sequence of 30 spectra over 15 min at ≈0.8 W $cm^{-2}$. Linear slopes of the 1330 $cm^{-1}$ intensity were shallower at higher coverage |
| Zou 2025.[35] | Drop-cast 0.5 mM aqueous adenine on rough Al; 325 nm | Selected bands in the first map grew at higher Rh coverage. Each map sampled 16 positions at 10 s per position | Six maps revisited the same positions. The exponential time constant of the 1331 $cm^{-1}$ peak rose from 98.83 ± 2.82 to 203.98 ± 6.30 s (0 to 11.49% Rh) |

A matched experiment would record the early spectrum and follow the same band across Rh coverages at fixed excitation wavelength, loading protocol, and dose. Changing the loading method under the same illumination conditions would then test whether access to the enhanced field contributes to the different intensity trends. The signal from adenine on Cu can depend on which oxide is present during acquisition. Storage tests tracked adenine intensity over time. Separate photocatalysis and laser-heating studies showed that $Cu_2O$ can change phase.[34,38,39,58,137] On substrates with similar starting morphology, a dose series could follow the same adenine band and check the oxide before and after irradiation at the sampled sites. $Cu_2O$ gives a strong band near 649 $cm^{-1}$ at 442 nm, and the CuO bands near 294 and 344 $cm^{-1}$ provide complementary markers (Figure 4C).[60,160,161] Raman spectra from a solution normalized to an internal standard provide a baseline for adenine’s own wavelength dependence.[61]

## 5. UV-enhanced intrinsic fluorescence

UV excitation that selects Raman bands through molecular resonance can also be used to detect biomolecules through their intrinsic fluorescence. Protein autofluorescence predominantly emanates from aromatic amino acid residues capable of absorbing and emitting light in the UV spectrum such as tryptophan (Trp), tyrosine (Tyr), and phenylalanine (Phe).[40] Absorption typically occurs in the 260-290 nm range, with emission in the range 300-400 nm.[62] Tryptophan or tyrosine amino acid residues are contained in more than 90% of mammal or bacterial proteins, making them naturally UV fluorescent.[62] As a result, autofluorescence spectroscopy has become a pivotal tool applied across diverse fields, including biomedical research, pharmaceuticals, and biotechnology.[162–165] The presence of intrinsic emitters within the protein opens fascinating prospects to detect and investigate the dynamics of label-free proteins without introducing any external fluorescent label.[166–168] Multiple studies have demonstrated that fluorescent labeling can significantly perturb the very systems it aims to probe, pointing out the need for careful label selection and experimental design to minimize artifacts in fluorescence-based assays.[169] Structural artifacts include the collapse of intrinsically disordered proteins induced by FRET fluorophores,[170] and the destabilization of actin filaments upon tetramethyl rhodamine modification.[171] Labels have also been shown to alter biomolecular interactions, affecting competitive binding,[172] protein–ligand reaction kinetics,[173–175] and membrane protein dynamics.[176] Hydrophobic probes can introduce non-specific binding artifacts,[155,177,178] while water-soluble fluorophores may unexpectedly interact with lipid bilayers.[179] Using the intrinsic protein autofluorescence rules out all these issues related with the external fluorescence labelling. The extension of UV autofluorescence from ensemble-based measurements to the single-molecule level faces substantial obstacles. Relative to conventional organic fluorescent dyes, aromatic amino acids possess smaller absorption cross-sections, lower fluorescence quantum yields, and reduced photostability.[40,62] Tryptophan, although the most fluorescent aromatic amino acid, still presents multiple detection challenges in single-protein studies. Its absorption cross-section is typically 10–50 times lower than that of synthetic dyes. Moreover, its 13% quantum yield in water is often diminished by an additional order of magnitude within proteins due to intramolecular electron and energy transfer.[16,17,73] Furthermore, the limited photostability of tryptophan restricts the use of elevated excitation powers that might otherwise compensate for its weak absorption and emission.[180–183] This photostability limitation represents the most critical barrier to single-protein autofluorescence detection, where the fluorescence brightness is a key performance indicator. Parts of the aforementioned challenges can be compensated by considering large proteins featuring several tens of tryptophan residues. However, despite being broadly distributed among eukaryotic proteins, tryptophan remains one of the rarest amino acids,[184] and consequently, most proteins contain only few residues. A survey over 20,000 human proteins in the UniProt database reveals that the average human protein harbors approximately seven Trp residues, with half of all proteins containing between one and five.[19,185] While this is not a problem for ensemble-based methods where the protein concentration can be increased so as to accommodate enough signal, it underscores a critical limitation for single-molecule approaches aiming to detect individual proteins. To fully leverage UV autofluorescence detection and enable label-free analysis across a diverse protein library, the sensitivity of single-protein UV autofluorescence spectroscopy must be enhanced in order to reach the level of a few Trp residues, strengthening the interest for UV plasmonics. Earlier pioneering works on UV autofluorescence correlation spectroscopy (UV-FCS) focused on β-galactosidase (156 Trps),[180,186] hemocyanin (148 Trps),[181] phosphofructokinase oligomers (340 Trps) [182] or protein amyloid fibrils (>500 Trps).[187,188] Seeger's team demonstrated single-molecule label-free detection of the protein β-galactosidase using one-photon UV excitation,[180,186,189] building on their earlier study on one-photon excitation imaging of a single UV dye, 2,2‴-dimethyl-p-quaterphenyl.[190] In a similar vein, Basché's team in 2002 managed to detect a 24-meric hemocyanin using two-photon excitation (TPE).[181] Their findings shed light on the pros and cons of TPE, suggesting that achieving TPE fluorescence imaging of single Trps might be extremely challenging. Further, TPE-based spectroscopy was employed to explore protein aggregation, concluding that TPE is less sensitive than one-photon excitation.[187] Later in 2014, Gratton’s group implemented three-photon excitation fluorescence correlation spectroscopy to monitor oligomerization equilibria of rat liver phosphofructokinase.[182] A remarkable feature of this study stands in the use of a large area photomultiplier detector placed directly below the sample to maximize the UV collection efficiency of Trp autofluorescence with a minimal use of optical elements. Improving the net detected UV photon count rate is essential to enable real-time investigation of single proteins in their native state. The fluorescence enhancement factor $\eta_F$ can be decomposed into three key contributions: excitation intensity gain $\eta_{exc}$, quantum yield gain $\eta_\phi$, and collection efficiency gain $\eta_{coll}$.[64] The quantum yield gain is determined by the ratio of radiative rate enhancement $\eta_{\Gamma rad}$ to total decay rate enhancement $\eta_{\Gamma tot}$, giving $\eta_F = \eta_{exc}\, \eta_{coll}\, \eta_{\Gamma rad} \, / \, \eta_{\Gamma tot}$. Notably, $\eta_{\Gamma tot}$ also corresponds to the fluorescence lifetime reduction. Three critical components thus determine the overall enhancement.[63,65,191] First, the excitation gain (defined as the ratio of electric field intensity inside the nanoantenna to that in free space) addresses the inefficient excitation arising from the emitter-light wavelength size mismatch. Optical antennas, typically metallic, overcome this by compressing light via localized surface plasmon resonances (LSPR) or surface plasmon resonances (SPR) to volumes far below the diffraction limit, achieving significant excitation enhancement.

Second, the nanoantenna can improve the emitter’s quantum yield by enhancing the radiative decay rate through the Purcell effect,[192] a phenomenon that is more prevalent for low quantum yield emitters. This effect initially introduced by Purcell in 1946 for resonant cavities is quantified by the Purcell factor $F_P = \frac{3\lambda^3}{4\pi^2}(Q/V)$, were $\lambda$ is the wavelength in the medium, $Q$ is the cavity quality factor, and $V$ is the cavity mode volume. To maximize $F_P$ at a given wavelength, one can use either high-Q dielectric cavities (with larger mode volumes) or plasmonic cavities (with extremely small mode volumes).[65,68] Third, the collection gain measures how efficiently a microscope objective collects emitted light. Like their microwave counterparts, optical antennas can direct the emission pattern, making it more directional.[64,80] These general fluorescence enhancement concepts were translated to the UV regime. The first report used zero-mode waveguide nanoapertures (ZMW) milled in an opaque aluminum film to detect the label-free autofluorescence of single β-galactosidase proteins diffusing in solution (Figure **7A**).[14] The simple geometry and reproducible fabrication of ZMWs make them valuable benchmark platforms to assess UV plasmonics fluorescence enhancement, with less dispersion from sample to sample than nanogap antennas. An additional benefit of ZMWs stands in their operation on a quasi-dark background, ensuring low noise in the measurements.[14,15] A challenge of UV microscopy is that the choice for high numerical aperture objectives is restricted to values typically below 0.8. To overcome this limitation, the ZMW nanoaperture was combined with a microreflector to improve the UV autofluorescence collection at high angles.[18] This so-called UV optical horn antenna achieved efficient collection up to 85° angle together with plasmonic fluorescence enhancement and background screening (Figure **7B,C**). Diffusing β-galactosidase proteins (156 tryptophan residues) and immobilized β-galactosidase-streptavidin conjugate (180 tryptophan residues) could be detected, with a net brightness improvement up to 9.5×. The UV horn antenna also enabled the study of β-galactosidase unfolding and dissociation upon urea denaturation.[18] It was shown that the tetrameric β-galactosidase protein first unfolds into a globular structure which then dissociates into unfolded monomers, in agreement with ensemble-based spectroscopy results. The integration of a UV horn antenna for autofluorescence enhancement with spectral and temporal gating for background suppression, together with antioxidant treatment, enabled UV-FCS detection of a thermonuclease (TNase) protein containing a single tryptophan residue.[19] As most proteins contain only a few tryptophan residues, detecting single-tryptophan proteins dramatically expands UV-FCS applicability to a vast library of proteins.

Although these experimental studies report enhanced light-matter interaction in the deep UV range, the use of weakly resonant plasmonic devices (ZMWs, horn antennas) limits the local field enhancement. To overcome this limitation, dimers of 30 nm rhodium nanocubes have been self-assembled into rectangular nanoapertures.[22] Rhodium is a good alternative to aluminum for deep UV plasmonics,[44,50,86,122,124] with the additional benefits of the absence of a surface oxide layer and an increased resistance to UV photoinduced corrosion. Self-assembly of nanoparticles is a simple approach to realize nanogaps with nanometer dimensions,[193–195] leaving significant accessible space for target molecules to diffuse into the plasmonic hot spot during UV-FCS experiments. Average autofluorescence enhancement factors of 40× and 120× have been reported for streptavidin and hemoglobin (Figure **7D**),[22] together with detection volumes down to 40 zeptoliter ($10^{-21}$ L) allowing UV-FCS at concentrations exceeding 50 µM.[158,196] The higher enhancement factor observed for hemoglobin is related to its lower apparent quantum yield for tryptophan emission of about 0.5%, while streptavidin’s quantum yield is approximately 3%. Low quantum yield emitters allow to fully exploit the nanoantenna’s ability to enhance the radiative rate in order to reach higher enhancement values.[197,198]

Photostabilization concepts derived for visible dyes can be extended to the intrinsic UV autofluorescence of proteins. Additional chemical agents aim to further promote photostability by quenching the triplet and/or radical states. These states can be effectively neutralized using radical scavengers such as glutathione (GSH), butylated hydroxytoluene (BHT), vitamin E, and other antioxidants. These compounds rapidly interact with and stabilize radical species, preventing them from quenching fluorescence emission. Typical antifading agents involve (i) reductants such as ascorbic acid (AA),[199,200] n propyl gallate (nPG),[199,200] Trolox,[201,202] or DABCO,[199,203] (ii) the combination of a reducing and oxidizing system (ROXS, ascorbic acid and methyl viologen) [203,204] and (iii) triplet and radical state quenchers such as 2-mercaptoethylamine (MEA, cysteamine),[205] β-mercaptoethanol (BME) [206] or glutathione (GSH).[207] Combining of enzymatic oxygen scavenging systems with chemical antifading agents can promote the protein photostability, reduce the photobleaching probability and improve the intrinsic UV autofluorescence of natural proteins and amino acids.[72] It was observed in ref.[71] that the reductant nPG associated with PODCAT oxygen scavengers improved the signal by about 2-fold for different proteins, while ascorbic acid, Trolox and MEA were found to be valuable alternatives. Mercaptoethylamine (MEA also known as cysteamine) or gluthatione (GSH) improve the autofluorescence of TNase and LicT proteins up to 8× (Figure **8**).[19] These approaches significantly expand the capabilities of label-free protein detection in the UV range and enhances our understanding of photochemical degradation mechanisms. Furthermore, it can be combined with plasmonic enhancement to amplify the signal and shorten excited-state lifetimes. Table 4 shows why the figures of merit differ between these experiments. In fluorescence correlation measurements of diffusing proteins, the signal depends on molecular brightness, background and occupancy. For a protein molecule trapped in a gap or an aperture, the photon budget before bleaching determines how long the same molecule can be followed at a given brightness.

.

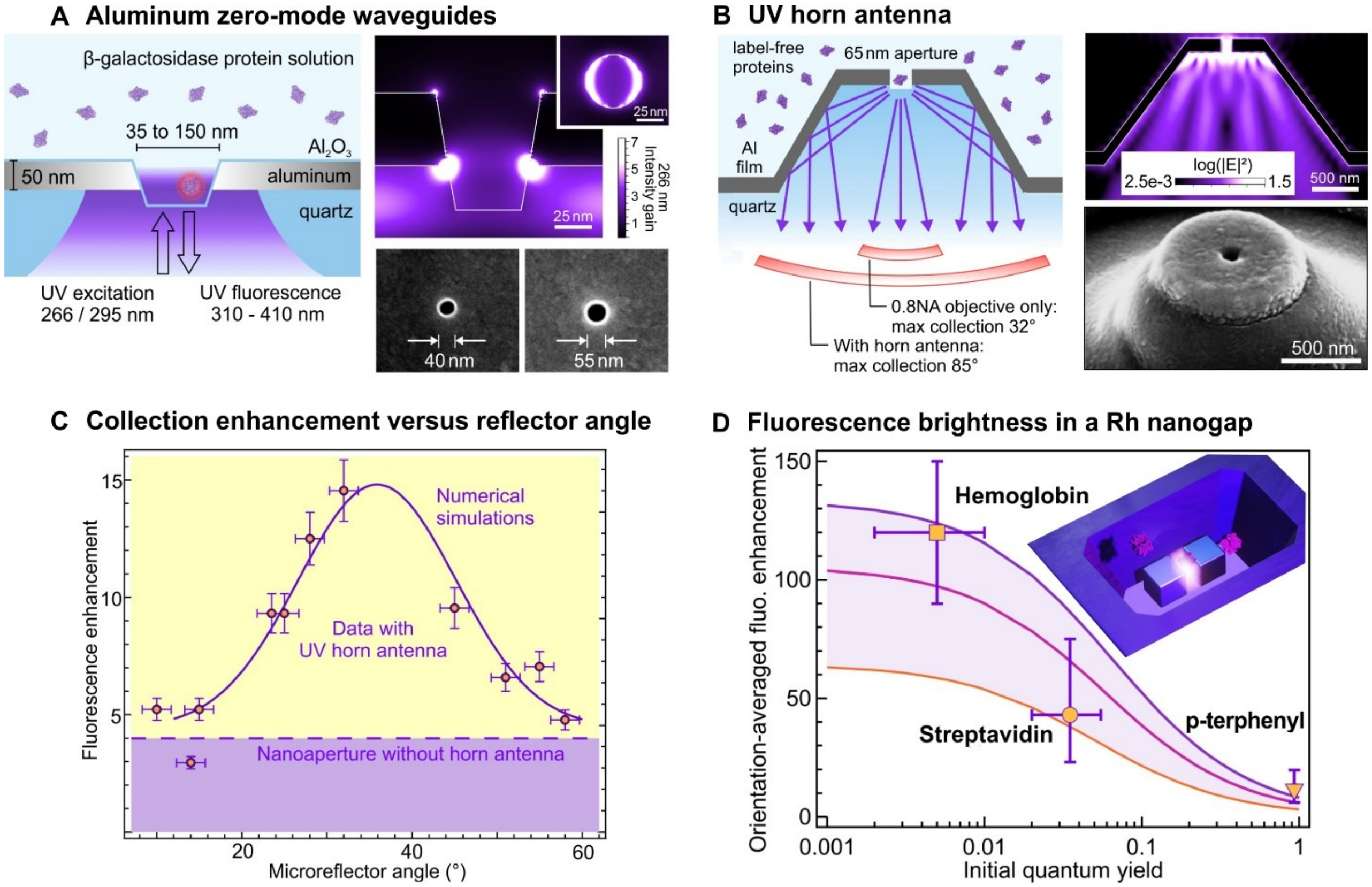

**Figure** 7. Nanoapertures and antennas for intrinsic UV fluorescence. (A) Al zero-mode waveguide geometry, aperture SEM image and modeled excitation field. Reproduced with permission from Barulin et al., Fig. 1a–c.Ref.[14] (B) UV optical horn geometry. (C) hornMeasured p-terphenyl fluorescence enhancement and count rate per molecule versus horn cone angle at 266 nm, with numerical simulations (line). Reproduced with permission from Barulin et al., Fig. 1a,g.Ref.[18] (D) Calculated and measured fluorescence gains in Rh nanogaps versus the emitter’s initial quantum yield. Reproduced with permission from Roy et al., Fig. 4e.Ref.[22]

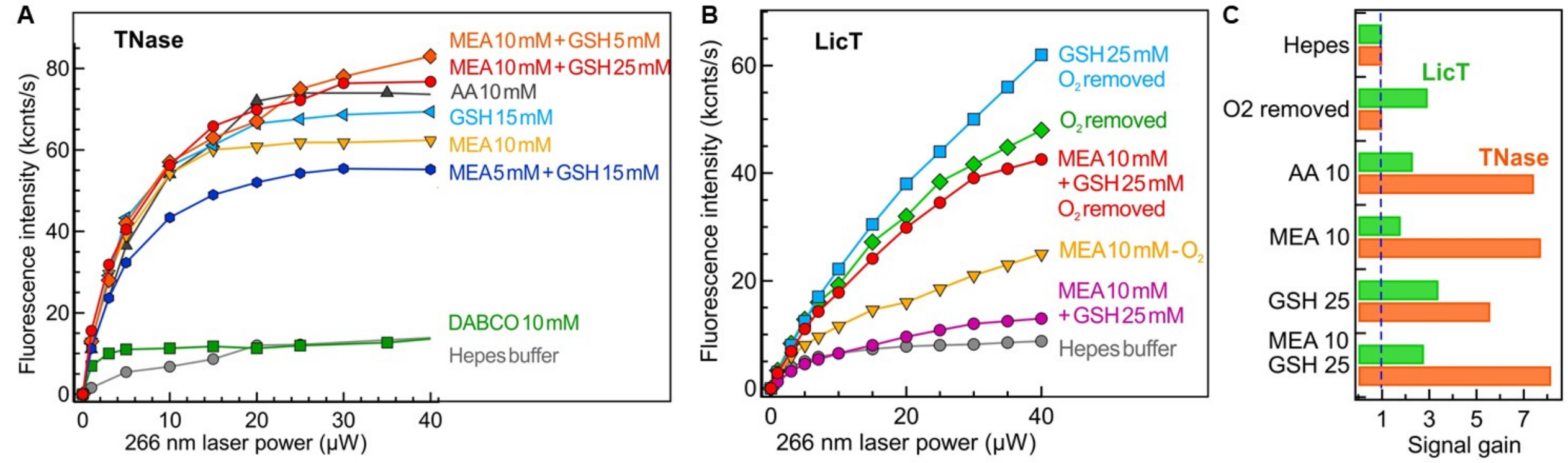

**Figure** 8**.** Effects of antifading formulations on intrinsic UV fluorescence. (A, B) Total confocal autofluorescence intensity from 8 µM thermonuclease (TNase) and 3.4 µM LicT dimer, respectively, as a function of 266 nm excitation power. Dissolved oxygen was retained for TNase. The LicT curves indicate the conditions in which oxygen was removed by argon degassing. (C) Fluorescence signal gain at 10µW relative to the HEPES buffer reference for each protein. MEA, 2-mercaptoethylamine (cysteamine). GSH, glutathione. AA, ascorbic acid. DABCO, 1,4-diazabicyclo[2.2.2]octane. Reproduced with permission from Roy et al., Figures S5a, S5f, and S5h. Ref. [19]

**Table 4.** Intrinsic UV fluorescence readouts and their reference measurements.

| Platform | Sample and readout | Brightness or intensity and reference | Additional measured observable |
| --- | --- | --- | --- |
| Al zero-mode waveguide.[14] | Diffusing β-galactosidase, UV-FCS at 295 nm | ≈150 counts $s^{-1}$ per protein in a 70 nm aperture, ≈5-fold versus confocal | Microsecond transit at micromolar concentration. 2.8 aL in a 55 nm aperture (p-terphenyl calibration at 266 nm) |
| Al optical horn.[18] | Diffusing β-galactosidase; UV-FCS | ≈10-fold tetramer brightness increase versus confocal in the denaturation experiment | Hydrodynamic radius and occupancy resolved unfolding and partial dissociation |
| Filtered Al optical horn.[19] | Diffusing thermonuclease with one Trp; UV-FCS | Spectral and temporal gating gave 2.7-fold higher signal-to-background ratio than unfiltered acquisition | Sevenfold lower background. Protein correlation curves at two concentrations and a protein-free blank |
| Si polaritonic metasurface.[148] | NADH in solution; ensemble autofluorescence | ≈3.2-fold integrated intensity vs adjacent bare Si at 266 nm excitation | Si chip photoluminescence was below significant levels in their control |
| Rh nanocubes in Al aperture.[22] | Diffusing streptavidin and hemoglobin; UV-FCS | Mean gains of ≈40-fold and ≈120-fold, respectively, versus confocal | Effective observation volume down to 40 zL. Nanogap signal separated in correlation fits |
| DNA-origami Rh dimer.[21] | Positioned single streptavidin; fluorescence time traces | Mean gain 1.8-fold vs Al alone and 6.6-fold vs estimated quartz reference | ≈700 to 6,600 photons before bleaching vs Al reference. Pooled lifetime data include a 210 ± 30 ps component with Rh |

## 6. Single-Molecule and Single-Protein UV Spectroscopy

UV-SERS and fluorescence measurements average over many molecules and many sites. Single-molecule measurements can show how the signal is distributed among them, but they require one molecule at a time in a region of strong field. That molecule must also emit or scatter enough photons before the illumination changes it. Nanogap antennas meet the first requirement by confining the field to a volume far smaller than the diffraction-limited focus. In Section 5, we discussed how UV-FCS measures proteins as they diffuse through the enhanced field. A defined docking site in the nanogap allows the same protein to be followed over time. With visible excitation, dimer antennas had already enabled single-molecule fluorescence detection at micromolar concentrations.[195,208] This section examines how such antennas have been brought into the UV, how a single protein can be held at a defined position in the gap, and what the resulting fluorescence and UV-SERS measurements establish. In the UV, Roy et al. placed Rh nanocube dimers in Al apertures and resolved a faster fluorescence correlation component from proteins crossing the gap (Table 4). The mean brightness gains were 40-fold for streptavidin and 120-fold for hemoglobin, with estimated observation volumes as small as 40 zL. Hemoglobin's lower initial quantum yield leaves more room for an increase in brightness through radiative-rate enhancement (Figure 7D).[22] A narrower gap, however, also restricts entry from solution.[22] A nanogap enhances the signal only of molecules that enter it, and molecules diffusing through it pass regions of different field strength. Placing the molecule at a defined site in the gap ensures that each one experiences a similar field, so that signals can be compared from one antenna to the next. DNA origami can set the gap between two plasmonic particles and hold a molecule at a chosen site.[209] Visible-fluorescence antennas used DNA origami to position dyes or pigment–protein complexes in the gap.[197,210–212] In visible SERS, DNA origami aligned gold nanorods tip to tip, leaving a gap of about 8 nm that freely diffusing streptavidin and thrombin could enter, which enabled single-protein SERS after capture from solution.[213] Self-assembled DNA-origami rhodium nanoantennas brought this approach into the UV.[20,21] In these antennas, a single biotin docking site instead positions streptavidin between two 24 nm Rh nanocubes (Figure 9A). After ligand exchange and assembly, Corduri et al. obtained a 69% dimer yield and an average gap of about 10 nm.[21] At 266 nm, the authors recorded the intrinsic fluorescence of individual streptavidin molecules on Al. Protein-free scaffolds gave low background, and protein-loaded scaffolds without Rh provided a measured reference for the effect of adding the dimer. The dimer increased mean brightness 1.8-fold relative to that reference and increased the mean photon budget before bleaching from about 700 to 6,600. The photon budget increased more than the brightness because the dimer also extended the bleaching time (Figure 9B,C). The broad distribution of photon budgets shows how much the usable signal varied from site to site.[21]

At 325 nm, Zou et al. used sparse deposition on Al to collect polarization-resolved UV-SERS at individual antenna sites. Protein-free scaffolds identified bands from the DNA, while adding streptavidin introduced features near 1607 and 1621 $cm^{-1}$ (Figure 9D). The integrated intensities of these bands reached maxima and minima about 90° apart as the incident polarization was rotated (Figure 9E), consistent with excitation of the longitudinal dimer mode. The 1660 $cm^{-1}$ window also varied with polarization and includes a contribution from the DNA scaffold. Zou et al. reported these measurements as the first demonstration of polarization-selective UV-SERS in a DNA-origami-assembled antenna.[20] The substrate controls show how the Rh gap and Al support worked together. In maps across an Al/Si micropattern, streptavidin-associated bands were detected reproducibly on the Al regions. Scaffolds without Rh gave no detectable SERS under the reported conditions. Simulations attributed the Al contribution to higher local fields and more efficient collection. At 266 nm, rotating the sample reduced local photodamage and averaged the signal over multiple dimers. Subtracting the protein-free spectrum resolved a streptavidin-associated band near 1616 $cm^{-1}$ (Figure 9F).[20] The fluorescence and UV-SERS studies of Corduri et al. and Zou et al. both relied on measurements at many individual antennas.[20,21]

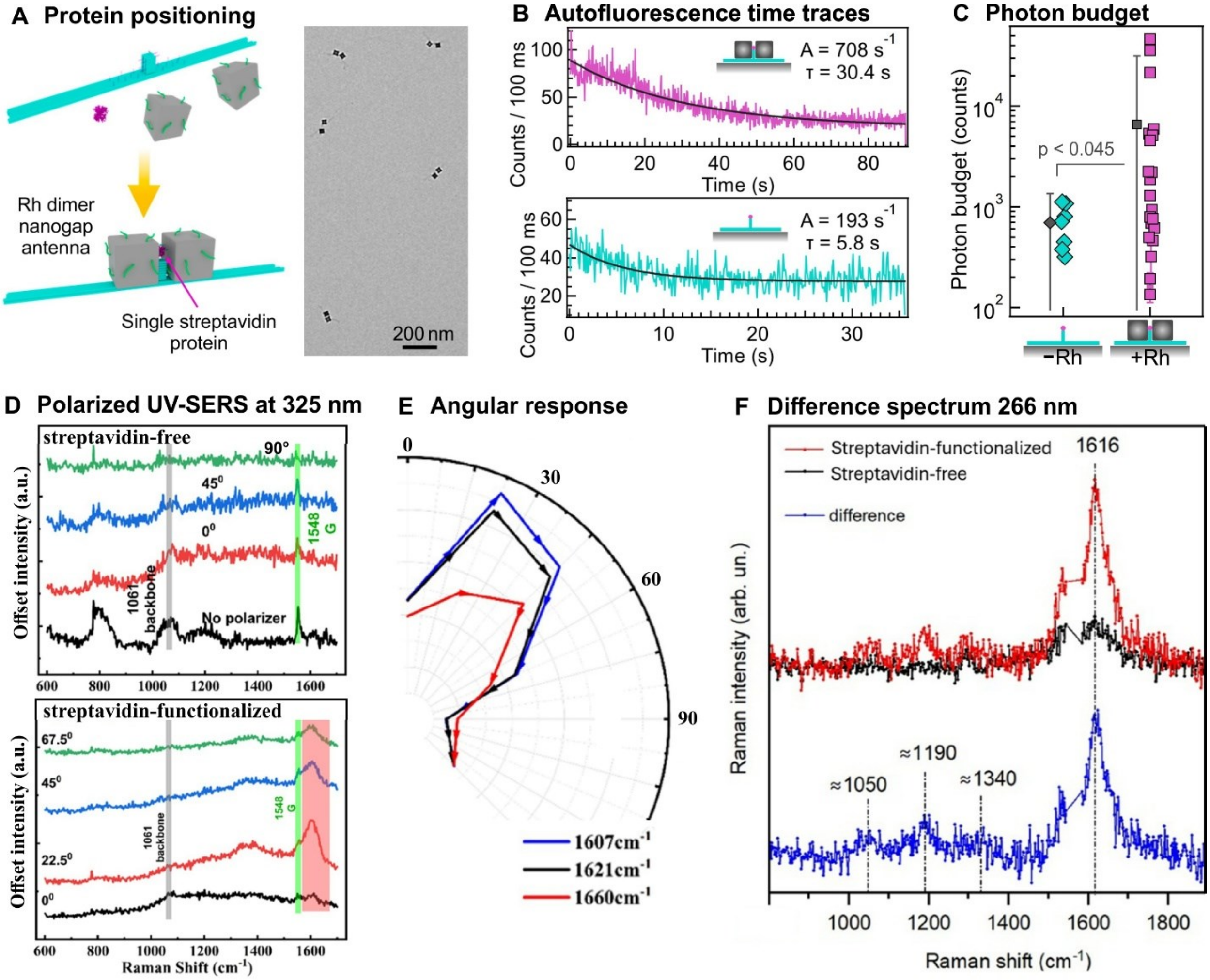

**Figure 9.** Single-protein UV fluorescence and UV-SERS with DNA-origami-assembled Rh dimers. (A) Streptavidin positioning and a representative TEM image of the Rh dimers. (B) Autofluorescence traces at 266 nm with (top) and without (bottom) the Rh dimer on Al. (C) Distributions of the photon budget before bleaching with and without Rh. Reproduced with permission from Corduri et al., Figs. 2a,b and 3c,e,j.Ref[21] (D) Polarization-resolved spectra of protein-free and streptavidin-loaded samples at 325 nm. (E) Integrated intensities of three spectral

windows versus polarization angle. (F) Difference spectrum at 266 nm from a rotating sample, averaged over multiple dimers. Reproduced with permission from Zou et al., Figs. 4a–c and 3.Ref.[20]

## 7. Nanoscale Sensing with UV-TERS

Fixed nanogaps probe predetermined sites. In tip-enhanced Raman scattering (TERS), the field at the apex of a metal or metal-coated scanning probe enhances Raman scattering from the molecules beneath it. Because the field moves with the tip, each spectrum can be assigned to a position, with a lateral resolution of typically 10 to 30 nm, set by the apex diameter.[40,51] The sample need not be plasmonic. In UV-TERS, excitation within an electronic absorption band adds resonance selectivity for chromophores, and the tip must then be made of a metal that supports plasmons in the UV. The first deep-UV TERS spectra were recorded at 266 nm with an Al-coated Si tip from adenine nanocrystals and a crystal violet film, both resonant at this wavelength.[12] UV-TERS imaging of a carbon nanotube film with an Al tip later achieved a spatial resolution of about 19 nm.[214] For the tip to retain its enhancement across a scan, both its geometry and the state of its coating matter. Finite-difference time-domain (FDTD) simulations of Al-coated Si tips showed that coating thickness and native oxide affect the near-field enhancement.[52] On silicon, near-UV excitation (363.8 nm) penetrates only about 5 to 10 nm, so the bulk signal is reduced and surface features become more prominent.[215] Calculations for $Al@Al_2O_3$ core–shell tips extended the approach to deep-UV tip-enhanced fluorescence.[216] To our knowledge, no experimental demonstration of deep-UV tip-enhanced fluorescence has been reported.

Progress since these reports has been slow, and four challenges remain. The first is tip fabrication. Effective, reproducible and clean tips that remain stable under UV illumination are still lacking. Pd, Pt, Rh, and In have not yet been tested as tip materials, and shell-isolated tips, analogous to the particles used in shell-isolated nanoparticle-enhanced Raman spectroscopy (SHINERS), could protect both the metal and the sample.[217] The second is sample photodegradation. Because the far-field focus is larger than the apex, molecules are exposed before the tip reaches them, so scan schemes must limit the dose per pixel and separate spatial variation from photodegradation. The third is the light source: continuous-wave (CW) UV lasers are still costly and not always reliable. The fourth is the range of samples, which needs to extend to membranes, proteins, cells, catalysts and semiconductor devices.

## 8. Instrumentation for enhanced UV spectroscopy

Development of UV-enhanced spectroscopies depends heavily on advances in UV photonics, including (i) more efficient CCD detectors, (ii) high-throughput objectives and spectrometers, (iii) cheaper and more reliable UV lasers, (iv) efficient edge filters for rejection of Rayleigh scattering, and (v) optical-sampling stages that reduce sample degradation. Silicon CCDs respond weakly in the deep UV because the photons are absorbed very close to the detector surface. Back illumination and wavelength-converting phosphor coatings increase the quantum efficiency, and further development of such coatings is expected to improve the performance of CCD detectors in the UV spectral region.[218,219] Standard glass optics transmit poorly in the deep UV, so fused-silica lenses or reflective objectives are used. Currently, intracavity second-harmonic generation in $Ar^+$ lasers is used to produce excitation lines in the deep-UV spectral region at 229, 244 and 257 nm, while in the near-UV spectral range the 325 nm line of the HeCd laser is often employed.[34] However, the high power consumption and cost of these sources limit more extensive applications of deep-UV lasers in SERS studies. As an alternative, a compact hollow-cathode ion laser for deep-UV Raman spectroscopy and fluorescence imaging at 224.3 and 248.6 nm was developed.[220] For multiwavelength UV Raman spectroscopy, quasi-continuous-wave Ti:Sa-based laser systems were introduced with a high repetition rate (1–6 kHz) and relatively long pulse duration (20–50 ns), continuously tunable in the wavelength regions 210–225 nm and 257–300 nm.[221] However, edge filters for each excitation wavelength or triple Raman spectrometers must be employed in these studies. Compact all-solid-state UV lasers based on laser diodes are under development.[40] Recent examples developed for standoff resonance Raman detection include a battery-powered source delivering more than 1 mW of CW power at 236.5 and 257.5 nm, a miniaturized diode-pumped $Nd:GdVO_4$ laser generating quasi-CW light at 228 nm, and a compact CW laser at 247.5 nm.[222–224] The fourth harmonic of Nd-doped solid-state lasers provides 266 nm excitation in both CW and pulsed form. The temporal profile of the source also matters. CW or quasi-CW lasers are preferable to pulsed lasers with high peak power because they avoid Raman saturation and sample damage.[223] Pulsed excitation, in turn, permits time gating. Because the same average power can correspond to very different peak irradiances, dose reports for pulsed sources should include the pulse duration and repetition rate in addition to the power at the sample, the spot area and the exposure time (Section 2).

Rayleigh rejection is more demanding in the UV than in the visible, because a given Raman shift corresponds to a smaller separation in wavelength. At 244 nm, a band at 1000 $cm^{-1}$ lies about 6 nm from the laser line, compared with about 67 nm at 785 nm. At 325 nm, the Pd–N band near 251 $cm^{-1}$ that identified adenine binding on Pd clusters lies only about 2.7 nm from the laser line.[28] Low-wavenumber metal–adsorbate bands therefore require steep edge filters or subtractive double or triple monochromators, and the attainable low-wavenumber cutoff should be reported with the spectra. To reduce UV-induced degradation of the sample, several approaches can be employed, including (i) moving the sample with respect to the laser beam,[225] (ii) using short integration times, and (iii) increasing the laser spot size.[226] Sample motion has been implemented with spinning cells, rotating stages and continuous translation, while in wet samples diffusion replenishes the analyte in the focus.[11,20,92,137] In a liquid-core waveguide, a flowing sample is renewed continuously along an extended optical path, which has enabled deep-UV resonance Raman detection in liquid chromatography.[227] For efficient collection of scattered radiation with increased spot size, a parabolic-mirror system was designed by Waleska and Hess (Figure 10).[226] The laser radiation was focused by the spherical mirror and introduced to the surface through the hole in parabolic mirror B. The spot size on the studied surface was ~0.6 $mm^2$. The scattered radiation was effectively collected by the parabolic mirrors A and B. A standoff deep-UV spectrometer applies the same principle on a larger scale, collecting Raman signal from about 1 $cm^2$ of sample to avoid rapid analyte depletion by photolysis.[224] On an enhancing substrate, a larger spot lowers the irradiance but also averages over many hotspots, so the recorded signal becomes an area average rather than a site-specific value (Section 2). With pulsed excitation, time gating separates the prompt Raman response from longer-lived fluorescence, although it cannot remove fluorescence emitted within the instrumental response and may reduce photon collection. Gate width, delay and repetition rate should therefore be reported.[228,229] Spatial heterodyne Raman spectrometers offer high throughput without moving parts and have been demonstrated at 244 nm and in gated UV standoff measurements.[228,230] Comparisons of relative band intensities across excitation wavelengths require correction for the instrument response, for example with a solution internal standard.[61] Technological advances in detection systems, light focusing and collection optics, and filters will allow lower laser powers to be used and consequently reduce sample photodegradation. Development of compact and stable UV lasers is expected to broaden applications of enhanced UV spectroscopies to more practical settings, including biomedical laboratories and technology centers.

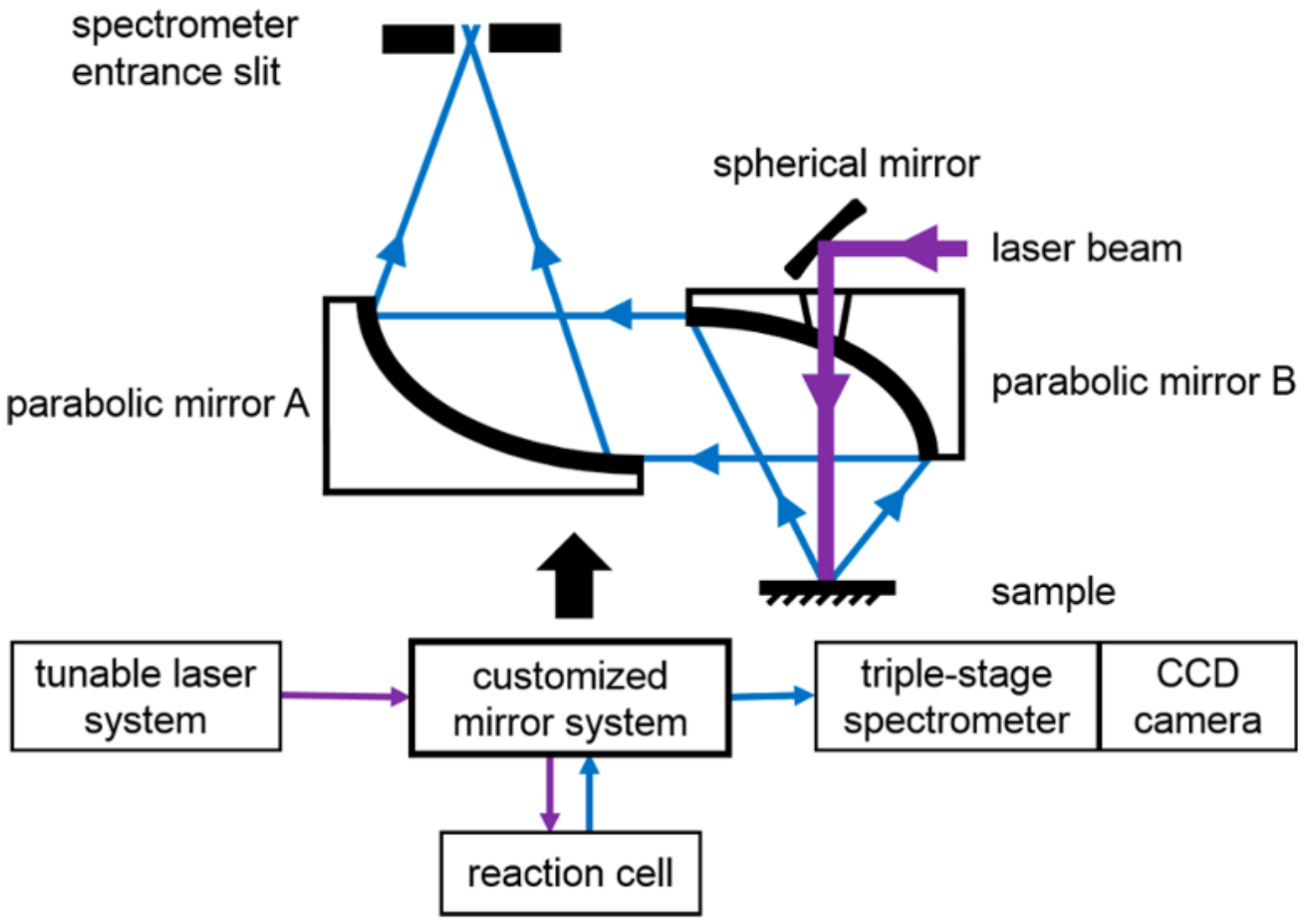

**Figure 10**. Scheme of surface UV Raman experiment with increased laser spot size and parabolic mirrors for efficient collection of scattered radiation. Reproduced with permission from Waleska and Hess, Fig. 2. Ref. [226]

# 9. Applications

**Environmental and chemical analysis.** Explosives are well suited to deep-ultraviolet Raman because many have electronic transitions that give resonance enhancement, while Raman spectra excited with visible light can be obscured by fluorescence.[231] Most deep-UV studies of explosives, including standoff and checkpoint systems, use resonance Raman without a nanostructured substrate.[223,228,231,232] UV-SERRS of trinitrotoluene on aluminum nanoparticle arrays showed that surface enhancement can be combined with this molecular resonance.[107] More recently, Sn-decorated Al nanorod arrays combined deep-UV SERRS with machine-learning classification of nitroaromatic explosives.[108] Substrate-free resonance Raman tests instrument capability and molecular selectivity, whereas UV-SERRS adds adsorption, substrate variability, and possible catalytic photochemistry. A UV-SERRS substrate is therefore useful for explosives only where it improves sensitivity or sampling beyond what resonance Raman already provides. Deep-UV Raman without surface enhancement has also been applied to water analysis, black-plastic sorting, oral-fluid stains, MDMA-containing tablets, and coupled with liquid chromatography.[227,233–237] In the chromatographic studies, the acquisition time was matched to the peak width and the solvent and waveguide background was quantified before weak signals were compared across samples.[233] These studies identify the matrices in which UV-SERS would have to operate. In water, turbidity and dissolved organic matter alter the optical background, while salinity, pH and fouling change how the sample interacts with a substrate. In pigmented plastics, absorption and heating can dominate. Biological stains and illicit-drug samples are chemically heterogeneous. To our knowledge, UV-SERS has not yet been tested in these matrices. A useful validation sequence would begin with pure compounds, proceed to controlled mixtures and prepared matrices, and end with blinded or case-like samples, with recovery, false-positive and false-negative rates, substrate batch transfer and comparison with an established method reported at each stage. A low limit of detection in a clean standard does not establish performance in a heterogeneous matrix.

**Bioanalysis and biomedical applications.** Nucleobases and aromatic amino acids absorb in the UV, so deep-UV excitation selectively enhances their Raman bands, allowing for label-free detection. In solution, Schüen et al. combined 266 nm UVRR, H/D exchange, and calculated Raman spectra to assign marker bands of Watson–Crick base pairing and follow thermal hybridization.[3] UVRR has also probed cytosine modifications in G-quadruplex DNA.[238] On epitaxial Al nanoholes, Dubey et al. resolved a single-base substitution in an oligonucleotide sample using UV-SERRS. The solution marker bands could be used as a reference to identify hybridization and base pairing on plasmonic surface.[3,93] Visible SERS has already followed DNA hybridization on plasmonic surfaces, but the base-selective resonance available in the deep UV could enable to observe the effect of UV irradiation on DNA in real-time.[239] Solution UVRR has also distinguished the metabolic cofactors NADH and FAD at intracellular concentrations.[240] For proteins, conventional UVRR reports secondary structure, folding, fibrillation, and aromatic-residue signatures.[241–244] UV-FCS follows the mobility of unlabeled proteins in solution through the correlation decay time.[14,15,18,19,22] UV-SERS provides vibrational information from deposited or positioned proteins.[20,35] On rough Al decorated with Rh nanoparticles, the benefit of Rh depended on the analyte. In the first spectrum at each spot, Rh strengthened selected adenine bands, whereas for bovine serum albumin (15.1 μM) bare Al gave the strongest signal, possibly because the large protein reaches the Rh–Al junctions less readily than adenine.[35] It is not yet known whether UV-SERS can follow a structural change at the surface, such as unfolding or early amyloid aggregation, rather than only identify the protein. Answering this requires two controls. Each surface spectrum must be compared with the solution UVRR spectrum of the same protein, to separate adsorption-induced changes from the process of interest. A dose series followed by a check of structure or activity must also show that illumination does not itself alter the protein. Chiral discrimination is a newer direction. On nanoporous Cu, Jin et al. measured 100 μM L- and D-tryptophan separately at 325 nm. As the substrate rotation speed during oblique-angle deposition increased from 1 to 10 and 20 rpm, the L/D intensity ratio rose from 1.10 to 1.33 and 2.35. Reversing the effective rotation direction reversed which enantiomer gave the stronger signal. The authors attributed the effect to adsorption-dependent charge transfer and local fields.[138] For analytical use, the effect has to be reproduced on independently prepared substrates and has to report enantiomeric composition in mixtures and blinded samples. Measurements on other aromatic amino acids and on chiral drugs would show whether the selectivity is specific to tryptophan. To our knowledge, UV-SERS has not yet been applied to serum, other body fluids, cells or tissue. So far, the only real biological specimens studied with UV plasmonic enhancement are cells imaged through their autofluorescence. Deep-UV surface plasmon resonance in the Kretschmann configuration on an Al film enabled label-free autofluorescence imaging of living yeast cells in water.[245] In MC3T3-E1 cells, the autofluorescence at 330 and 500 nm was assigned to aromatic amino acids and mitochondrial NADH, respectively.[246,247] Ratios of UV-absorbing metabolites in body fluids, which report the activity of metabolic pathways, are a realistic first target for UV-SERS, because resonance at a suitable excitation wavelength can favor the minor component of a pair. Reaching physiological ratios will require detection limits below the serum levels of the minor metabolite, which may call for preconcentration or stronger enhancement. Measurements in such samples will also need substrates that stay intact in buffer and biological media, controls for the many UV-absorbing compounds in the matrix, and illumination doses that the analyte or living cells can tolerate.

## 10. Outlook

This section presents the authors' perspective. Surface-enhanced UV spectroscopies are sensitive and promising techniques for structural analysis of chromophore-containing molecules and of surface processes, including catalytic reactions and electrochemical transformations. They have produced measurable signals on many materials, down to single positioned proteins. For fluorescence, gains over measurements without an antenna are routinely reported, although against different references (Table 4). For UV-SERS and UV-TERS, most studies compare intensities with a reference, but few show information that solution UVRR or visible SERS could not provide. Showing it requires comparisons at matched loading and photon dose, and a figure of merit that includes photostability, because enhancement factors and brightness gains describe only the start of an acquisition (Sections 4.3 and 6). In this respect, the field is still at an early stage of development. Progress first requires reproducible and stable plasmonic nanostructures that provide an enhanced electric field in the UV spectral region. Beyond Al and Rh, candidates include Pd and Pt, Cu and its oxides, intermetallic $In_2Au$, Si metasurfaces and semiconductors (Section 3), but none has yet been compared with Al under matched loading and dose. A further option is UV shell-isolated nanoparticle-enhanced Raman spectroscopy (UV-SHINERS), [217] which would allow UV resonators to be applied to any surface, including well-defined and non-plasmonic ones, while the dielectric shell stabilizes the core and sets the chromophore–metal distance. The shell, however, weakens short-range enhancement and excludes the charge-transfer contribution reported on Rh, Pd and Cu (Sections 2 and 3). UV-SHINERS would therefore suit the cases where electromagnetic enhancement alone is sufficient, and to our knowledge it has not yet been demonstrated experimentally. A second requirement concerns instrumentation. UV laser systems remain expensive, and the efficiency of optics and detectors in the UV is limited (Section 8). Compact CW sources and high-throughput spectrometers developed for standoff resonance Raman could lower this barrier for surface-enhanced work and increase the number of groups able to work in the field. Finally, the sample degradation problem must be addressed. Moving sample cells, rotating electrodes, short integration times and larger laser spot sizes (Section 8), together with continuous verification of the state of the sample during the experiment, are promising approaches. Each of these changes the photon dose that a molecule receives, so the dose should be reported with every result (Section 2). Beyond these technical needs, three questions will decide whether UV-enhanced spectroscopy becomes an analytical method. First, do enhancement factors, relative band intensities and calibrations transfer between substrates and analytes? This depends on how much of the signal comes from analyte-specific interfacial chemistry rather than from the local field. Second, can complementary readouts, such as Raman scattering and fluorescence, be obtained from the same molecule before it photodegrades? Third, does quantitative performance hold for real samples as well as for clean standards? With these questions in mind, Table 5 compares UV-SERS/UV-SERRS, UV-enhanced fluorescence and UV-TERS in terms of their current state, limitations, critique of the literature and proposed developments.

**Table 5.** Comparison of UV-SERS and UV-SERRS, UV-enhanced intrinsic fluorescence and UV-TERS by observable, current state, limitations, critique of the literature and proposed developments

| | **UV-SERS and UV-SERRS** | **UV-enhanced intrinsic fluorescence** | **UV-TERS** |
| --- | --- | --- | --- |
| Observable and information | Vibrational spectrum, resonance-selective for chromophores; adsorption geometry and interfacial bonding | Brightness, lifetime, FCS (diffusion, occupancy), photon budget of label-free proteins | Resonance Raman spectrum with nanoscale spatial localization |

| | **UV-SERS and UV-SERRS** | **UV-enhanced intrinsic fluorescence** | **UV-TERS** |
| --- | --- | --- | --- |
| Current state | Adenine benchmarks from mean EF near $10^2$ to reported EF near $10^7$; endpoints down to $10^{-10}$ M on dried samples; polarization-resolved spectra of single positioned streptavidin on Rh dimers | Single-protein FCS in Al apertures and horn antennas, including a protein with one tryptophan; 40-fold and 120-fold mean gains in Rh nanogaps; photon budget raised from about 700 to 6,600 by a DNA-origami Rh dimer | Deep-UV TERS of adenine and crystal violet with Al tips; carbon nanotube imaging at about 19 nm; Si surface studies |
| Main limitations | Photodegradation within tens to hundreds of seconds; oxide evolution on Al and Cu; heterogeneous substrates; incomparable EF definitions; few analytes beyond adenine | Low tryptophan quantum yield; photobleaching; substrate luminescence; little structural information; Al photocorrosion | Tip fabrication and oxidation; tip stability under UV; photodamage under focused UV; cost of CW UV sources; very few active groups |
| Critique of the literature | Endpoints on dried samples at one wavelength, usually without dose, blanks or matrices; chemical and electromagnetic contributions rarely separated | Gains quoted against different references; radiative-rate claims depend on estimated collection; mostly model proteins | Experimental reports date from 2009 to 2012[12,214,215]; no proteins or membranes; EFs estimated from few spectra |
| Proposed developments | Dose-resolved benchmarks under matched loading; wavelength series with solution internal standards; in situ oxide monitoring; validated assays in real matrices; standardized reporting of dose, loading and detection rule and of signal collected before degradation | Dual-resonant antennas matched to excitation and emission; low-background materials; measurements at physiological concentrations; conformational dynamics; pairing with Raman at the same site | Reproducible Al, Rh and Pd tips and shell-isolated tips; dose-limiting scan schemes; tip-enhanced UV fluorescence (existing work is theoretical); extension to proteins, membranes and catalysts |
| Observable and information | Vibrational spectrum, resonance-selective for chromophores; adsorption geometry and interfacial bonding | Brightness, lifetime, FCS (diffusion, occupancy), photon budget of label-free proteins | Resonance Raman spectrum with nanoscale spatial localization |

UV excitation offers resonance selectivity for nucleobases and aromatic residues that visible SERS cannot provide. The absorption that provides this selectivity also drives photochemistry, and the usual figures of merit do not capture the resulting loss of signal. In our view, the first improvement in the field requires shared practice: dose-resolved benchmarks under matched loading, a common blank-based detection rule, and monitoring of the substrate surface, including its oxide phases, during acquisition. Analytical use will then depend on UV-SERS assays validated against established methods in real matrices, and on label-free tracking of conformational change in proteins at physiological concentration. These are the conditions under which the three techniques can be compared directly and used where they give information that the same measurement without a nanostructure or with visible light does not.

## Acknowledgements

M.T. and G.N. acknowledge the funding from the Research Council of Lithuania (LMTLT). The project agreement number is S-MIP-23-30 (MAG-UV-SERRS). G.P.A. acknowledges support from the Swiss National Science Foundation (IC00I0-228177), and the National Center of Competence in Research Bio-Inspired Materials NCCR (51NF40_182881). N.M. acknowledges support from the Swedish Research Council (Grants Nos. 2021-05784, 2025-04734 and 2026-07756), the Knut and Alice Wallenberg Foundation (Grant No. 2023.0089) and the European Research Council (Grant No. 101116253).

## References

(1) Fodor, S. P. A.; Rava, R. P.; Hays, T. R.; Spiro, T. G. Ultraviolet Resonance Raman Spectroscopy of the Nucleotides with 266-, 240-, 218-, and 200-nm Pulsed Laser Excitation. *J. Am. Chem. Soc.* **1985**, *107* (6), 1520–1529. https://doi.org/10.1021/ja00292a012

(2) Hildebrandt, P. G.; Copeland, R. A.; Spiro, T. G.; Otlewski, J.; Laskowski Jr, M.; Prendergast, F. G. Tyrosine Hydrogen-Bonding and Environmental Effects in Proteins Probed by Ultraviolet Resonance Raman Spectroscopy. *Biochemistry* **1988**, *27* (15), 5426–5433. https://doi.org/10.1021/bi00415a007

(3) Schüen, A.-S.; Bumberger, A. S.; Bädorf, B.; Kendirlik, D.; Kath-Schorr, S.; Grimme, S.; Kielb, P. UV Resonance Raman Spectroscopic Marker Bands of Base Pair Formation during Nucleic Acids Assembly. *J. Phys. Chem. Lett.* **2025**, *16* (40), 10390–10399. https://doi.org/10.1021/acs.jpclett.5c02171

(4) Pézolet, M.; Yu, T.-J.; Peticolas, W. L. Resonance and Preresonance Raman Spectra of Nucleotides Using Ultraviolet Lasers. *J. Raman Spectrosc.* **1975**, *3* (1), 55–64. https://doi.org/10.1002/jrs.1250030107

(5) Nishimura, Y.; Hirakawa, A. Y.; Tsuboi, M.; Nishimura, S. Raman Spectra of Transfer RNAs with Ultraviolet Lasers. *Nature* **1976**, *260* (5547), 173–174. https://doi.org/10.1038/260173a0

(6) Asher, S. A.; Johnson, C. R. Raman Spectroscopy of a Coal Liquid Shows That Fluorescence Interference Is Minimized with Ultraviolet Excitation. *Science* **1984**, *225* (4659), 311–313. https://doi.org/10.1126/science.6740313

(7) Ren, B.; Lin, X.; Yang, Z.; Liu, G.; Aroca, R.; Mao, B.; Tian, Z. Surface-Enhanced Raman Scattering in the Ultraviolet Spectral Region: UV-SERS on Rhodium and Ruthenium Electrodes. *J. Am. Chem. Soc.* **2003**, *125* (32), 9598–9599. https://doi.org/10.1021/ja035541d

(8) Lin, X.; Ren, B.; Yang, Z.; Liu, G.; Tian, Z. Surface-Enhanced Raman Spectroscopy with Ultraviolet Excitation. *J. Raman Spectrosc.* **2005**, *36* (6–7), 606–612. https://doi.org/10.1002/jrs.1338

(9) Cui, L.; Wu, D.-Y.; Wang, A.; Ren, B.; Tian, Z.-Q. Charge-Transfer Enhancement Involved in the SERS of Adenine on Rh and Pd Demonstrated by Ultraviolet to Visible Laser Excitation. *J. Phys. Chem. C* **2010**, *114* (39), 16588–16595. https://doi.org/10.1021/jp1055717

(10) Jha, S. K.; Ahmed, Z.; Agio, M.; Ekinci, Y.; Löffler, J. F. Deep-UV Surface-Enhanced Resonance Raman Scattering of Adenine on Aluminum Nanoparticle Arrays. *J. Am. Chem. Soc.* **2012**, *134* (4), 1966–1969. https://doi.org/10.1021/ja210446w

(11) Sharma, B.; Cardinal, M. F.; Ross, M. B.; Zrimsek, A. B.; Bykov, S. V.; Punihaole, D.; Asher, S. A.; Schatz, G. C.; Van Duyne, R. P. Aluminum Film-Over-Nanosphere Substrates for Deep-UV Surface-Enhanced Resonance Raman Spectroscopy. *Nano Lett.* **2016**, *16* (12), 7968–7973. https://doi.org/10.1021/acs.nanolett.6b04296

(12) Taguchi, A.; Hayazawa, N.; Furusawa, K.; Ishitobi, H.; Kawata, S. Deep-UV Tip-enhanced Raman Scattering. *J. Raman Spectrosc.* **2009**, *40* (9), 1324–1330. https://doi.org/10.1002/jrs.2287

(13) Jiao, X.; Blair, S. Optical Antenna Design for Fluorescence Enhancement in the Ultraviolet. *Opt. Express* **2012**, *20* (28), 29909–29922. https://doi.org/10.1364/OE.20.029909

(14) Barulin, A.; Claude, J.-B.; Patra, S.; Bonod, N.; Wenger, J. Deep Ultraviolet Plasmonic Enhancement of Single Protein Autofluorescence in Zero-Mode Waveguides. *Nano Lett.* **2019**, *19* (10), 7434–7442. https://doi.org/10.1021/acs.nanolett.9b03137

(15) Barulin, A.; Roy, P.; Claude, J.-B.; Wenger, J. Purcell Radiative Rate Enhancement of Label-Free Proteins with Ultraviolet Aluminum Plasmonics. *J. Phys. D: Appl. Phys.* **2021**, *54* (42), 425101. https://doi.org/10.1088/1361-6463/ac1627

(16) Chen, Y.; Barkley, M. D. Toward Understanding Tryptophan Fluorescence in Proteins. *Biochemistry* **1998**, *37* (28), 9976–9982. https://doi.org/10.1021/bi980274n

(17) Callis, P. R.; Liu, T. Quantitative Prediction of Fluorescence Quantum Yields for Tryptophan in Proteins. *J. Phys. Chem. B* **2004**, *108* (14), 4248–4259. https://doi.org/10.1021/jp0310551

(18) Barulin, A.; Roy, P.; Claude, J.-B.; Wenger, J. Ultraviolet Optical Horn Antennas for Label-Free Detection of Single Proteins. *Nat. Commun.* **2022**, *13* (1), 1842. https://doi.org/10.1038/s41467-022-29546-4

(19) Roy, P.; Claude, J.-B.; Tiwari, S.; Barulin, A.; Wenger, J. Ultraviolet Nanophotonics Enables Autofluorescence Correlation Spectroscopy on Label-Free Proteins with a Single Tryptophan. *Nano Lett.* **2023**, *23* (2), 497–504. https://doi.org/10.1021/acs.nanolett.2c03797

(20) Zou, Y.; Corduri, N.; D’Amico, F.; Kołątaj, K.; Jin, H.; Zheng, Z.; Yu, Y.; Liu, J.; Weng, S.; Douaki, A.; Krahne, R.; Wenger, J.; Jin, S.; Acuna, G.; Garoli, D. Self-Assembled Rhodium Nanoantennas for Single-Protein UV SERS. *Nanophotonics* **2026**, *15* (10), e70137. https://doi.org/10.1002/nap2.70137

(21) Corduri, N.; Veedu, M. K.; Yu, Y.; Zou, Y.; Liu, J.; Garoli, D.; Acuna, G. P.; Wenger, J.; Kołątaj, K. DNA-Origami-Assembled Rhodium Nanoantennas for Deep-UV Label-Free Single-Protein Detection. *Adv. Funct. Mater.* **2026**, *36* (38), e32006. https://doi.org/10.1002/adfm.202532006

(22) Roy, P.; Zhu, S.; Claude, J.-B.; Liu, J.; Wenger, J. Ultraviolet Resonant Nanogap Antennas with Rhodium Nanocube Dimers for Enhancing Protein Intrinsic Autofluorescence. *ACS Nano* **2023**, *17* (22), 22418–22429. https://doi.org/10.1021/acsnano.3c05008

(23) McMahon, J. M.; Schatz, G. C.; Gray, S. K. Plasmonics in the Ultraviolet with the Poor Metals Al, Ga, In, Sn, Tl, Pb, and Bi. *Phys. Chem. Chem. Phys.* **2013**, *15* (15), 5415–5423. https://doi.org/10.1039/C3CP43856B

(24) Gutiérrez, Y.; Alcaraz de la Osa, R.; Ortiz, D.; Saiz, J. M.; González, F.; Moreno, F. Plasmonics in the Ultraviolet with Aluminum, Gallium, Magnesium and Rhodium. *Appl. Sci.* **2018**, *8* (1), 64. https://doi.org/10.3390/app8010064

(25) Wang, Y.; Peterson, E. M.; Harris, J. M.; Appusamy, K.; Guruswamy, S.; Blair, S. Magnesium as a Novel UV Plasmonic Material for Fluorescence Decay Rate Engineering in Free Solution. *J. Phys. Chem. C* **2017**, *121* (21), 11650–11657. https://doi.org/10.1021/acs.jpcc.7b01934

(26) Cui, L.; Wang, A.; Wu, D.-Y.; Ren, B.; Tian, Z.-Q. Shaping and Shelling Pt and Pd Nanoparticles for Ultraviolet Laser Excited Surface-Enhanced Raman Scattering. *J. Phys. Chem. C* **2008**, *112* (45), 17618–17624. https://doi.org/10.1021/jp804997y

(27) Cui, L.; Mahajan, S.; Cole, R. M.; Soares, B.; Bartlett, P. N.; Baumberg, J. J.; Hayward, I. P.; Ren, B.; Russell, A. E.; Tian, Z. Q. UV SERS at Well Ordered Pd Sphere Segment Void (SSV) Nanostructures. *Phys. Chem. Chem. Phys.* **2009**, *11* (7), 1023–1026. https://doi.org/10.1039/B817803H

(28) Talaikis, M.; Rakickas, T.; Bužavaitė-Vertelienė, E.; Balevičius, Ž.; Orentas, E.; Mikoliūnaitė, L.; Valiokas, R.; Šablinskas, V.; Niaura, G. Synthesis of Palladium Nanoclusters and Application in UV Surface-Enhanced Raman Spectroscopy. *ACS Appl. Nano Mater.* **2026**, *9* (40), 18438–18450. https://doi.org/10.1021/acsanm.6c02506

(29) Ross, M. B.; Schatz, G. C. Aluminum and Indium Plasmonic Nanoantennas in the Ultraviolet. *J. Phys. Chem. C* **2014**, *118* (23), 12506–12514. https://doi.org/10.1021/jp503323u

(30) Kumamoto, Y.; Taguchi, A.; Honda, M.; Watanabe, K.; Saito, Y.; Kawata, S. Indium for Deep-Ultraviolet Surface-Enhanced Resonance Raman Scattering. *ACS Photonics* **2014**, *1* (7), 598–603. https://doi.org/10.1021/ph500076k

(31) Yang, Y.; Callahan, J. M.; Kim, T.-H.; Brown, A. S.; Everitt, H. O. Ultraviolet Nanoplasmonics: A Demonstration of Surface-Enhanced Raman Spectroscopy, Fluorescence, and Photodegradation Using Gallium Nanoparticles. *Nano Lett.* **2013**, *13* (6), 2837–2841. https://doi.org/10.1021/nl401145j

(32) Gutierrez, Y.; Ortiz, D.; Sanz, J. M.; Saiz, J. M.; Gonzalez, F.; Everitt, H. O.; Moreno, F. How an Oxide Shell Affects the Ultraviolet Plasmonic Behavior of Ga, Mg, and Al Nanostructures. *Opt. Express* **2016**, *24* (18), 20621. https://doi.org/10.1364/oe.24.020621

(33) Kumar, G.; Soni, R. K. Rhodium Concave Nanocubes and Nanoplates as Deep-UV Resonant SERS Platform. *J. Raman Spectrosc.* **2022**, *53* (11), 1890–1903. https://doi.org/10.1002/jrs.6427

(34) Yadav, S.; Talaikis, M.; Ryabchikov, Y. V.; Ziegler, M.; Niaura, G.; Deckert-Gaudig, T.; Sivakov, V. Copper-Based Multiwavelength UV Surface Enhanced Raman Spectroscopy. *Adv. Opt. Mater.* **2025**, *13* (18), 2500078. https://doi.org/10.1002/adom.202500078

(35) Zou, Y.; Mattarozzi, L.; Jin, H.; Ma, Q.; Cattarin, S.; Weng, S.; Douaki, A.; Lanzavecchia, G.; Kołątaj, K.; Corduri, N.; Johns, B.; Maccaferri, N.; Acuna, G.; Zheng, Z.; Jin, S.; Garoli, D. UV-SERS Monitoring of Plasmonic Photodegradation of Biomolecules on Aluminum Platforms Decorated with Rhodium Nanoparticles. *Nanoscale Adv.* **2025**, *7* (17), 5212–5220. https://doi.org/10.1039/d5na00486a

(36) Barulin, A.; Claude, J.-B.; Patra, S.; Moreau, A.; Lumeau, J.; Wenger, J. Preventing Aluminum Photocorrosion for Ultraviolet Plasmonics. *J. Phys. Chem. Lett.* **2019**, *10*, 5700–5707. https://doi.org/10.1021/acs.jpclett.9b02137

(37) Roy, P.; Badie, C.; Claude, J.-B.; Barulin, A.; Moreau, A.; Lumeau, J.; Abbarchi, M.; Santinacci, L.; Wenger, J. Preventing Corrosion of Aluminum Metal with Nanometer-Thick Films of Al2O3 Capped with TiO2 for Ultraviolet Plasmonics. *ACS Appl. Nano Mater.* **2021**, *4* (7), 7199–7205. https://doi.org/10.1021/acsanm.1c01160

(38) Toe, C. Y.; Zheng, Z.; Wu, H.; Scott, J.; Amal, R.; Ng, Y. H. Photocorrosion of Cuprous Oxide in Hydrogen Production: Rationalising Self-Oxidation or Self-Reduction. *Angew. Chem., Int. Ed.* **2018**, *57* (41), 13613–13617. https://doi.org/10.1002/anie.201807647

(39) Tran, T. H.; Nguyen, V. T. Phase Transition of $Cu_2O$ to CuO Nanocrystals by Selective Laser Heating. *Mater. Sci. Semicond. Process.* **2016**, *46*, 6–9. https://doi.org/10.1016/j.mssp.2016.01.021

(40) Kumamoto, Y.; Taguchi, A.; Kawata, S. Deep-Ultraviolet Biomolecular Imaging and Analysis. *Adv. Opt. Mater.* **2019**, *7* (5), 1801099. https://doi.org/10.1002/adom.201801099

(41) Giordano, A. N.; Rao, R. Beyond the Visible: A Review of Ultraviolet Surface-Enhanced Raman Scattering Substrate Compositions, Morphologies, and Performance. *Nanomaterials* **2023**, *13* (15), 2177. https://doi.org/10.3390/nano13152177

(42) Talaikis, M.; Mikoliūnaitė, L.; Šablinskas, V.; Adomavičiūtė-Grabusovė, S.; Sirgėdaitė, G.; Stankevičius, E.; Niaura, G. Recent Advances in Biomolecular Analysis by Ultraviolet Surface-Enhanced Resonance Raman Spectroscopy: A Review. *Chemija* **2025**, *36* (3), 139–149. https://doi.org/10.6001/chemija.2025.36.3.4

(43) Yao, X.; Popp, J.; Huang, J. Bioanalysis Using Surface-Enhanced Raman Spectroscopy: From the Perspective of Single Molecules. *ACS Nano* **2026**, *20* (18), 13405–13416. https://doi.org/10.1021/acsnano.6c00628

(44) Sanz, J. M.; Ortiz, D.; Alcaraz De La Osa, R.; Saiz, J. M.; González, F.; Brown, A. S.; Losurdo, M.; Everitt, H. O.; Moreno, F. UV Plasmonic Behavior of Various Metal Nanoparticles in the Near- and Far-Field Regimes: Geometry and Substrate Effects. *J. Phys. Chem. C* **2013**, *117* (38), 19606–19615. https://doi.org/10.1021/jp405773p

(45) Bohren, C. F.; Huffman, D. R. *Absorption and Scattering of Light by Small Particles*; Wiley, New York, 1983.

(46) Kreibig, U.; Vollmer, M. *Optical Properties of Metal Clusters*; Springer, 1995. https://doi.org/10.1007/978-3-662-09109-8

(47) Meier, M.; Wokaun, A. Enhanced Fields on Large Metal Particles: Dynamic Depolarization. *Opt. Lett.* **1983**, *8* (11), 581. https://doi.org/10.1364/ol.8.000581

(48) Knight, M. W.; Liu, L.; Wang, Y.; Brown, L.; Mukherjee, S.; King, N. S.; Everitt, H. O.; Nordlander, P.; Halas, N. J. Aluminum Plasmonic Nanoantennas. *Nano Lett.* **2012**, *12* (11), 6000–6004. https://doi.org/10.1021/nl303517v

(49) Zyubin, A. Y.; Kon, I. I.; Poltorabatko, D. A.; Samusev, I. G. FDTD Simulations for Rhodium and Platinum Nanoparticles for UV Plasmonics. *Nanomaterials* **2023**, *13* (5), 897. https://doi.org/10.3390/nano13050897

(50) Xie, Y.; Wu, Q.; Zhou, C.; Zhong, Y.; Fei, S.; Chen, J.; Guo, T.; Du, W.; Yan, Z. Rhodium Ultraviolet Plasmonic Nanocavities with Narrow Plasmon-Induced Reflection and Polarization-Tunable Field Enhancement for High-Performance SERS and Sensing. *Opt. Express* **2025**, *33* (14), 30648–30659. https://doi.org/10.1364/OE.566961

(51) Kawata, S.; Ichimura, T.; Taguchi, A.; Kumamoto, Y. Nano-Raman Scattering Microscopy: Resolution and Enhancement. *Chem. Rev.* **2017**, *117* (7), 4983–5001. https://doi.org/10.1021/acs.chemrev.6b00560

(52) Yang, Z.; Li, Q.; Fang, Y.; Sun, M. Deep Ultraviolet Tip-Enhanced Raman Scattering. *Chem. Commun.* **2011**, *47* (32), 9131. https://doi.org/10.1039/c1cc13291a

(53) Le Ru, E. C.; Etchegoin, P. G. *Principles of Surface-Enhanced Raman Spectroscopy: And Related Plasmonic Effects*, 1st ed.; Elsevier: Amsterdam ; Boston, 2009.

(54) Le Ru, E. C.; Etchegoin, P. G. Rigorous Justification of the |E|4 Enhancement Factor in Surface Enhanced Raman Spectroscopy. *Chem. Phys. Lett.* **2006**, *423* (1), 63–66. https://doi.org/10.1016/j.cplett.2006.03.042

(55) Le Ru, E. C.; Blackie, E.; Meyer, M.; Etchegoin, P. G. Surface Enhanced Raman Scattering Enhancement Factors: A Comprehensive Study. *J. Phys. Chem. C* **2007**, *111* (37), 13794–13803. https://doi.org/10.1021/jp0687908

(56) Asher, S. A. UV Resonance Raman Studies of Molecular Structure and Dynamics: Applications in Physical and Biophysical Chemistry. *Annu. Rev. Phys. Chem.* **1988**, *39* (1), 537–588. https://doi.org/10.1146/annurev.pc.39.100188.002541

(57) Oladepo, S. A.; Xiong, K.; Hong, Z.; Asher, S. A.; Handen, J.; Lednev, I. K. UV Resonance Raman Investigations of Peptide and Protein Structure and Dynamics. *Chem. Rev.* **2012**, *112* (5), 2604–2628. https://doi.org/10.1021/cr200198a

(58) Talaikis, M.; Liudvinavičius, R.; Stankevičius, E.; Selskienė, A.; Gkouzi, A.-M.; Murauskas, T.; Sivakov, V.; Niaura, G. Femtosecond Laser-Induced Nanostructures in Copper Film for UV-SERS. *ACS Appl. Mater. Interfaces* **2026**, *18* (1), 2501–2512. https://doi.org/10.1021/acsami.5c21582

(59) Lombardi, J. R.; Birke, R. L. Theory of Surface-Enhanced Raman Scattering in Semiconductors. *J. Phys. Chem. C* **2014**, *118* (20), 11120–11130. https://doi.org/10.1021/jp5020675

(60) Talaikis, M.; Petrulevičienė, M.; Čepėnas, R.; Pudžaitis, V.; Savickaja, I.; Pakštas, V.; Naujokaitis, A.; Mikoliūnaitė, L.; Šablinskas, V.; Niaura, G. UV-SERRS and SEIRAS Study of Adenine Adsorption on Cuprous Oxide Nanostructures. *Spectrochim. Acta, Part A* **2026**, *363*, 128346. https://doi.org/10.1016/j.saa.2026.128346

(61) Remeikiene, A.; Matulaitiene, I.; Selskis, A.; Talaikis, M.; Niaura, G. Electrochemical UV-SERS of Adenine on Cobalt Electrode. *Spectrochim. Acta, Part A* **2025**, *330*, 125733. https://doi.org/10.1016/j.saa.2025.125733

(62) Lakowicz, J. R. *Principles of Fluorescence Spectroscopy*; Springer US; 3rd ed., 2006.

(63) Novotny, L.; van Hulst, N. Antennas for Light. *Nat. Photonics* **2011**, *5* (2), 83–90. https://doi.org/10.1038/nphoton.2010.237

(64) Aouani, H.; Mahboub, O.; Bonod, N.; Devaux, E.; Popov, E.; Rigneault, H.; Ebbesen, T. W.; Wenger, J. Bright Unidirectional Fluorescence Emission of Molecules in a Nanoaperture with Plasmonic Corrugations. *Nano Lett.* **2011**, *11* (2), 637–644. https://doi.org/10.1021/nl103738d

(65) Koenderink, A. F. Single-Photon Nanoantennas. *ACS Photonics* **2017**, *4* (4), 710–722. https://doi.org/10.1021/acsphotonics.7b00061

(66) Jiao, X.; Peterson, E. M.; Harris, J. M.; Blair, S. UV Fluorescence Lifetime Modification by Aluminum Nanoapertures. *ACS Photonics* **2014**, *1* (12), 1270–1277. https://doi.org/10.1021/ph500267n

(67) Akselrod, G. M.; Argyropoulos, C.; Hoang, T. B.; Ciracì, C.; Fang, C.; Huang, J.; Smith, D. R.; Mikkelsen, M. H. Probing the Mechanisms of Large Purcell Enhancement in Plasmonic Nanoantennas. *Nat. Photonics* **2014**, *8* (11), 835–840. https://doi.org/10.1038/nphoton.2014.228

(68) Koenderink, A. F. On the Use of Purcell Factors for Plasmon Antennas. *Opt. Lett.* **2010**, *35* (24), 4208–4210. https://doi.org/10.1364/OL.35.004208

(69) Haustein, E.; Schwille, P. Ultrasensitive Investigations of Biological Systems by Fluorescence Correlation Spectroscopy. *Methods* **2003**, *29* (2), 153–166. https://doi.org/10.1016/S1046-2023(02)00306-7

(70) Ries, J.; Schwille, P. Fluorescence Correlation Spectroscopy. *BioEssays* **2012**, *34* (5), 361–368. https://doi.org/10.1002/bies.201100111

(71) Barulin, A.; Wenger, J. Ultraviolet Photostability Improvement for Autofluorescence Correlation Spectroscopy on Label-Free Proteins. *J. Phys. Chem. Lett.* **2020**, *11* (6), 2027–2035. https://doi.org/10.1021/acs.jpclett.0c00209

(72) Hevekerl, H.; Tornmalm, J.; Widengren, J. Fluorescence-Based Characterization of Non-Fluorescent Transient States of Tryptophan – Prospects for Protein Conformation and Interaction Studies. *Sci. Rep.* **2016**, *6*, 35052. https://doi.org/10.1038/srep35052

(73) Adams, P. D.; Chen, Y.; Ma, K.; Zagorski, M. G.; Sönnichsen, F. D.; McLaughlin, M. L.; Barkley, M. D. Intramolecular Quenching of Tryptophan Fluorescence by the Peptide Bond in Cyclic Hexapeptides. *J. Am. Chem. Soc.* **2002**, *124* (31), 9278–9286. https://doi.org/10.1021/ja0167710

(74) Khatua, S.; Paulo, P. M. R.; Yuan, H.; Gupta, A.; Zijlstra, P.; Orrit, M. Resonant Plasmonic Enhancement of Single-Molecule Fluorescence by Individual Gold Nanorods. *ACS Nano* **2014**, *8* (5), 4440–4449. https://doi.org/10.1021/nn406434y

(75) Akbay, N.; Lakowicz, J. R.; Ray, K. Distance-Dependent Metal-Enhanced Intrinsic Fluorescence of Proteins Using Polyelectrolyte Layer-by-Layer Assembly and Aluminum Nanoparticles. *J. Phys. Chem. C* **2012**, *116* (19), 10766–10773. https://doi.org/10.1021/jp2122714

(76) Forestiere, C.; Handin, A.; Dal Negro, L. Enhancement of Molecular Fluorescence in the UV Spectral Range Using Aluminum Nanoantennas. *Plasmonics* **2014**, *9* (3), 715–725. https://doi.org/10.1007/s11468-014-9691-6

(77) Jiao, X.; Wang, Y.; Blair, S. UV Fluorescence Enhancement by Al and Mg Nanoapertures. *J. Phys. D: Appl. Phys.* **2015**, *48* (18), 184007. https://doi.org/10.1088/0022-3727/48/18/184007

(78) Dorh, N.; Sarua, A.; Stokes, J.; Hueting, N. A.; Cryan, M. J. Fluorescent Emission Enhancement by Aluminium Nanoantenna Arrays in the near UV. *J. Opt.* **2016**, *18* (7), 075008. https://doi.org/10.1088/2040-8978/18/7/075008

(79) Vietz, C.; Kaminska, I.; Sanz Paz, M.; Tinnefeld, P.; Acuna, G. P. Broadband Fluorescence Enhancement with Self-Assembled Silver Nanoparticle Optical Antennas. *ACS Nano* **2017**, *11* (5), 4969–4975. https://doi.org/10.1021/acsnano.7b01621

(80) Curto, A. G.; Volpe, G.; Taminiau, T. H.; Kreuzer, M. P.; Quidant, R.; van Hulst, N. F. Unidirectional Emission of a Quantum Dot Coupled to a Nanoantenna. *Science* **2010**, *329* (5994), 930–933. https://doi.org/10.1126/science.1191922

(81) Jun, Y. C.; Huang, K. C. Y.; Brongersma, M. L. Plasmonic Beaming and Active Control over Fluorescent Emission. *Nat. Commun.* **2011**, *2* (1), 283. https://doi.org/10.1038/ncomms1286

(82) Andersen, S. K. H.; Bogdanov, S.; Makarova, O.; Xuan, Y.; Shalaginov, M. Y.; Boltasseva, A.; Bozhevolnyi, S. I.; Shalaev, V. M. Hybrid Plasmonic Bullseye Antennas for Efficient Photon Collection. *ACS Photonics* **2018**, *5* (3), 692–698. https://doi.org/10.1021/acsphotonics.7b01194

(83) Wang, J.; Wu, Z.; Wei, J.; Hu, J.; Yu, H.; Su, G.; Hu, L.; Yan, X.; Zhan, P.; Liu, F. Improving Aluminum Ultraviolet Plasmonic Activity through a 1 Nm Ta-C Film. *ACS Appl. Mater. Interfaces* **2021**, *13* (6), 7672–7679. https://doi.org/10.1021/acsami.0c18473

(84) Roa, S.; Abarzua, G. Nano-Gapped Al/Al2O3 Nanorods: A Novel Paradigm for Efficient SERS-Based Sensing in the Deep UV Region. *J. Mater. Chem. C* **2025**, *13* (36), 18882–18893. https://doi.org/10.1039/d5tc01925g

(85) Das, R.; Soni, R. K. Highly Stable In@SiO2 Core-Shell Nanostructures for Ultraviolet Surface-Enhanced Raman Spectroscopy. *Appl. Surf. Sci.* **2019**, *489*, 755–765. https://doi.org/10.1016/j.apsusc.2019.06.003

(86) Watson, A. M.; Zhang, X.; Alcaraz de la Osa, R.; Sanz, J. M.; González, F.; Moreno, F.; Finkelstein, G.; Liu, J.; Everitt, H. O. Rhodium Nanoparticles for Ultraviolet Plasmonics. *Nano Lett.* **2015**, *15* (2), 1095–1100. https://doi.org/10.1021/nl5040623

(87) Szczerbiński, J.; Gyr, L.; Kaeslin, J.; Zenobi, R. Plasmon-Driven Photocatalysis Leads to Products Known from E-Beam and X-Ray-Induced Surface Chemistry. *Nano Lett.* **2018**, *18* (11), 6740–6749. https://doi.org/10.1021/acs.nanolett.8b02426

(88) Gutiérrez, Y.; Losurdo, M.; González, F.; Everitt, H. O.; Moreno, F. Nanoplasmonic Photothermal Heating and Near-Field Enhancements: A Comparative Survey of 19 Metals. *J. Phys. Chem. C* **2020**, *124* (13), 7386–7395. https://doi.org/10.1021/acs.jpcc.0c00757

(89) Yao, X.; Höppener, C.; Schneidewind, H.; Hoeppener, S.; Tang, Z.; Buchholz, A.; König, A.; Mogavero, S.; Diegel, M.; Dellith, J.; Turchanin, A.; Plass, W.; Hube, B.; Deckert, V. Targeted Suppression of Peptide Degradation in Ag-Based Surface-Enhanced Raman Spectra by Depletion of Hot Carriers. *Small* **2022**, *18* (52), 2205080. https://doi.org/10.1002/smll.202205080

(90) Etchegoin, P. G.; Lacharmoise, P. D.; Le Ru, E. C. Influence of Photostability on Single-Molecule Surface Enhanced Raman Scattering Enhancement Factors. *Anal. Chem.* **2009**, *81* (2), 682–688. https://doi.org/10.1021/ac802083z

(91) Pellegrotti, J. V.; Acuna, G. P.; Puchkova, A.; Holzmeister, P.; Gietl, A.; Lalkens, B.; Stefani, F. D.; Tinnefeld, P. Controlled Reduction of Photobleaching in DNA Origami–Gold Nanoparticle Hybrids. *Nano Lett.* **2014**, *14* (5), 2831–2836. https://doi.org/10.1021/nl500841n

(92) Sigle, D. O.; Perkins, E.; Baumberg, J. J.; Mahajan, S. Reproducible Deep-UV SERRS on Aluminum Nanovoids. *J. Phys. Chem. Lett.* **2013**, *4* (9), 1449–1452. https://doi.org/10.1021/jz4004813

(93) Dubey, A.; Mishra, R.; Cheng, C.-W.; Kuang, Y.-P.; Gwo, S.; Yen, T.-J. Demonstration of a Superior Deep-UV Surface-Enhanced Resonance Raman Scattering (SERRS) Substrate and Single-Base Mutation Detection in Oligonucleotides. *J. Am. Chem. Soc.* **2021**, *143* (46), 19282–19286. https://doi.org/10.1021/jacs.1c09762

(94) Long, G. L.; Winefordner, J. D. Limit of Detection. A Closer Look at the IUPAC Definition. *Anal. Chem.* **1983**, *55* (7), 712A-724A. https://doi.org/10.1021/ac00258a001

(95) Lalisse, A.; Tessier, G.; Plain, J.; Baffou, G. Quantifying the Efficiency of Plasmonic Materials for Near-Field Enhancement and Photothermal Conversion. *J. Phys. Chem. C* **2015**, *119* (45), 25518–25528. https://doi.org/10.1021/acs.jpcc.5b09294

(96) Knight, M. W.; King, N. S.; Liu, L.; Everitt, H. O.; Nordlander, P.; Halas, N. J. Aluminum for Plasmonics. *ACS Nano* **2014**, *8* (1), 834–840. https://doi.org/10.1021/nn405495q

(97) Gérard, D.; Gray, S. K. Aluminium Plasmonics. *J. Phys. D: Appl. Phys.* **2014**, *48* (18), 184001. https://doi.org/10.1088/0022-3727/48/18/184001

(98) Dörfer, T.; Schmitt, M.; Popp, J. Deep-UV Surface-enhanced Raman Scattering. *J. Raman Spectrosc.* **2007**, *38* (11), 1379–1382. https://doi.org/10.1002/jrs.1831

(99) Martin, J.; Plain, J. Fabrication of Aluminium Nanostructures for Plasmonics. *J. Phys. D: Appl. Phys.* **2014**, *48* (18), 184002. https://doi.org/10.1088/0022-3727/48/18/184002

(100) Shukla, S.; Arora, P. Aluminum as a Competitive Plasmonic Material for the Entire Electromagnetic Spectrum: A Review. *Results Opt.* **2025**, *18*, 100760. https://doi.org/10.1016/j.rio.2024.100760

(101) McPeak, K. M.; Jayanti, S. V.; Kress, S. J. P.; Meyer, S.; Iotti, S.; Rossinelli, A.; Norris, D. J. Plasmonic Films Can Easily Be Better: Rules and Recipes. *ACS Photonics* **2015**, *2* (3), 326–333. https://doi.org/10.1021/ph5004237

(102) Cheng, C.; Raja, S. S.; Chang, C.; Zhang, X.; Liu, P.; Lee, Y.; Shih, C.; Gwo, S. Epitaxial Aluminum Plasmonics Covering Full Visible Spectrum. *Nanophotonics* **2021**, *10* (1), 627–637. https://doi.org/10.1515/nanoph-2020-0402

(103) Raja, S. S.; Cheng, C.-W.; Sang, Y.; Chen, C.-A.; Zhang, X.-Q.; Dubey, A.; Yen, T.-J.; Chang, Y.-M.; Lee, Y.-H.; Gwo, S. Epitaxial Aluminum Surface-Enhanced Raman Spectroscopy Substrates for Large-Scale 2D Material Characterization. *ACS Nano* **2020**, *14* (7), 8838–8845. https://doi.org/10.1021/acsnano.0c03462

(104) Yang, Z.-L.; Li, Q.-H.; Ren, B.; Tian, Z.-Q. Tunable SERS from Aluminium Nanohole Arrays in the Ultraviolet Region. *Chem. Commun.* **2011**, *47* (13), 3909–3911. https://doi.org/10.1039/c0cc05311b

(105) Hu, J.; Huang, S.; Dai, Z.; Gao, C.; Wang, X.; Liu, D.; Li, Y. Small-Period DUV Plasmonic Al Nanohole Arrays Fabricated by Wet Colloidal Template/Substrate and the Interface and Hole Size-Dependent E-Field Enhancement Effect. *Appl. Opt.* **2025**, *64* (1), 129–137. https://doi.org/10.1364/AO.547785

(106) Cai, Y.; Xu, H.; Li, Z.; Shang, Y.; Li, H.; Zhu, S.; Huang, L. Facile Fabrication of Al Nanoparticle Arrays with Continuous Tunable Diameter and Plasmonic Band for UV–Visible SERS Detection. *Opt. Mater.* **2023**, *135*, 113318. https://doi.org/10.1016/j.optmat.2022.113318

(107) Jha, S. K.; Ekinci, Y.; Agio, M.; Löffler, J. F. Towards Deep-UV Surface-Enhanced Resonance Raman Spectroscopy of Explosives: Ultrasensitive, Real-Time and Reproducible Detection of TNT. *Analyst* **2015**, *140* (16), 5671–5677. https://doi.org/10.1039/c4an01719f

(108) Bhardwaj, L.; Vidhya, C. M.; Singh, J. P. Deep-UV SERRS for Ultrasensitive Detection and Machine Learning-Assisted Classification of Nitroaromatic Explosives via in Situ Sn-Decorated Aluminum Nanorod Arrays. *Appl. Surf. Sci.* **2027**, *755*, 168974. https://doi.org/10.1016/j.apsusc.2026.168974

(109) Zhu, X.; Imran Hossain, G. Md.; George, M.; Farhang, A.; Cicek, A.; Yanik, A. A. Beyond Noble Metals: High Q-Factor Aluminum Nanoplasmonics. *ACS Photonics* **2020**, *7* (2), 416–424. https://doi.org/10.1021/acsphotonics.9b01368

(110) Zeng, Y.; Gao, R.; Wang, J.; Shih, T.-M.; Sun, G.; Lin, J.; He, Y.; Chen, J.; Zhan, D.; Zhu, J.; Yang, W.; Ren, P.; Jiao, F.; Yang, Z. Light-Trapped Nanocavities for Ultraviolet Surface-Enhanced Raman Scattering. *J. Phys. Chem. C* **2021**, *125* (31), 17241–17247. https://doi.org/10.1021/acs.jpcc.1c05175

(111) Li, L.; Fang Lim, S.; Puretzky, A. A.; Riehn, R.; Hallen, H. D. Near-Field Enhanced Ultraviolet Resonance Raman Spectroscopy Using Aluminum Bow-Tie Nano-Antenna. *Appl. Phys. Lett.* **2012**, *101* (11), 113116. https://doi.org/10.1063/1.4746747

(112) Ding, T.; Sigle, D. O.; Hermann, L. O.; Wolverson, D.; Baumberg, J. J. Nanoimprint Lithography of Al Nanovoids for Deep-UV SERS. *ACS Appl. Mater. Interfaces* **2014**, *6* (20), 17358–17363. https://doi.org/10.1021/am505511v

(113) Khelidj, H.; Gourdin, A.; Ozerov, I.; Moreau, A.; Kerzabi, B.; Grosso, D.; Wenger, J. High-Throughput Fabrication of Zero-Mode Waveguide Nanoaperture Arrays with Sol-Gel Nanoimprint Lithography for Enhanced Single Molecule Fluorescence Detection. *Small* **2026**, *22* (2), e10587. https://doi.org/10.1002/smll.202510587

(114) Lin, B.-W.; Tai, Y.-H.; Lee, Y.-C.; Xing, D.; Lin, H.-C.; Yamahara, H.; Ho, Y.-L.; Tabata, H.; Daiguji, H.; Delaunay, J.-J. Aluminum-Black Silicon Plasmonic Nano-Eggs Structure for Deep-UV Surface-Enhanced Resonance Raman Spectroscopy. *Appl. Phys. Lett.* **2022**, *120* (5), 051102. https://doi.org/10.1063/5.0084907

(115) Garoli, D.; Schirato, A.; Giovannini, G.; Cattarin, S.; Ponzellini, P.; Calandrini, E.; Proietti Zaccaria, R.; D’Amico, F.; Pachetti, M.; Yang, W.; Jin, H.-J.; Krahne, R.; Alabastri, A. Galvanic Replacement Reaction as a Route to Prepare Nanoporous Aluminum for UV Plasmonics. *Nanomaterials* **2020**, *10* (1), 102. https://doi.org/10.3390/nano10010102

(116) Ponzellini, P.; Giovannini, G.; Cattarin, S.; Zaccaria, R. P.; Marras, S.; Prato, M.; Schirato, A.; D’Amico, F.; Calandrini, E.; De Angelis, F.; Yang, W.; Jin, H.-J.; Alabastri, A.; Garoli, D. Metallic Nanoporous Aluminum–Magnesium Alloy for UV-Enhanced Spectroscopy. *J. Phys. Chem. C* **2019**, *123* (33), 20287–20296. https://doi.org/10.1021/acs.jpcc.9b04230

(117) Nguyen, L.; Hashimoto, T.; Zakharov, D. N.; Stach, E. A.; Rooney, A. P.; Berkels, B.; Thompson, G. E.; Haigh, S. J.; Burnett, T. L. Atomic-Scale Insights into the Oxidation of Aluminum. *ACS Appl. Mater. Interfaces* **2018**, *10* (3), 2230–2235. https://doi.org/10.1021/acsami.7b17224

(118) Zhang, F.; Martin, J.; Plain, J. Long-Term Stability of Plasmonic Resonances Sustained by Evaporated Aluminum Nanostructures. *Opt. Mater. Express* **2019**, *9* (1), 85–94. https://doi.org/10.1364/OME.9.000085

(119) Fernando, K. A. S.; Franqui-Rios, S.; Giordano, A. N.; Rao, R.; Dunlap, J. H.; Baldwin, L. A.; Crouse, C. A. Synthesis of Stable Aluminum Nanoparticles at Varying Reactant Concentrations and Their Surface-Enhanced Raman Scattering Activity. *Langmuir* **2025**, *41* (36), 25015–25024. https://doi.org/10.1021/acs.langmuir.5c03762

(120) Renard, D.; Tian, S.; Ahmadivand, A.; DeSantis, C. J.; Clark, B. D.; Nordlander, P.; Halas, N. J. Polydopamine-Stabilized Aluminum Nanocrystals: Aqueous Stability and Benzo[a]Pyrene Detection. *ACS Nano* **2019**, *13* (3), 3117–3124. https://doi.org/10.1021/acsnano.8b08445

(121) Renard, D.; Tian, S.; Lou, M.; Neumann, O.; Yang, J.; Bayles, A.; Solti, D.; Nordlander, P.; Halas, N. J. UV-Resonant Al Nanocrystals: Synthesis, Silica Coating, and Broadband Photothermal Response. *Nano Lett.* **2021**, *21* (1), 536–542. https://doi.org/10.1021/acs.nanolett.0c04020

(122) Zhang, X.; Li, P.; Barreda, Á.; Gutiérrez, Y.; González, F.; Moreno, F.; O. Everitt, H.; Liu, J. Size-Tunable Rhodium Nanostructures for Wavelength-Tunable Ultraviolet Plasmonics. *Nanoscale Horiz.* **2016**, *1* (1), 75–80. https://doi.org/10.1039/C5NH00062A

(123) Xu, L.; Liu, D.; Chen, D.; Liu, H.; Yang, J. Size and Shape Controlled Synthesis of Rhodium Nanoparticles. *Heliyon* **2019**, *5* (1), e01165. https://doi.org/10.1016/j.heliyon.2019.e01165

(124) Muñeton Arboleda, D.; Coviello, V.; Palumbo, A.; Pilot, R.; Amendola, V. Rhodium Nanospheres for Ultraviolet and Visible Plasmonics. *Nanoscale Horiz.* **2025**, *10* (2), 336–348. https://doi.org/10.1039/d4nh00449c

(125) Alcaraz de la Osa, R.; Sanz, J. M.; Barreda, A. I.; Saiz, J. M.; González, F.; Everitt, H. O.; Moreno, F. Rhodium Tripod Stars for UV Plasmonics. *J. Phys. Chem. C* **2015**, *119* (22), 12572–12580. https://doi.org/10.1021/acs.jpcc.5b00983

(126) Banerjee, S.; Mattarozzi, L.; Maccaferri, N.; Cattarin, S.; Weng, S.; Douaki, A.; Lanzavecchia, G.; Sapunova, A.; D’Amico, F.; Ma, Q.; Zou, Y.; Krahne, R.; Kneipp, J.; Garoli, D. Porous Aluminum Decorated with Rhodium Nanoparticles: Preparation and Use as a Platform for UV SERS. *Mater. Adv.* **2024**, *5* (15), 6248–6254. https://doi.org/10.1039/d4ma00203b

(127) De Marchi, S.; Núñez-Sánchez, S.; Bodelón, G.; Pérez-Juste, J.; Pastoriza-Santos, I. Pd Nanoparticles as a Plasmonic Material: Synthesis, Optical Properties and Applications. *Nanoscale* **2020**, *12* (46), 23424–23443. https://doi.org/10.1039/D0NR06270G

(128) Gutiérrez, Y.; Losurdo, M.; García-Fernández, P.; Sainz De La Maza, M.; González, F.; Brown, A. S.; Everitt, H. O.; Junquera, J.; Moreno, F. Gallium Polymorphs: Phase-Dependent Plasmonics. *Adv. Opt. Mater.* **2019**, *7* (13), 1900307. https://doi.org/10.1002/adom.201900307

(129) Gutiérrez, Y.; García-Fernández, P.; Junquera, J.; Brown, A. S.; Moreno, F.; Losurdo, M. Polymorphic Gallium for Active Resonance Tuning in Photonic Nanostructures: From Bulk Gallium to Two-dimensional (2D) Gallenene. *Nanophotonics* **2018**, *9* (14), 4233–4252. https://doi.org/10.1515/nanoph-2020-0314

(130) Pan, Y.; Chu, L.; Liu, J.; Lv, B.; Belfiore, L. A.; Tang, J. Precise Control of Copper-Localized Surface Plasmon Resonance in the Near Infrared Region for Enhancement of Up-Conversion Luminescence. *Metals* **2020**, *10* (5), 628. https://doi.org/10.3390/met10050628

(131) Wang, H.; Tam, F.; Grady, N. K.; Halas, N. J. Cu Nanoshells: Effects of Interband Transitions on the Nanoparticle Plasmon Resonance. *J. Phys. Chem. B* **2005**, *109* (39), 18218–18222. https://doi.org/10.1021/jp053863t

(132) Gerhardt, U. Effect of Uniaxial and Hydrostatic Strain on the Optical Constants and the Electronic Structure of Copper. *Phys. Rev.* **1968**, *172* (3), 651–664. https://doi.org/10.1103/PhysRev.172.651

(133) Pells, G. P.; Shiga, M. The Optical Properties of Copper and Gold as a Function of Temperature. *J. Phys. C: Solid State Phys.* **1969**, *2* (10), 1835–1846. https://doi.org/10.1088/0022-3719/2/10/318

(134) Meyer, B. K.; Polity, A.; Reppin, D.; Becker, M.; Hering, P.; Klar, P. J.; Sander, Th.; Reindl, C.; Benz, J.; Eickhoff, M.; Heiliger, C.; Heinemann, M.; Bläsing, J.; Krost, A.; Shokovets, S.; Müller, C.; Ronning, C. Binary Copper Oxide Semiconductors: From Materials towards Devices. *Phys. Status Solidi B* **2012**, *249* (8), 1487–1509. https://doi.org/10.1002/pssb.201248128

(135) Ito, T.; Kawashima, T.; Yamaguchi, H.; Masumi, T.; Adachi, S. Optical Properties of $Cu_2O$ Studied by Spectroscopic Ellipsometry. *J. Phys. Soc. Jpn.* **1998**, *67* (6), 2125–2131. https://doi.org/10.1143/JPSJ.67.2125

(136) Wang, Y.; Lany, S.; Ghanbaja, J.; Fagot-Revurat, Y.; Chen, Y. P.; Soldera, F.; Horwat, D.; Mücklich, F.; Pierson, J. F. Electronic Structures of $Cu_2O$, $Cu_4O_3$, and CuO: A Joint Experimental and Theoretical Study. *Phys. Rev. B* **2016**, *94* (24), 245418. https://doi.org/10.1103/PhysRevB.94.245418

(137) Talaikis, M.; Petrikaitė, V.; Čepėnas, R.; Stankevičius, E.; Rakickas, T.; Drabavičius, A.; Plaušinaitienė, V.; Mikoliūnaitė, L.; Šablinskas, V.; Niaura, G. Laser-Ablated Hybrid Magnetic and Bimetallic Copper-Based Nanoparticles for UV-SERS. *Mater. Chem. Phys.* **2026**, *365*, 132912. https://doi.org/10.1016/j.matchemphys.2026.132912

(138) Jin, H.; Sapunova, A.; Zou, Y.; Douaki, A.; Lanzavecchia, G.; Maccaferri, N.; De Angelis, C.; Krahne, R.; Zheng, Z.; Jin, S.; Garoli, D. Nanoporous Copper Films as Platform for UV-SERS: Sensitivity and Ability to Perform Chiral Discrimination. arXiv 2026. https://doi.org/10.48550/arxiv.2609.02061

(139) Xie, Y.; Wu, D. Y.; Liu, G. K.; Huang, Z. F.; Ren, B.; Yan, J. W.; Yang, Z. L.; Tian, Z. Q. Adsorption and Photon-Driven Charge Transfer of Pyridine on a Cobalt Electrode Analyzed by Surface Enhanced Raman Spectroscopy and Relevant Theories. *J. Electroanal. Chem.* **2003**, *554–555*, 417–425. https://doi.org/10.1016/S0022-0728(03)00318-8

(140) D. Y. Wu; Y. Xie; B. Ren; J. W. Yan; B. W. Mao; Z. Q. Tian. Surface Enhanced Raman Scattering from Bare Cobalt Electrode Surfaces. *PhysChemComm* **2001**, *4* (18), 89. https://doi.org/10.1039/b105667k

(141) Gustavo F. S. Andrade; Alexandre G. Brolo; Marcia L. A. Temperini. Comparison of SERS Performances of Co and Ni Ultrathin Films over Silver to Electrochemically Activated Co and Ni Electrodes. *J. Phys. Chem. C* **2008**, *112* (39), 15348–15355. https://doi.org/10.1021/jp8016858

(142) Yin, P.-G.; Jiang, L.; You, T.-T.; Zhou, W.; Li, L.; Guo, L.; Yang, S. Surface-Enhanced Raman Spectroscopy with Self-Assembled Cobalt Nanoparticle Chains: Comparison of Theory and Experiment. *Phys. Chem. Chem. Phys.* **2010**, *12* (36), 10781. https://doi.org/10.1039/c002662j

(143) Moreira, M.; Pecquenard, A.; Baalbaki, R.; Cottancin, E.; Pellarin, M.; Boisron, O.; Blanchard, N.; Roiban, L.; Masenelli-Varlot, K.; Li, X.; Kociak, M.; Hillenkamp, M. Deep-UV Plasmonics with Stable In2Au Alloy (Blue Gold) Nanoparticles. *ACS Nano* **2026**, *20* (30), 21423–21434. https://doi.org/10.1021/acsnano.6c08377

(144) Reineck, P.; Lin, Y.; Gibson, B. C.; Dickey, M. D.; Greentree, A. D.; Maksymov, I. S. UV Plasmonic Properties of Colloidal Liquid-Metal Eutectic Gallium-Indium Alloy Nanoparticles. *Sci. Rep.* **2019**, *9* (1), 5345. https://doi.org/10.1038/s41598-019-41789-8

(145) Liu, M.; Shi, Y.; Wu, M.; Tian, Y.; Wei, H.; Sun, Q.; Shafi, M.; Man, B. UV Surface-Enhanced Raman Scattering Properties of SnSe2 Nanoflakes. *J. Raman Spectrosc.* **2020**, *51* (5), 750–755. https://doi.org/10.1002/jrs.5846

(146) Kamali, K. UV Excited Enhanced Raman Scattering on Carbon-Doped SnS2 Nanoflowers. *Mater. Res. Bull.* **2022**, *150*, 111757. https://doi.org/10.1016/j.materresbull.2022.111757

(147) Dong, Z.; Wang, T.; Chi, X.; Ho, J.; Tserkezis, C.; Yap, S. L. K.; Rusydi, A.; Tjiptoharsono, F.; Thian, D.; Mortensen, N. A.; Yang, J. K. W. Ultraviolet Interband Plasmonics With Si Nanostructures. *Nano Lett.* **2019**, *19* (11), 8040–8048. https://doi.org/10.1021/acs.nanolett.9b03243

(148) Lee, B.; Chiang, M. F.; Ho, P. Y.; Chen, K.; Lee, J.; Hsu, P. H.; Peng, Y. C.; Hou, J.; Chen, S.; Lee, Q.; Chang, C.; Li, B.; Lin, T.; Lin, C.; Shih, M.; Lien, D.; Lin, Y.; Horng, R.; Kivshar, Y.; Tseng, M. L. Deep-UV Silicon Polaritonic Metasurfaces for Enhancing Biomolecule Autofluorescence and Two-Dimensional Material Double-Resonance Raman Scattering. *Adv. Funct. Mater.* **2025**, *35* (14), 2420439. https://doi.org/10.1002/adfm.202420439

(149) Zhang, Y.; Qin, Y.; Deng, M.; Lyu, Z.; Wen, W.; Lu, G.; Liu, Y. Deep-Ultraviolet Interband-Plasmonic Surface Lattice Resonance Drives Weak-Metal-like Photoemission in Silicon Metasurfaces. *Nano Lett.* **2026**, *26* (49), 17317–17325. https://doi.org/10.1021/acs.nanolett.6c04982

(150) Jeong, M.; Lee, J.; Lee, S.; Lim, J.; An, J.; Rho, J. Deep Ultraviolet Bound States in the Continuum. *Sci. Adv.* **2026**, *12* (47), eaej0568. https://doi.org/10.1126/sciadv.aej0568

(151) Zheng, J.; Liu, X.; Tian, M.; Su, Y.; Li, L. Hybrid Metal-Dielectric Gratings (HMDGs) as an Alternative UV-SERS Substrate. *Phys. Chem. Chem. Phys.* **2023**, *25* (22), 15257–15262. https://doi.org/10.1039/d3cp01911j

(152) Zhang, M.; Zhang, Q.; Zhang, D.; Tian, Z.; Li, Q.; Yun, F. Hexagonal Boron Nitride Nanosheet Film-Veiled Ag Nanoparticles for Ultrasensitive and Long-Term Stable SERS Substrates under Visible and UV Excitation. *Appl. Surf. Sci.* **2025**, *688*, 162387. https://doi.org/10.1016/j.apsusc.2025.162387

(153) Liu, Z.; Wang, C.; Zhen, X.; Xie, S.; Cui, T.; Zhan, R.; Ke, Y.; Tang, S.; Chen, H.; Shao, L.; Shen, Y.; Deng, S. Deep-Ultraviolet Plasmonic Molybdenum Nanoholes for Adenine Detection via Deep-Learning-Enhanced Raman Scattering Spectroscopy. *Photonics Res.* **2026**, *14* (4), 1097–1110. https://doi.org/10.1364/prj.577835

(154) Kielb, P.; Sezer, M.; Katz, S.; Lopez, F.; Schulz, C.; Gorton, L. Spectroscopic Observation of Calcium-Induced Reorientation of Cellobiose Dehydrogenase Immobilized on Electrodes and Its Effect on Electrocatalytic Activity. *ChemPhysChem* **2015**, *16* (9), 1960–1968. https://doi.org/10.1002/cphc.201500112

(155) Patra, S.; Baibakov, M.; Claude, J.-B.; Wenger, J. Surface Passivation of Zero-Mode Waveguide Nanostructures: Benchmarking Protocols and Fluorescent Labels. *Sci. Rep.* **2020**, *10* (1), 5235. https://doi.org/10.1038/s41598-020-61856-9

(156) Korlach, J.; Marks, P. J.; Cicero, R. L.; Gray, J. J.; Murphy, D. L.; Roitman, D. B.; Pham, T. T.; Otto, G. A.; Foquet, M.; Turner, S. W. Selective Aluminum Passivation for Targeted Immobilization of Single DNA Polymerase Molecules in Zero-Mode Waveguide Nanostructures. *Proc. Natl. Acad. Sci. U.S.A.* **2008**, *105* (4), 1176–1181. https://doi.org/10.1073/pnas.0710982105

(157) Levene, M. J.; Korlach, J.; Turner, S. W.; Foquet, M.; Craighead, H. G.; Webb, W. W. Zero-Mode Waveguides for Single-Molecule Analysis at High Concentrations. *Science* **2003**, *299* (5607), 682–686. https://doi.org/10.1126/science.1079700

(158) Holzmeister, P.; Acuna, G. P.; Grohmann, D.; Tinnefeld, P. Breaking the Concentration Limit of Optical Single-Molecule Detection. *Chem. Soc. Rev.* **2014**, *43* (4), 1014–1028. https://doi.org/10.1039/C3CS60207A

(159) Punj, D.; Ghenuche, P.; Moparthi, S. B.; de Torres, J.; Grigoriev, V.; Rigneault, H.; Wenger, J. Plasmonic Antennas and Zero-Mode Waveguides to Enhance Single Molecule Fluorescence Detection and Fluorescence Correlation Spectroscopy toward Physiological Concentrations. *WIREs Nanomed. Nanobiotechnol.* **2014**, *6* (3), 268–282. https://doi.org/10.1002/wnan.1261

(160) Debbichi, L.; Marco De Lucas, M. C.; Pierson, J. F.; Krüger, P. Vibrational Properties of CuO and $Cu_4O_3$ from First-Principles Calculations, and Raman and Infrared Spectroscopy. *J. Phys. Chem. C* **2012**, *116* (18), 10232–10237. https://doi.org/10.1021/jp303096m

(161) Sander, T.; Reindl, C. T.; Giar, M.; Eifert, B.; Heinemann, M.; Heiliger, C.; Klar, P. J. Correlation of Intrinsic Point Defects and the Raman Modes of Cuprous Oxide. *Phys. Rev. B* **2014**, *90* (4), 045203. https://doi.org/10.1103/PhysRevB.90.045203

(162) Eftink, M. R. Fluorescence Techniques for Studying Protein Structure. In *Methods of Biochemical Analysis*; John Wiley & Sons, Ltd, 1991; pp 127–205. https://doi.org/10.1002/9780470110560.ch3

(163) Beechem, J. M.; Brand, L. Time-Resolved Fluorescence of Proteins. *Annu. Rev. Biochem.* **1985**, *54*, 43–71. https://doi.org/10.1146/annurev.bi.54.070185.000355

(164) Croce, A. C.; Bottiroli, G. Autofluorescence Spectroscopy and Imaging: A Tool for Biomedical Research and Diagnosis. *Eur. J. Histochem.* **2014**, *58* (4), 2461. https://doi.org/10.4081/ejh.2014.2461

(165) Monici, M. Cell and Tissue Autofluorescence Research and Diagnostic Applications. In *Biotechnology Annual Review*; Elsevier, 2005; Vol. 11, pp 227–256. https://doi.org/10.1016/S1387-2656(05)11007-2

(166) Arroyo, J. O.; Kukura, P. Non-Fluorescent Schemes for Single-Molecule Detection, Imaging and Spectroscopy. *Nat. Photonics* **2016**, *10* (1), 11–17. https://doi.org/10.1038/nphoton.2015.251

(167) Roesel, T.; Dahlin, A.; Piliarik, M.; Fitzpatrick, L. W.; Špačková, B. Label-Free Single-Molecule Optical Detection. *npj Biosens.* **2025**, *2* (1), 32. https://doi.org/10.1038/s44328-025-00048-9

(168) Masuda, K.; Gordon, R.; Kukura, P.; Langhammer, C.; Oh, S.-H.; Vollmer, F.; Zijlstra, P. Future Directions in All-Optical Label-Free Single-Molecule Sensing. *npj Biosens.* **2026**, *3* (1), 3. https://doi.org/10.1038/s44328-025-00069-4

(169) Liang, F.; Guo, Y.; Hou, S.; Quan, Q. Photonic-Plasmonic Hybrid Single-Molecule Nanosensor Measures the Effect of Fluorescent Labels on DNA-Protein Dynamics. *Sci. Adv.* **2017**, *3* (5), e1602991. https://doi.org/10.1126/sciadv.1602991

(170) Riback, J. A.; Bowman, M. A.; Zmyslowski, A. M.; Plaxco, K. W.; Clark, P. L.; Sosnick, T. R. Commonly Used FRET Fluorophores Promote Collapse of an Otherwise Disordered Protein. *Proc. Natl. Acad. Sci. U.S.A.* **2019**, *116* (18), 8889–8894. https://doi.org/10.1073/pnas.1813038116

(171) Kudryashov, D. S.; Phillips, M.; Reisler, E. Formation and Destabilization of Actin Filaments with Tetramethylrhodamine-Modified Actin. *Biophys. J.* **2004**, *87* (2), 1136–1145. https://doi.org/10.1529/biophysj.104.042242

(172) Dietz, M. S.; Wehrheim, S. S.; Harwardt, M.-L. I. E.; Niemann, H. H.; Heilemann, M. Competitive Binding Study Revealing the Influence of Fluorophore Labels on Biomolecular Interactions. *Nano Lett.* **2019**, *19* (11), 8245–8249. https://doi.org/10.1021/acs.nanolett.9b03736

(173) Sun, Y. S.; Landry, J. P.; Fei, Y. Y.; Zhu, X. D.; Luo, J. T.; Wang, X. B.; Lam, K. S. Effect of Fluorescently Labeling Protein Probes on Kinetics of Protein−Ligand Reactions. *Langmuir* **2008**, *24* (23), 13399–13405. https://doi.org/10.1021/la802097z

(174) Yin, L.; Wang, W.; Wang, S.; Zhang, F.; Zhang, S.; Tao, N. How Does Fluorescent Labeling Affect the Binding Kinetics of Proteins with Intact Cells? *Biosens. Bioelectron.* **2015**, *66*, 412–416. https://doi.org/10.1016/j.bios.2014.11.036

(175) Jacobsen, M. T.; Fairhead, M.; Fogelstrand, P.; Howarth, M. Amine Landscaping to Maximize Protein-Dye Fluorescence and Ultrastable Protein-Ligand Interaction. *Cell Chem. Biol.* **2017**, *24* (8), 1040-1047.e4. https://doi.org/10.1016/j.chembiol.2017.06.015

(176) Weisgerber, A. W.; Knowles, M. K. Membrane Dynamics Are Slowed for Alexa594-Labeled Membrane Proteins Due to Substrate Interactions. *BBA Adv.* **2021**, *1*, 100026. https://doi.org/10.1016/j.bbadva.2021.100026

(177) Zanetti-Domingues, L. C.; Tynan, C. J.; Rolfe, D. J.; Clarke, D. T.; Martin-Fernandez, M. Hydrophobic Fluorescent Probes Introduce Artifacts into Single Molecule Tracking Experiments Due to Non-Specific Binding. *PLoS One* **2013**, *8* (9), e74200. https://doi.org/10.1371/journal.pone.0074200

(178) Zanetti-Domingues, L. C.; Martin-Fernandez, M. L.; Needham, S. R.; Rolfe, D. J.; Clarke, D. T. A Systematic Investigation of Differential Effects of Cell Culture Substrates on the Extent of Artifacts in Single-Molecule Tracking. *PLoS One* **2012**, *7* (9), e45655. https://doi.org/10.1371/journal.pone.0045655

(179) Hughes, L. D.; Rawle, R. J.; Boxer, S. G. Choose Your Label Wisely: Water-Soluble Fluorophores Often Interact with Lipid Bilayers. *PLoS One* **2014**, *9* (2), e87649. https://doi.org/10.1371/journal.pone.0087649

(180) Li, Q.; Seeger, S. Label-Free Detection of Single Protein Molecules Using Deep UV Fluorescence Lifetime Microscopy. *Anal. Chem.* **2006**, *78* (8), 2732–2737. https://doi.org/10.1021/ac052166u

(181) Lippitz, M.; Erker, W.; Decker, H.; Holde, K. E. van; Basché, T. Two-Photon Excitation Microscopy of Tryptophan-Containing Proteins. *Proc. Natl. Acad. Sci. U.S.A.* **2002**, *99* (5), 2772–2777. https://doi.org/10.1073/pnas.052662999

(182) Ranjit, S.; Dvornikov, A.; Holland, D. A.; Reinhart, G. D.; Jameson, D. M.; Gratton, E. Application of Three-Photon Excitation FCS to the Study of Protein Oligomerization. *J. Phys. Chem. B* **2014**, *118* (50), 14627–14631. https://doi.org/10.1021/jp511126x

(183) Sanabia, J. E.; Goldner, L. S.; Lacaze, P.-A.; Hawkins, M. E. On the Feasibility of Single-Molecule Detection of the Guanosine-Analogue 3-MI. *J. Phys. Chem. B* **2004**, *108* (39), 15293–15300. https://doi.org/10.1021/jp049901a

(184) King, J. L.; Jukes, T. H. Non-Darwinian Evolution. *Science* **1969**, *164* (3881), 788–798. https://doi.org/10.1126/science.164.3881.788

(185) The UniProt Consortium. UniProt: The Universal Protein Knowledgebase in 2021. *Nucleic Acids Res.* **2021**, *49* (D1), D480–D489. https://doi.org/10.1093/nar/gkaa1100

(186) Li, Q.; Seeger, S. Label-Free Detection of Protein Interactions Using Deep UV Fluorescence Lifetime Microscopy. *Anal. Biochem.* **2007**, *367* (1), 104–110. https://doi.org/10.1016/j.ab.2007.04.050

(187) Sahoo, B.; Balaji, J.; Nag, S.; Kaushalya, S. K.; Maiti, S. Protein Aggregation Probed by Two-Photon Fluorescence Correlation Spectroscopy of Native Tryptophan. *J. Chem. Phys.* **2008**, *129* (7), 075103. https://doi.org/10.1063/1.2969110

(188) Toprakcioglu, Z.; Challa, P.; Xu, C.; Knowles, T. P. J. Label-Free Analysis of Protein Aggregation and Phase Behavior. *ACS Nano* **2019**, *13* (12), 13940–13948. https://doi.org/10.1021/acsnano.9b05552

(189) Li, Q.; Seeger, S. Autofluorescence Detection in Analytical Chemistry and Biochemistry. *Appl. Spectrosc. Rev.* **2010**, *45* (1), 12–43. https://doi.org/10.1080/05704920903435425

(190) Li, Q.; Ruckstuhl, T.; Seeger, S. Deep-UV Laser-Based Fluorescence Lifetime Imaging Microscopy of Single Molecules. *J. Phys. Chem. B* **2004**, *108* (24), 8324–8329. https://doi.org/10.1021/jp0375160

(191) Novotny, L.; Hecht, B. *Principles of Nano-Optics*; Cambridge University Press, 2012.

(192) Purcell, E. M. Spontaneous Emission Probabilities at Radio Frequencies. *Phys. Rev.* **1946**, *69*, 681.

(193) Yin, Y.; Lu, Y.; Gates, B.; Xia, Y. Template-Assisted Self-Assembly: A Practical Route to Complex Aggregates of Monodispersed Colloids with Well-Defined Sizes, Shapes, and Structures. *J. Am. Chem. Soc.* **2001**, *123* (36), 8718–8729. https://doi.org/10.1021/ja011048v

(194) Flauraud, V.; Mastrangeli, M.; Bernasconi, G. D.; Butet, J.; Alexander, D. T. L.; Shahrabi, E.; Martin, O. J. F.; Brugger, J. Nanoscale Topographical Control of Capillary Assembly of Nanoparticles. *Nat. Nanotechnol.* **2017**, *12* (1), 73–80. https://doi.org/10.1038/nnano.2016.179

(195) Punj, D.; Regmi, R.; Devilez, A.; Plauchu, R.; Moparthi, S. B.; Stout, B.; Bonod, N.; Rigneault, H.; Wenger, J. Self-Assembled Nanoparticle Dimer Antennas for Plasmonic-Enhanced Single-Molecule Fluorescence Detection at Micromolar Concentrations. *ACS Photonics* **2015**, *2* (8), 1099–1107. https://doi.org/10.1021/acsphotonics.5b00152

(196) White, D. S.; Smith, M. A.; Chanda, B.; Goldsmith, R. H. Strategies for Overcoming the Single-Molecule Concentration Barrier. *ACS Meas. Sci. Au* **2023**, *3* (4), 239–257. https://doi.org/10.1021/acsmeasuresciau.3c00002

(197) Puchkova, A.; Vietz, C.; Pibiri, E.; Wünsch, B.; Sanz Paz, M.; Acuna, G. P.; Tinnefeld, P. DNA Origami Nanoantennas with over 5000-Fold Fluorescence Enhancement and Single-Molecule Detection at 25 μM. *Nano Lett.* **2015**, *15* (12), 8354–8359. https://doi.org/10.1021/acs.nanolett.5b04045

(198) Flauraud, V.; Regmi, R.; Winkler, P. M.; Alexander, D. T. L.; Rigneault, H.; van Hulst, N. F.; García-Parajo, M. F.; Wenger, J.; Brugger, J. In-Plane Plasmonic Antenna Arrays with Surface Nanogaps for Giant Fluorescence Enhancement. *Nano Lett.* **2017**, *17* (3), 1703–1710. https://doi.org/10.1021/acs.nanolett.6b04978

(199) Aitken, C. E.; Marshall, R. A.; Puglisi, J. D. An Oxygen Scavenging System for Improvement of Dye Stability in Single-Molecule Fluorescence Experiments. *Biophys. J.* **2008**, *94* (5), 1826–1835. https://doi.org/10.1529/biophysj.107.117689

(200) Widengren, J.; Chmyrov, A.; Eggeling, C.; Löfdahl, P.-Å.; Seidel, C. A. M. Strategies to Improve Photostabilities in Ultrasensitive Fluorescence Spectroscopy. *J. Phys. Chem. A* **2007**, *111* (3), 429–440. https://doi.org/10.1021/jp0646325

(201) Rasnik, I.; McKinney, S. A.; Ha, T. Nonblinking and Long-Lasting Single-Molecule Fluorescence Imaging. *Nat. Methods* **2006**, *3* (11), 891–893. https://doi.org/10.1038/nmeth934

(202) Cordes, T.; Vogelsang, J.; Tinnefeld, P. On the Mechanism of Trolox as Antiblinking and Antibleaching Reagent. *J. Am. Chem. Soc.* **2009**, *131* (14), 5018–5019. https://doi.org/10.1021/ja809117z

(203) Cordes, T.; Maiser, A.; Steinhauer, C.; Schermelleh, L.; Tinnefeld, P. Mechanisms and Advancement of Antifading Agents for Fluorescence Microscopy and Single-Molecule Spectroscopy. *Phys. Chem. Chem. Phys.* **2011**, *13* (14), 6699–6709. https://doi.org/10.1039/C0CP01919D

(204) Vogelsang, J.; Kasper, R.; Steinhauer, C.; Person, B.; Heilemann, M.; Sauer, M.; Tinnefeld, P. A Reducing and Oxidizing System Minimizes Photobleaching and Blinking of Fluorescent Dyes. *Angew. Chem., Int. Ed.* **2008**, *47* (29), 5465–5469. https://doi.org/10.1002/anie.200801518

(205) Campos, L. A.; Liu, J.; Wang, X.; Ramanathan, R.; English, D. S.; Muñoz, V. A Photoprotection Strategy for Microsecond-Resolution Single-Molecule Fluorescence Spectroscopy. *Nat. Methods* **2011**, *8* (2), 143–146. https://doi.org/10.1038/nmeth.1553

(206) Kishino, A.; Yanagida, T. Force Measurements by Micromanipulation of a Single Actin Filament by Glass Needles. *Nature* **1988**, *334* (6177), 74–76. https://doi.org/10.1038/334074a0

(207) Battin, E. E.; Brumaghim, J. L. Antioxidant Activity of Sulfur and Selenium: A Review of Reactive Oxygen Species Scavenging, Glutathione Peroxidase, and Metal-Binding Antioxidant Mechanisms. *Cell Biochem. Biophys.* **2009**, *55* (1), 1–23. https://doi.org/10.1007/s12013-009-9054-7

(208) Punj, D.; Mivelle, M.; Moparthi, S. B.; van Zanten, T. S.; Rigneault, H.; van Hulst, N. F.; García-Parajó, M. F.; Wenger, J. A Plasmonic ‘Antenna-in-Box’ Platform for Enhanced Single-Molecule Analysis at Micromolar Concentrations. *Nat. Nanotechnol.* **2013**, *8* (7), 512–516. https://doi.org/10.1038/nnano.2013.98

(209) Glembockyte, V.; Grabenhorst, L.; Trofymchuk, K.; Tinnefeld, P. DNA Origami Nanoantennas for Fluorescence Enhancement. *Acc. Chem. Res.* **2021**, *54* (17), 3338–3348. https://doi.org/10.1021/acs.accounts.1c00307

(210) Acuna, G. P.; Möller, F. M.; Holzmeister, P.; Beater, S.; Lalkens, B.; Tinnefeld, P. Fluorescence Enhancement at Docking Sites of DNA-Directed Self-Assembled Nanoantennas. *Science* **2012**, *338* (6106), 506–510. https://doi.org/10.1126/science.1228638

(211) Kaminska, I.; Bohlen, J.; Mackowski, S.; Tinnefeld, P.; Acuna, G. P. Strong Plasmonic Enhancement of a Single Peridinin–Chlorophyll a–Protein Complex on DNA Origami-Based Optical Antennas. *ACS Nano* **2018**, *12* (2), 1650–1655. https://doi.org/10.1021/acsnano.7b08233

(212) Trofymchuk, K.; Glembockyte, V.; Grabenhorst, L.; Steiner, F.; Vietz, C.; Close, C.; Pfeiffer, M.; Richter, L.; Schütte, M. L.; Selbach, F.; Yaadav, R.; Zähringer, J.; Wei, Q.; Ozcan, A.; Lalkens, B.; Acuna, G. P.; Tinnefeld, P. Addressable Nanoantennas with Cleared Hotspots for Single-Molecule Detection on a Portable Smartphone Microscope. *Nat. Commun.* **2021**, *12* (1), 950. https://doi.org/10.1038/s41467-021-21238-9

(213) Schuknecht, F.; Kolataj, K.; Steinberger, M.; Liedl, T.; Lohmueller, T. Accessible Hotspots for Single-Protein SERS in DNA-Origami Assembled Gold Nanorod Dimers with Tip-to-Tip Alignment. *Nat. Commun.* **2023**, *14* (1), 7192. https://doi.org/10.1038/s41467-023-42943-7

(214) Park, K.; Kim, Y. H.; Park, J.; Park, J. S.; Lee, H. S.; Yim, S.; Lee, Y. H.; Jeong, M. S. Ultraviolet Tip-enhanced Nanoscale Raman Imaging. *J. Raman Spectrosc.* **2012**, *43* (12), 1931–1934. https://doi.org/10.1002/jrs.4158

(215) Poborchii, V.; Tada, T.; Kanayama, T.; Geshev, P. Optimization of Tip Material and Shape for near-UV TERS in Si Structures. *J. Raman Spectrosc.* **2009**, *40* (10), 1377–1385. https://doi.org/10.1002/jrs.2417

(216) Meng, L.; Gao, M.; Sun, M. Deep Ultraviolet Tip-Enhanced Fluorescence. *Nanotechnology* **2019**, *30* (3), 035202. https://doi.org/10.1088/1361-6528/aaea35

(217) Li, J. F.; Huang, Y. F.; Ding, Y.; Yang, Z. L.; Li, S. B.; Zhou, X. S.; Fan, F. R.; Zhang, W.; Zhou, Z. Y.; Wu, D. Y.; Ren, B.; Wang, Z. L.; Tian, Z. Q. Shell-Isolated Nanoparticle-Enhanced Raman Spectroscopy. *Nature* **2010**, *464* (7287), 392–395. https://doi.org/10.1038/nature08907

(218) Hamden, E. T.; Jewell, A. D.; Shapiro, C. A.; Cheng, S. R.; Goodsall, T. M.; Hennessy, J.; Hoenk, M. E.; Jones, T.; Gordon, S.; Ong, H. R.; Schiminovich, D.; Martin, D. C.; Nikzad, S. Charge-Coupled Devices Detectors with High Quantum Efficiency at UV Wavelengths. *J. Astron. Telesc., Instrum., Syst.* **2016**, *2* (03), 1–11. https://doi.org/10.1117/1.JATIS.2.3.036003

(219) Hamden, E. T.; Greer, F.; Hoenk, M. E.; Blacksberg, J.; Dickie, M. R.; Nikzad, S.; Martin, D. C.; Schiminovich, D. Ultraviolet Antireflection Coatings for Use in Silicon Detector Design. *Appl. Opt.* **2011**, *50* (21), 4180. https://doi.org/10.1364/AO.50.004180

(220) Storrie-Lombardi, M. C.; Hug, W. F.; McDonald, G. D.; Tsapin, A. I.; Nealson, K. H. Hollow Cathode Ion Lasers for Deep Ultraviolet Raman Spectroscopy and Fluorescence Imaging. *Rev. Sci. Instrum.* **2001**, *72* (12), 4452–4459. https://doi.org/10.1063/1.1369627

(221) Kim, H.; Kosuda, K. M.; Van Duyne, R. P.; Stair, P. C. Resonance Raman and Surface- and Tip-Enhanced Raman Spectroscopy Methods to Study Solid Catalysts and Heterogeneous Catalytic Reactions. *Chem. Soc. Rev.* **2010**, *39* (12), 4820. https://doi.org/10.1039/c0cs00044b

(222) Smolski, V.; Robins, R.; Jurrens, K.; Scott, M.; Pastore, T.; Waterbury, R. Compact 247.5 Nm CW Laser for Fluorescence-Free Stand-Off Raman Spectroscopy. In *Chemical, Biological, Radiological, Nuclear, and Explosives (CBRNE) Sensing XXVII*; SPIE, 2026; p 30. https://doi.org/10.1117/12.3095626

(223) Yellampalle, B.; Martin, R.; Sluch, M.; McCormick, W.; Ice, R.; Lemoff, B. Continuous-Wave Deep Ultraviolet Sources for Resonance Raman Explosive Sensing. In *SPIE Proceedings*; SPIE, 2015; Vol. 9466, p 946603. https://doi.org/10.1117/12.2176672

(224) Bykov, S. V.; Asher, S. A. Standoff Deep Ultraviolet Raman Spectrometer for Trace Detection. *Appl. Spectrosc.* **2024**, *78* (2), 227–242. https://doi.org/10.1177/00037028231217986

(225) Niaura, G.; Gaigalas, A. K.; Vilker, V. L. Moving Spectroelectrochemical Cell for Surface Raman Spectroscopy. *J. Raman Spectrosc.* **1997**, *28* (12), 1009–1011. https://doi.org/10.1002/(SICI)1097-4555(199712)28:12%3C1009::AID-JRS196%3E3.0.CO;2-G

(226) Waleska, P. S.; Hess, C. Oligomerization of Supported Vanadia: Structural Insight Using Surface-Science Models with Chemical Complexity. *J. Phys. Chem. C* **2016**, *120* (33), 18510–18519. https://doi.org/10.1021/acs.jpcc.6b01672

(227) Siegmund, P.; Klinken-Uth, S.; Hacker, M. C.; Breitkreutz, J.; Fischer, B. Deep UV Resonance Raman Detection in a Liquid Core Waveguide for Online Identification and Quantification in Column Liquid Chromatography. *Microchem. J.* **2026**, *221*, 117063. https://doi.org/10.1016/j.microc.2026.117063

(228) Lamsal, N.; Sharma, S. K.; Acosta, T. E.; Angel, S. M. Ultraviolet Stand-Off Raman Measurements Using a Gated Spatial Heterodyne Raman Spectrometer. *Appl. Spectrosc.* **2016**, *70* (4), 666–675. https://doi.org/10.1177/0003702816631304

(229) Shkolyar, S.; Eshelman, E. J.; Farmer, J. D.; Hamilton, D.; Daly, M. G.; Youngbull, C. Detecting Kerogen as a Biosignature Using Colocated UV Time-Gated Raman and Fluorescence Spectroscopy. *Astrobiology* **2018**, *18* (4), 431–453. https://doi.org/10.1089/ast.2017.1716

(230) Lamsal, N.; Angel, S. M. Deep-Ultraviolet Raman Measurements Using a Spatial Heterodyne Raman Spectrometer (SHRS). *Appl. Spectrosc.* **2015**, *69* (5), 525–534. https://doi.org/10.1366/14-07844

(231) Tuschel, D. D.; Mikhonin, A. V.; Lemoff, B. E.; Asher, S. A. Deep Ultraviolet Resonance Raman Excitation Enables Explosives Detection. *Appl. Spectrosc.* **2010**, *64* (4), 425–432. https://doi.org/10.1366/000370210791114194

(232) Amin, M.; Wen, P.; Herzog, W. D.; Kunz, R. R. Optimization of Ultraviolet Raman Spectroscopy for Trace Explosive Checkpoint Screening. *Anal. Bioanal. Chem.* **2020**, *412* (19), 4495–4504. https://doi.org/10.1007/s00216-020-02725-2

(233) Siegmund, P.; Klinken, S.; Hacker, M. C.; Breitkreutz, J.; Fischer, B. Application of Deep UV Resonance Raman Spectroscopy to Column Liquid Chromatography: Development of a Low-Flow Method for the Identification of Active Pharmaceutical Ingredients. *Talanta* **2024**, *277*, 126353. https://doi.org/10.1016/j.talanta.2024.126353

(234) Sterzi, A.; Sambalova, O.; Schneider, U.; Bleiner, D.; Borgschulte, A. Short-Wavelength Raman Spectroscopy for In-Situ Water Analysis: A Feasibility Study. In *International Conference on X-Ray Lasers 2020*; SPIE, 2021; p 40. https://doi.org/10.1117/12.2596045

(235) Zada, L.; Ariese, F. Black Plastic Identification for Sorting and Recycling With Deep-UV Raman Spectroscopy. *J. Raman Spectrosc.* **2026**, *57* (1), 70–79. https://doi.org/10.1002/jrs.70016

(236) Weber, A.; Amin, M. O.; Ermolenkov, V.; Al-Hetlani, E.; Lednev, I. K. Detection of Oral Fluid Stains on Fabric via Solution Extraction Combined with Deep Ultraviolet Raman Spectroscopy. *Anal. Chem.* **2025**, *97* (7), 3864–3871. https://doi.org/10.1021/acs.analchem.4c04581

(237) Jasperse, L.; Konings, M. C.; Ariese, F.; Kranenburg, R. F. Resonance-Enhanced Deep-UV Raman Spectroscopy for MDMA Identification in Colored Ecstasy Tablets. *Forensic Chem.* **2025**, *46*, 100704. https://doi.org/10.1016/j.forc.2025.100704

(238) D’Amico, F.; Graziano, R.; D’Aria, F.; Russomanno, P.; Di Fonzo, S.; Amato, J.; Pagano, B. Cytosine Epigenetic Modifications and Conformational Changes in G-quadruplex DNA: An Ultraviolet Resonance Raman Spectroscopy Study. *Spectrochim. Acta, Part A* **2023**, *300*, 122901. https://doi.org/10.1016/j.saa.2023.122901

(239) Stoia, D.; Maniu, D.; Potara, M.; Craciun, A.-M.; Edely, M.; Grecu, S. Unveiling DNA Hybridization Dynamics via High-Sensitivity SERS Detection: Insights into Conformational Changes and Oligonucleotide Length Effects. *J. Phys. Chem. Lett.* **2025**, *16* (22), 5610–5618. https://doi.org/10.1021/acs.jpclett.5c00600

(240) Merk, V.; Speiser, E.; Werncke, W.; Esser, N.; Kneipp, J. pH-Dependent Flavin Adenine Dinucleotide and Nicotinamide Adenine Dinucleotide Ultraviolet Resonance Raman (UVRR) Spectra at Intracellular Concentration. *Appl. Spectrosc.* **2021**, *75* (8), 994–1002. https://doi.org/10.1177/00037028211025575

(241) Chi, Z.; Chen, X. G.; Holtz, J. S. W.; Asher, S. A. UV Resonance Raman-Selective Amide Vibrational Enhancement: Quantitative Methodology for Determining Protein Secondary Structure. *Biochemistry* **1998**, *37* (9), 2854–2864. https://doi.org/10.1021/bi971160z

(242) Sanchez, K. M.; Neary, T. J.; Kim, J. E. Ultraviolet Resonance Raman Spectroscopy of Folded and Unfolded States of an Integral Membrane Protein. *J. Phys. Chem. B* **2008**, *112* (31), 9507–9511. https://doi.org/10.1021/jp800772j

(243) Pachetti, M.; D’Amico, F.; Pascolo, L.; Pucciarelli, S.; Gessini, A.; Parisse, P.; Vaccari, L.; Masciovecchio, C. UV Resonance Raman Explores Protein Structural Modification upon Fibrillation and Ligand Interaction. *Biophys. J.* **2021**, *120* (20), 4575–4589. https://doi.org/10.1016/j.bpj.2021.08.032

(244) Spedalieri, C.; Plaickner, J.; Speiser, E.; Esser, N.; Kneipp, J. Ultraviolet Resonance Raman Spectra of Serum Albumins. *Appl. Spectrosc.* **2023**, *77* (9), 1044–1052. https://doi.org/10.1177/00037028231183728

(245) Che Lah, C. N. H.; Morisawa, H.; Kobayashi, K.; Ono, A.; Inami, W.; Kawata, Y. Autofluorescence Imaging of Living Yeast Cells with Deep-Ultraviolet Surface Plasmon Resonance. *Photonics* **2022**, *9* (6), 424. https://doi.org/10.3390/photonics9060424

(246) Kikawada, M.; Ono, A.; Inami, W.; Kawata, Y. Plasmon-Enhanced Autofluorescence Imaging of Organelles in Label-Free Cells by Deep-Ultraviolet Excitation. *Anal. Chem.* **2016**, *88* (2), 1407–1411. https://doi.org/10.1021/acs.analchem.5b04060

(247) Kikawada, M.; Ono, A.; Inami, W.; Kawata, Y. Correction to Plasmon-Enhanced Autofluorescence Imaging of Organelles in Label-Free Cells by Deep-Ultraviolet Excitation. *Anal. Chem.* **2016**, *88* (8), 4580. https://doi.org/10.1021/acs.analchem.6b00653